\documentclass[fleqn,usenatbib]{mnras}

\usepackage{newtxtext,newtxmath}
\usepackage[T1]{fontenc}

\DeclareRobustCommand{\VAN}[3]{#2}
\let\VANthebibliography\thebibliography
\def\thebibliography{\DeclareRobustCommand{\VAN}[3]{##3}\VANthebibliography}

\usepackage{graphicx}	% Including figure files
\usepackage{amsmath}	% Advanced maths commands
\usepackage{epstopdf}
\usepackage{subcaption}
\usepackage{caption}
\usepackage{amsmath}
\usepackage{gensymb}
\usepackage[normal]{threeparttable}
\usepackage{calc}
\usepackage{pdflscape}
\usepackage{rotating}
\usepackage{afterpage}
\usepackage[export]{adjustbox}
\usepackage{cancel}

\newcommand{\kms}{\,km\,s$^{-1}$} % kilometres per second
\newcommand{\HI}{H\,{\sc i}}

\title[LADUMA: H\,I absorption in the CDFS]{LADUMA: H\,I absorption detections towards low flux density sources in the 
Chandra Deep Field South}
\author[M. Glowacki et al.]{
M. Glowacki,$^{1,2,3}$\thanks{E-mail: marcin.glowacki@roe.ac.uk}
J. Darling,$^{4}$
M. Naidoo,$^{5}$
A. Mohapatra,$^{6}$
K.~W. Cook,$^{7}$
R. Srianand,$^{8}$ 
A.~J. Baker,$^{9,10}$ \and
S.-L. Blyth,$^{6}$
L. Chemin,$^{11}$
J. Delhaize,$^{6}$
K.~M. Hess,$^{12,13}$
M. Jarvis,$^{14,10}$
A. Kazemi-Moridani,$^{9}$
N. Stylianou,$^{14}$ \and
M. Vaccari,$^{2,10,15}$ 
R.~G. Varadaraj,$^{14}$ 
J.~F. Wu$^{16,17,18}$
\\
$^{1}$Institute for Astronomy, University of Edinburgh, Royal Observatory, Edinburgh, EH9 3HJ, United Kingdom\\
$^{2}$Inter-University Institute for Data Intensive Astronomy, Department of Astronomy, University of Cape Town, Cape Town, South Africa\\
$^{3}$International Centre for Radio Astronomy Research, Curtin University, Bentley, WA 6102, Australia\\
$^{4}$Center for Astrophysics and Space Astronomy, Department of Astrophysical and Planetary Sciences, University of Colorado, 389 UCB, Boulder, CO \\80309-0389, USA\\
$^{5}$Centre for Astrophysics, School of Physics, University of the Witwatersrand, 1 Jan Smuts Avenue, Johannesburg 2000, South Africa\\
$^{6}$Department of Astronomy, University of Cape Town, Private Bag X3, Rondebosch 7701, South Africa\\
$^{7}$University of Louisville, Department of Physics and Astronomy, 102 Natural Science Building, Louisville, KY 40292, USA\\
$^{8}$IUCAA, Postbag 4, Ganeshkhind, Pune 411007, Maharashtra, India\\
$^{9}$Department of Physics and Astronomy, Rutgers, the State University of New Jersey, 136 Frelinghuysen Road, Piscataway, NJ 08854-8019, USA\\
$^{10}$Department of Physics and Astronomy, University of the Western Cape, Robert Sobukwe Road, Bellville 7535, South Africa\\
$^{11}$Université de Strasbourg, CNRS, Observatoire astronomique de Strasbourg, UMR 7550, 67000 Strasbourg, France\\
$^{12}$Department of Physics and Astronomy
Chalmers University of Technology, Onsala Space Observatory
SE-439 92 Onsala, Sweden\\ 
$^{13}$ASTRON, the Netherlands Institute for Radio Astronomy, Postbus 2, 7990 AA, Dwingeloo, The Netherlands\\
$^{14}$Astrophysics, Department of Physics, University of Oxford, Keble Road, Oxford OX1 3RH, UK\\
$^{15}$INAF - Istituto di Radioastronomia, via Gobetti 101, 40129 Bologna, Italy\\
$^{16}$Space Telescope Science Institute, 3700 San Martin Drive, Baltimore, MD 21218-2410\\
$^{17}$Center for Astrophysical Sciences, Johns Hopkins University, 3400 N. Charles Street, Baltimore, MD 21218-2608\\
$^{18}$Department of Computer Science, Johns Hopkins University, 3400 N. Charles Street, Baltimore, MD 21218-2608\\	
}

\date{Accepted XXX. Received YYY; in original form ZZZ}

\pubyear{\the\year{}}

\begin{document}
\label{firstpage}
\pagerange{\pageref{firstpage}--\pageref{lastpage}}
\maketitle

\begin{abstract}
The Looking At the Distant Universe with the MeerKAT Array (LADUMA) survey is primarily focused on detecting the 21-cm \HI\ line in emission within the Chandra Deep Field-South (CDFS), with the goal of pushing towards and beyond redshifts of $z = 1$. It is also the case that a deep emission-line survey should be extremely sensitive to \HI\ in {absorption}. Using the first $\sim 130\,{\rm hr}$ of on-source LADUMA observations, we conduct a preliminary search for \HI\ absorption towards 1411 radio sources in the CDFS in the redshift ranges $0 < z < 0.089$, $0.242 < z < 0.480$, and $0.522 < z < 0.614$. We find four detections of \HI\ absorption, three with optical spectroscopic redshifts consistent with associated \HI\ absorption, and one with a photometric redshift that suggests the absorption feature is associated. Owing to the already high sensitivity of this initial tranche of LADUMA data, we make \HI\ absorption detections at low optical depths ($<$0.5\%), and toward the lowest flux density sources to date (as low as 0.46~mJy). Detections span a wide range in column density-optical depth parameter space. Three of our detections have \HI\ column densities typical of damped Lyman-alpha systems and merging/post-merger galaxies, and are seen in absorption toward sources with flux densities $<3$~mJy. Future deeper and higher-redshift LADUMA observations will enable \HI\ absorption searches toward higher-redshift, lower-power radio continuum sources, and will potentially reveal even lower column densities of cold \HI\ gas than we report here. 
\end{abstract}


%%%%%%%%%%%%%%%%%%%%%%%%%%%%%%%%%%%%%%%%%%%%%%%%%%

%%%%%%%%%%%%%%%%% BODY OF PAPER %%%%%%%%%%%%%%%%%%

\section{Introduction}

The 21-cm transition of neutral atomic hydrogen gas (\HI) traces the kinematics of the neutral gas reservoirs within galaxies. Emission studies of \HI\ are powerful tools for studying diffuse gas and the outer structures of galaxies, but until recently have been largely limited to $z < 0.2$ due to the transition's faintness and to the poorer sensitivities of earlier radio telescopes. In absorption, the strength of the 21-cm line mainly depends on the brightness of the background radio source, and the spin temperature ($T_{\rm spin}$) and column density ($N_{\rm HI}$) of the \HI\ gas along the line of sight. As a result, \HI\ absorption studies avoid the same redshift and sensitivity limitations that \HI\ emission surveys experience, allowing absorption detections to be made out to $z > 1$.  \citet{Aditya2021} detect \HI\ absorption in a $z = 3.52$ system in a targeted search, setting the current redshift record for \HI\ in absorption. Many previous \HI\ absorption surveys have been targeted searches toward brighter ($>50$~mJy) sources \cite[e.g.,][]{vanGorkom1989, Carilli1998, Borthakur2011, Curran2011, Allison2012, Kanekar2014, Borthakur2016, Yan2016, Aditya2018, Dutta2018, Dutta2019}. Such studies find higher detection rates of \HI\ absorption towards compact, rather than extended, radio galaxies \citep{Vermeulen2003, Gupta2006, Chandola2011, Grasha2019}. Detections of associated \HI\ absorption (\HI\ within the same system as the background radio source) shed light on the fuelling and feedback mechanisms of active galactic nuclei (AGN). Intervening systems \cite[typically with \HI\ absorption velocities offset by $>$3000~km\,s$^{-1}$ relative to the host galaxy;][]{Mahony2022} allow us to infer the cosmic \HI\ density function \citep[e.g.,][]{sadler20}. Intervening absorption by known hosts of \HI\ emission can allow constraints to be placed on the gas spin temperature \citep{Reeves2016}. 

Recently, the arrival of new radio telescopes with wider receiver (frequency, and hence redshift) coverage and greater sensitivity than their predecessors have enabled absorption-line searches towards fainter (lower flux density) and/or lower radio power sources, as well as detections at lower optical depths than were previously possible. The MeerKAT radio telescope \citep{Jonas2016} is conducting the MeerKAT Absorption Line Survey \cite[MALS;][]{Gupta2016,Deka2026}, which targets hundreds of bright radio sources between $0 < z < 1.4$. Open time MeerKAT projects have also included \HI\ absorption searches. \citet{Morganti2026} present three new detections, with optical depths $\tau_{\rm peak} < 0.005$ reached in observations of only 1 hour on-source. \citet{deBlok2026} identify three intervening \HI\ absorbers against background radio sources behind the target galaxies of the MeerKAT \HI\ Observations of Nearby Galactic Objects: Observing Southern Emitters (MHONGOOSE) survey \citep{deBlok2024}. The Five-hundred-meter Aperture Spherical Telescope \cite[FAST;][]{Nan2011,Jiang2020} has also recently undertaken several \HI\ absorption surveys. \cite{Chandola2024} target 40 sources with FAST and find five new \HI\ absorption detections. They demonstrate their ability to use FAST to probe low-to-intermediate radio luminosity sources, particularly at $0.25 < z < 0.4$  \citep[Figure~1 of][]{Chandola2024}. \citet{Su2026} conduct a search towards 147, $z < 0.1$, low-power radio sources, with flux densities spanning 10--30~mJy --- amongst the lowest for targeted searches in the literature to date --- and report 12 new \HI\ absorption systems. 

Untargeted (`blind') surveys have also been enabled by newer radio telescopes, extending the redshift search space and sensitivity of the search by \citet{Darling2011} in data from the  Arecibo Legacy Fast Arecibo L-Band Feed Array (ALFALFA) survey. Higher redshift searches have also been conducted by \citet{Chowdhury2020}, who report two detections in the range $0.73 < z < 1.53$, and by \citet{Gupta2021b}, who find one absorption system in the range $2 < z < 5$, both with the upgraded Giant Metrewave Radio Telescope (uGMRT). The capability to search MALS and uGMRT data blindly is presented by \citet{Gupta2021}. The FAST all Sky \HI\ survey \cite[FASHI;][]{Zhang2024}, to cover the entire sky observable with FAST, has already produced data from $\sim$10,000 square degrees. \citet{Zhang2025} present the results of an \HI\ absorption search within the FASHI data at $z \leq 0.09$, producing 30 new detections of which 27 are associated with the host galaxy of the radio source, and 3 are intervening (at lower redshift than that of the radio source). This blind approach has enabled the detection of \HI\ absorption systems toward sources with flux densities as low as 2.6~mJy. A separate search at $z \leq 0.35$ of data in FASHI and the Commensal Radio Astronomy Fast Survey \citep[CRAFTS;][]{Li2018} by \citet{Hu2025} produced 18 new detections of \HI\ absorption. While significantly less sensitive than both MeerKAT and FAST, the Australian SKA (Square Kilometre Array) Pathfinder \cite[ASKAP;][]{Hotan2021} telescope features the First Large Absorption Line Survey \cite[FLASH;][]{Allison2022}, from which 30 Pilot Survey detections have already been reported by \citet{Yoon2025} in addition to detections in ASKAP commissioning stages \citep{Moss2017,Glowacki2019,Mahony2022}.\footnote{The full FLASH survey has recently concluded observations: \url{https://www.atnf.csiro.au/news/congratulations-flash/}} FLASH blindly searches for \HI\ absorption in the higher redshift range of $0.4 < z < 1$. Follow-up of some of these FLASH detections with MeerKAT has enabled a search for shallow broad outflow features that would not be readily possible without prohibitively long integration times on older telescopes (Mahony et al., in prep.; Glowacki et al., in prep.).  

As highlighted by \citet{Su2026}, low-power radio galaxies form the majority of the radio AGN population \citep{Sadler2007,Best2012}, while most targeted \HI\ absorption surveys have focused on brighter radio sources \cite[e.g.][]{Gereb2015,Aditya2019}. \citet{Maccagni2017} study lower-power (log$_{\rm 10}$($P_{\rm 1.4GHz}$/W~Hz$^{-1}$)~$<$~24) radio galaxies, within a redshift range of $0.02 < z < 0.25$, and do not find a decrease in \HI\ absorption detection rate with radio power. \citet{Yu2023} find a lower \HI\ absorption detection rate in log$_{\rm 10}$($P_{\rm 1.4GHz}$/W~Hz$^{-1}$)~$<$~23 sources through a pilot FAST study at $z < 0.1$, but they highlight that due to incompleteness, this detection rate could be an underestimate. \citet{Su2026} find a relatively lower \HI\ absorption detection rate ($\sim$10\%) in their targeted sample of low-power radio sources at $z < 0.1$, and also report a rising fraction of outflow candidates with radio power, in contrast to a constant fraction of inflowing absorption features, suggesting 
that AGN driving of \HI\ outflows may be tied to radio power. 

Deeper MeerKAT surveys offer a unique opportunity to push \HI\ absorption searches toward fainter and/or lower-power radio galaxies, in a higher redshift range. The MeerKAT International Tiered Extragalactic Exploration \HI\ \cite[MIGHTEE-HI;][]{Maddox2021,Heywood2024} survey probes a wider selection of fields, and has already published \HI\ emission detections at $z > 0.25$ \citep{Jarvis2025}. The Looking At the Distant Universe with the MeerKAT Array \cite[LADUMA;][]{Blyth2016} survey is deeper still; LADUMA is focused on a single pointing that encompasses the extended Chandra Deep Field South (CDFS), with the primary goal of mapping \HI\ in emission out to redshifts of $z \sim 1.4$. LADUMA also enables a search of \HI\ absorption towards radio galaxies within its $\sim$ 2 square~degree field-of-view. An initial processed dataset of $\sim$130~hr on-source here enables the deepest \HI\ \textit{absorption} search to date. This preliminary work also validates a methodology to be applied to further LADUMA releases of lower-frequency data. 

Here we report on the first \HI\ absorption search in the CDFS within the wide LADUMA field of view. In Section~\ref{sec:datamethods}, we discuss the MeerKAT data used for this project. In Section~\ref{sec:results}, we present and discuss four new detections of \HI\ absorption. We compare properties of our detections with those in the literature in Section~\ref{sec:comparison} and demonstrate that deep surveys with MeerKAT can push to a new, lower flux density and low radio power/higher redshift regime for \HI\ absorption. We also consider the redshift search path and expected number density of damped Lyman-alpha absorber systems in this preliminary search. We summarise our findings in Section~\ref{sec:conclusions}. 

\section{Data and Methods}\label{sec:datamethods}

\subsection{LADUMA}
\label{sec:laduma} 

We use the first 130.24 hours of on-source observations for LADUMA.  LADUMA is a deep, untargeted 21-cm survey of a single pointing that lies within the CDFS at 03:32:30 --28:07:57 (J2000). The LADUMA data were processed on the ilifu facility operated by the Inter-University Institute for Data Intensive Astronomy (IDIA). The data used in this paper come from 19 mostly nighttime tracks obtained with MeerKAT’s L-band (0.88--1.67\,GHz) receivers, obtained at the native 32k channel resolution (26.123\,kHz) of the MeerKAT correlator and processed at 8k resolution in three independent spectral windows (SPWs) of 880--933, 960--1143, and 1304--1420~MHz, in order to avoid regions of strong radio frequency interference. These SPWs correspond to \HI\ redshift ranges of $0 < z < 0.089$ (low-$z$), $0.242 < z < 0.480$ (mid-$z$), and $0.522 < z < 0.614$ (high-$z$), respectively. 

For the low-$z$ SPW, data processing followed the description in \citet{Kazemi-Moridani2025}, which will be elaborated upon by Kazemi-Moridani et al. (in prep.). In short, calibration and flagging were performed using the processMeerKAT\footnote{\url{https://idia-pipelines.github.io/docs/processMeerKAT}} pipeline \citep{Collier2021}. Continuum subtraction was first performed on a per-track basis via subtraction of a model developed from self-calibration imaging.  Following the combination of all 19 tracks in the image plane, low-level continuum residuals emerged above the noise, and a second stage of continuum subtraction was implemented by fitting and subtracting a spline-function fit to each pixel's spectrum.

For the mid-$z$ and high-$z$ SPWs, more complex spectral structure in the data necessitated a more involved approach to data processing. In contrast to the processing of the low-$z$ SPW, this reduction combined the Containerized Automated Radio Astronomy Calibration pipeline \citep[{\tt CARACal};][]{Jozsa2020} with {\tt CASA} tasks and several software packages, including {\tt QuartiCal} \citep{Kenyon2025}, {\tt WSClean} \citep{Offringa2014}, and {\tt Breizorro} \citep{Ramaila2023}, executed within the {\tt Stimela2} framework \citep{Smirnov2025}. The workflow incorporates several improvements in flagging, calibration, continuum modelling, and imaging. Multiple rounds of RFI mitigation were performed using the {\tt CASA} flagging algorithm {\tt tfcrop}, followed by a more robust pass with {\tt AOFlagger}\footnote{\url{https://aoflagger.readthedocs.io/}} to identify and remove RFI. Continuum imaging was carried out iteratively with {\tt WSClean}, with deconvolution masks generated and refined using {\tt Breizorro} to improve source modelling and minimise imaging artefacts. Self-calibration was performed using {\tt QuartiCal}, allowing progressively improved gain solutions and continuum models to be derived. These improved calibration solutions were subsequently used to model and peel a very bright continuum source in the field, reducing its impact on the surrounding visibilities. A detailed description of our data processing procedure will be presented in a future LADUMA paper.

A further distinction between our approaches to processing the diffrent SPWs lies in the imaging strategy. For the mid-$z$ and high-$z$ SPWs, all 19 observing tracks were combined directly in the visibility domain and imaged simultaneously using {\tt CASA} {\tt tclean}. Imaging was performed using \citet{Briggs1995} weighting with a robust parameter of $-0.3$ and a pixel scale of 2". The final spectral cubes have a channel width of 104.52\,kHz, corresponding to a velocity resolution of approximately 22.1~\kms\ at the rest frequency of the \HI\ 21-cm line ($\nu_{\rm rest}=1420.4058$\,MHz).

Following continuum subtraction in the visibility domain, the pixel-based spline-fitting algorithm\footnote{\url{https://github.com/laduma-dev/mowjsub}}, similar to that employed for the low-redshift cube, was again applied in the image plane to remove low-level residual spectral structures.

\begin{figure*}
\centering{\includegraphics[width=1.0\linewidth]{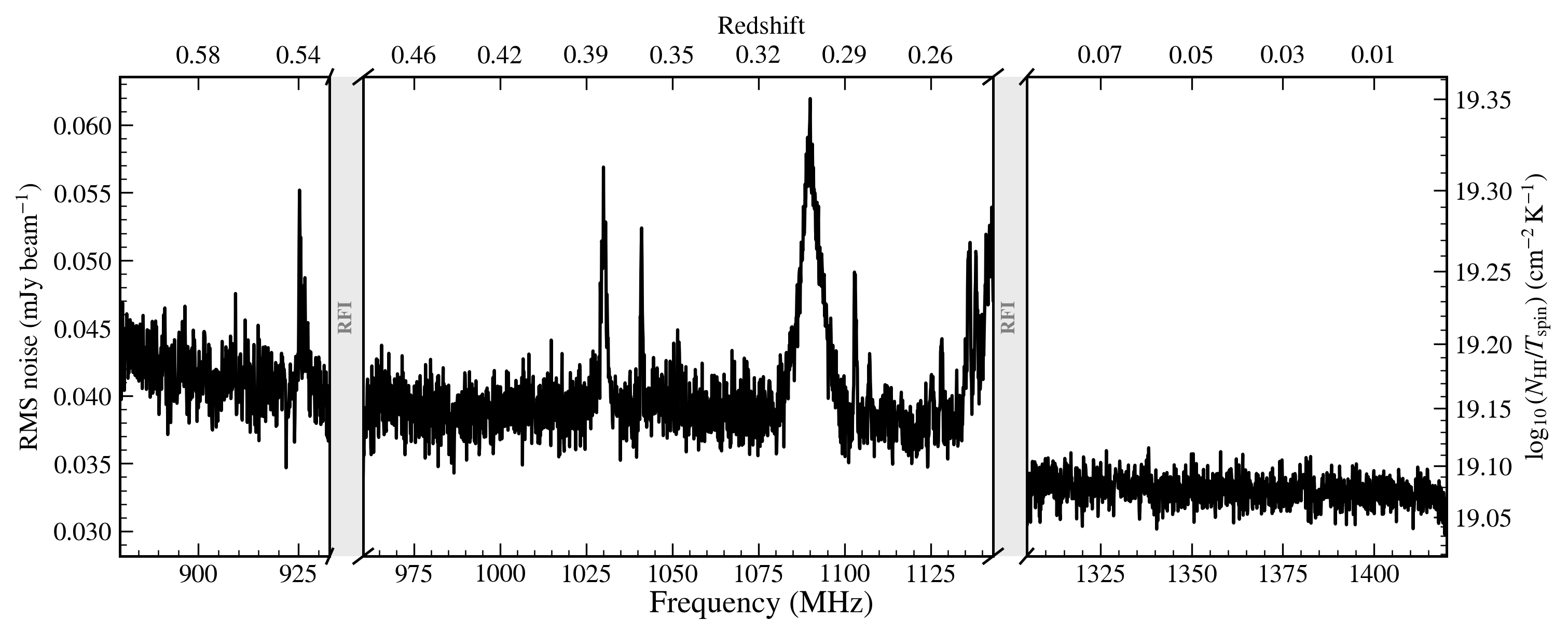}}
\caption{RMS noise as a function of observing frequency for the LADUMA low-$z$ ($1304-1420$\,MHz), mid-$z$ ($960-1143$\,MHz), and high-$z$ ($880-933$\,MHz) SPW cubes searched for \HI\ absorption. The frequency ranges are shown separately, with the intervening grey shaded regions indicating frequencies excised due to severe RFI contamination. The left-hand y-axis gives the measured RMS noise in mJy beam$^{-1}$ extracted from a $64\times64$ pixel box at the centre of the LADUMA data cubes, while the right-hand y-axis shows the equivalent $3\sigma$ \HI\ column density sensitivity assuming a covering factor $f=1$, a peak continuum brightness of 1 mJy beam$^{-1}$, and an absorption linewidth of 66.1 \kms (corresponding to three channels). Spikes in RMS seen are due to heavier flagging of RFI-affected frequencies.  }
\label{fig:rms}
\end{figure*}

In Figure~\ref{fig:rms}, we show the RMS noise and the corresponding $3\sigma$ \HI\ column-density sensitivity as a function of frequency (or \HI\ redshift) for the three cubes searched for \HI\ absorption. To translate RMS in ${\rm mJy\,beam^{-1}}$ to \HI\ column density in ${\rm cm^{-2}}$, we begin with the general relationship between optical depth and column density \cite[e.g.,][]{Wolfe1975,Morganti2018}:
\begin{equation}
\label{eq1}
{\frac {N_{\rm H\,I}}{\rm cm^{-2}}} = 1.823 \times 10^{18}\,{\frac {T_{\rm spin}}{\rm K}}\,\int\,\tau(v)\,dv,
\end{equation}
where
\begin{equation}
\label{eq1b}
\tau(v) \equiv -{\rm ln}\,\Big(1 + {\frac {\Delta S(v)}{f\,S_c}}\Big),
\end{equation}
in terms of covering fraction $0 \leq f \leq 1$, peak continuum brightness $S_c$, and the observed spectrum $\Delta S(v) \equiv S(v) - S_c \leq 0$ also in units of ${\rm mJy\,beam}^{-1}$. We note that for fractional absorption $A$, defined as $-\Delta S/S_c$ and ranging from 0 (no absorption) to 1 (total absorption), $\tau(v) = -{\rm ln}\,(1 - A)$ in the general case and $\simeq A$ in the limit of low optical depth for an assumed $f = 1$. As a result, for $f = 1$ in the low optical depth limit,
\begin{equation}
\label{eq1c}
{\frac {N_{\rm H\,I}}{\rm cm^{-2}}} = 1.823 \times 10^{18}\,{\frac {T_{\rm spin}}{\rm K}}\,\int\,A\,dv
\end{equation}

In calculating our sensitivity limits, we assume $f = 1$, $S_c = 1\,{\rm mJy\,beam^{-1}}$, and $\Delta S \simeq -3\sigma_{\rm ch}$ and use the low-optical-depth approximations of both equations \ref{eq1b} and \ref{eq1}:
\begin{eqnarray}
\tau(v) & \rightarrow & {\frac {-\Delta S(v)}{f\,S_c}} \rightarrow 3{\frac {\sigma_{\rm ch}}{\rm mJy\,beam^{-1}}}, \\
{\frac {N_{\rm H\,I}}{\rm cm^{-2}}} & \rightarrow & 1.823 \times 10^{18}\,{\frac {T_{\rm spin}}{\rm K}}\,\int\,3{\frac {\sigma_{\rm ch}}{\rm mJy\,beam^{-1}}}\,dv \label{eq1low}
\end{eqnarray}
We integrate the latter equation over an absorption width of $dv=66.2$\,\kms, corresponding to three spectral channels at $\nu_{\rm rest}=1420.4058$\,MHz.  Extra care was given to any candidates in higher RMS frequencies to ensure false detections were not mistaken as real; our final detections do not appear at those frequencies.

\subsection{Search for H\,I absorption}

Spectra were extracted toward all radio continuum sources with flux density $>$~0.1~mJy\,beam$^{-1}$ identified from LADUMA self-calibration imaging for each SPW. While initial searches were conducted towards sources identified from the Rapid ASKAP Continuum Survey \cite[RACS;][]{Duchesne2023} project (quoted to be 95\% complete for point sources to an integrated flux density $\sim$3~mJy at 25" resolution), the LADUMA MeerKAT observations were far deeper than the RACS catalogue derived from $\sim$ 15~minute observations with the less sensitive ASKAP telescope \citep{Hale2021}, meaning fainter radio sources would be missed. The MIGHTEE catalogue of radio continuum sources presented by \citet{Hale2025} meanwhile (central RMS sensitivities of $\sim 1.3 -2.7\,{\rm \mu Jy\,beam^{-1}}$ at 7--9" resolution) only spanned 1.5\,deg$^{2}$ centred on the LADUMA pointing. LADUMA's field of view of $>2$~deg$^{2}$ at lower frequencies allows an \HI\ absorption search toward sources outside this smaller area, with one detection indeed found outside the area covered by \citet{Hale2025}. We searched for \HI\ absorption towards 1411 radio sources identified in the field, although this number dropped with increasing frequency as the field of view shrank accordingly. We note that many faint ($\lesssim0.1$~mJy\,beam$^{-1}$) radio continuum sources were not included in this preliminary \HI\ absorption search, to ensure robust candidate detections and reliably probe \HI\ column densities typically detected in the literature; future searches in deeper LADUMA data will leverage more sources to be identified through extensions of \citet{Hale2025} and correspondingly deeper continuum data across a wider area. 

Initial searches were conducted for all identified radio continuum sources brighter than 0.1~mJy. For sources smaller than the synthesised beam ($\sim$9.3"--11.7" in extent; see Figure~\ref{fig:HIabs_SIP}), and during this initial search stage only, spectra were extracted across a beam-sized aperture, with resolved radio continuum sources checked across their extent. Candidate \HI\ absorption detections identified through visual inspection were further inspected through the Cube Analysis and Rendering Tool for Astronomy \cite[CARTA;][]{Comrie2020,Wang2026} software at their the peak continuum brightness pixels. This step included checks at other positions near (but not overlapping with) the radio continuum source the candidate detection was seen against, and at the positions of nearby radio continuum sources, to verify the absorption feature was not an artefact due to e.g. RFI or sidelobe ripple. Due to overlap between MeerKAT's L-band and UHF-band (580--1015~MHz) receivers, candidates below 1015~MHz or above an \HI\ redshift of $z = 0.40$) were also checked in UHF data cubes, which are fully independent of the L-band observations. All three detections of \HI\ absorption reported in Section~\ref{sec:results} below 1015~MHz were also found in UHF LADUMA datasets. 

Final spectra for candidates were extracted from the pixel containing the peak brightness of the continuum source. We used continuum values measured from LADUMA self-calibration continuum images for calculation of optical depth and related properties. Spectra derived from other individual pixels were also considered in our analysis; see Section~\ref{sec:detect3} for further discussion on this point for one of the detections. In order to quantify aspects of the \HI\ absorption features, as well as to provide an unbiased determination of whether the absorption feature was believable, we ran the FLASHfinder\footnote{\url{https://github.com/drjamesallison/flash_finder}} Bayesian line-finding tool \citep{Allison2012} on each spectrum. The logarithm of the Bayesian evidence value, ln($B$), describes the extent that a line detection is favoured over the null hypothesis (i.e. no absorption feature is actually present), with no prior on redshift included. We also test if more than one Gaussian component better characterises the detected absorption features than a single Gaussian. In addition, the redshift of the peak of the candidate line ($z_{\rm HI}$) and corresponding optical velocity peak ($\nu_{\rm peak}$), the peak optical depth ($\tau_{\rm peak}$), the integrated optical depth of the line ($\tau_{\rm int}$), and the line width are computed through FLASHfinder. 

For each detection, we also compute the \HI\ column density using Equation~\ref{eq1} for ID1 and the low-optical-depth approximation Equation~\ref{eq1c} for the remaining three detections. For ID1, high optical depth means that the optically thin gas assumption ($\tau(v) \ll 1$) used to derive Equation~\ref{eq1low}  does not apply and would lead to an underestimate of the column density. For the other three detections, we use Equation~\ref{eq1c} in order to facilitate comparisons (see  Section~\ref{sec:comparison}) with the results of previous \HI\ absorption surveys that also assumed optically thin gas. We assume $f = 1$ for all our detections.

\subsection{Galaxy parametrisation}

Global properties of the host galaxies of \HI\ absorption detections, such as star formation rate (SFR) and stellar mass ($M_*$), are estimated using the spectral energy distribution (SED) fitting code {\sc Bagpipes} \citep{carnall2018} and the non-parametric star formation history modelling of \cite{iyer2019}. A full discussion for LADUMA \HI\ detections is forthcoming (Cook et al., in prep); however, an overview of the fitting process is given here. Parameters are estimated using pan-chromatic UV through submillimeter photometric data, sampled using the nested sampling code M{\sc ulti}N{\sc est} \citep{Feroz:2008xx}. Photometry comes from a variety of surveys/instruments, and only a single photometric point is used when there are redundant measurements of sources within 2" of each other --- favouring, e.g., photometry from a higher-resolution dataset in a particular wavelength range. This approach prevents the unintentional overweighting of a specific wavelength range (and thereby underweighting of other ranges). Ultraviolet data are obtained from \textit{GALEX} \citep{haberzettl2012}, AstroSat \citep{saha2024}, and \textit{Swift} \citep{nagaraj2021a}. Given overlapping available data, the AstroSat F157W filter is prioritised over the \textit{GALEX} FUV filter due to increased resolution and depth, while \textit{Swift} W2, M2, and W1 filters are prioritised over the N242W/NUV filters of \textit{GALEX}/AstroSat when available, due to their finer sampling of the NUV wavelengths. Optical data are obtained from \citet{Varadaraj2023,Stylianou2026} using data from the VST Optical Imaging of the CDFS and ES1 Fields (VOICE) survey \citep[$u$, $g$, $r$, $i$;][]{vaccari2016} and Hyper-Suprime Cam (HSC; $g$, $r$, $i$). When photometry is available from both surveys, VOICE photometry is chosen. The NIR bands come from the same to-be-released catalogue and are from the VISTA Deep Extragalactic Observations (VIDEO) survey \citep[$Y$, $J$, $K_s$;][]{jarvis2013}, with $Z$-band photometry coming from HSC. \textit{Spitzer} IRAC channels 1 and 2 come from the \textit{Euclid} prep program Cosmic Dawn \citep{euclidcollaboration2022}, while channels 3 and 4, along with \textit{Spitzer} MIPS data, come from the Spitzer Wide-field Infrared Extragalactic (SWIRE) survey \citep{lonsdale2003}. Finally, \textit{Herschel} PACS and SPIRE data are obtained from the Herschel Extragalactic Legacy Project \citep[HELP;][]{Shirley2021}.

Prior choices are validated by fitting mock photometry before the main fits, as well as tests using the Bayesian evidence as calculated by M{\sc ulti}N{\sc est} post-fitting. Three of our detections are fit with optical spectroscopic redshifts, with the fourth using the LADUMA H{\sc i} absorption redshift. The final fits catalogue is verified by examining whether posteriors are driven by priors or data (each detection shows data-driven posteriors), and whether known relations such as the star-forming main sequence and H{\sc i} scaling relations are recovered. This SED fit catalogue for all CDFS sources will be extended out to redshift $z\sim1.4$, and will be made publicly available with the pending paper (Cook et al.) describing the full fitting process and results. 

{\sc Bagpipes} now contains a basic AGN modelling component handled as a broken power law with broad H$\alpha$ and H$\beta$ components \citep{carnall2023}. The four galaxies in this study were fit both with and without the AGN component. In all cases, the effect on the parameter estimations was negligible, implying that the presence of an AGN component is not favoured by the data. We note that \citet{Pacifici2023} found that SED modelling choices lead to uncertainties in stellar mass and SFR of $\sim 0.1$ and 0.3~dex respectively. 

\section{Results}\label{sec:results}

\begin{figure*}
\centering{\includegraphics[width=0.49\linewidth]{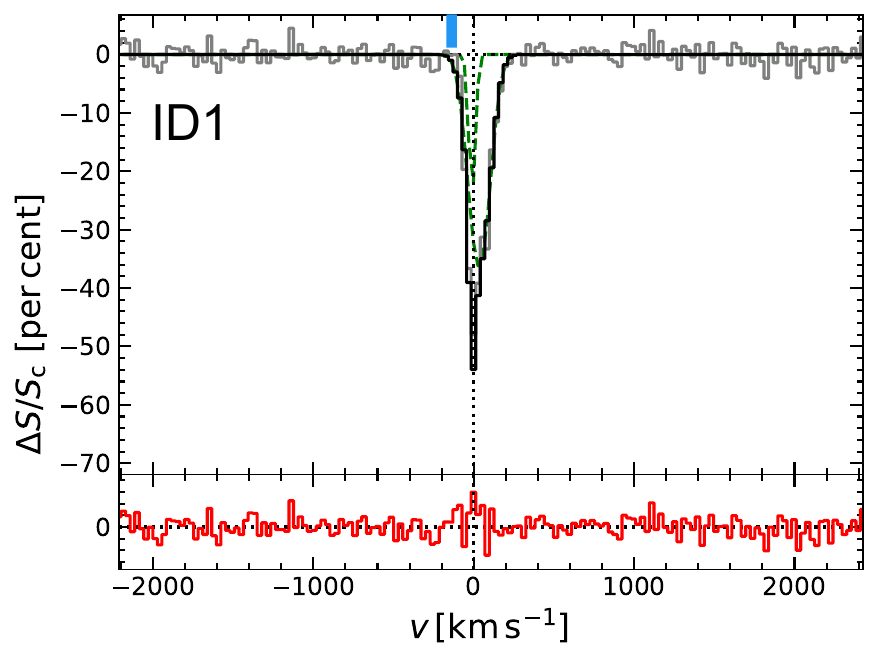}}%
\centering{\includegraphics[width=0.49\linewidth]{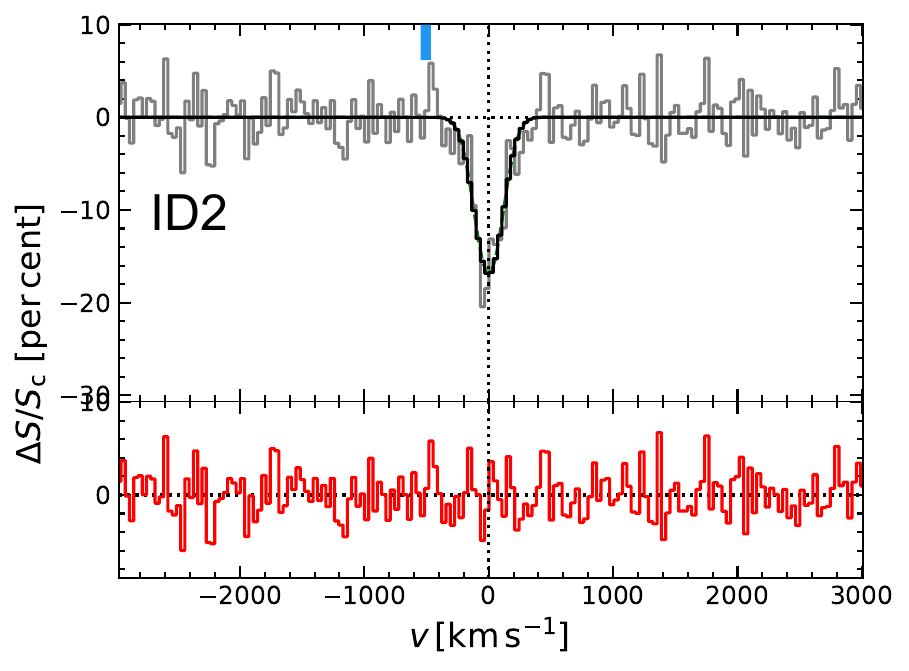}}
\centering{\includegraphics[width=0.49\linewidth]{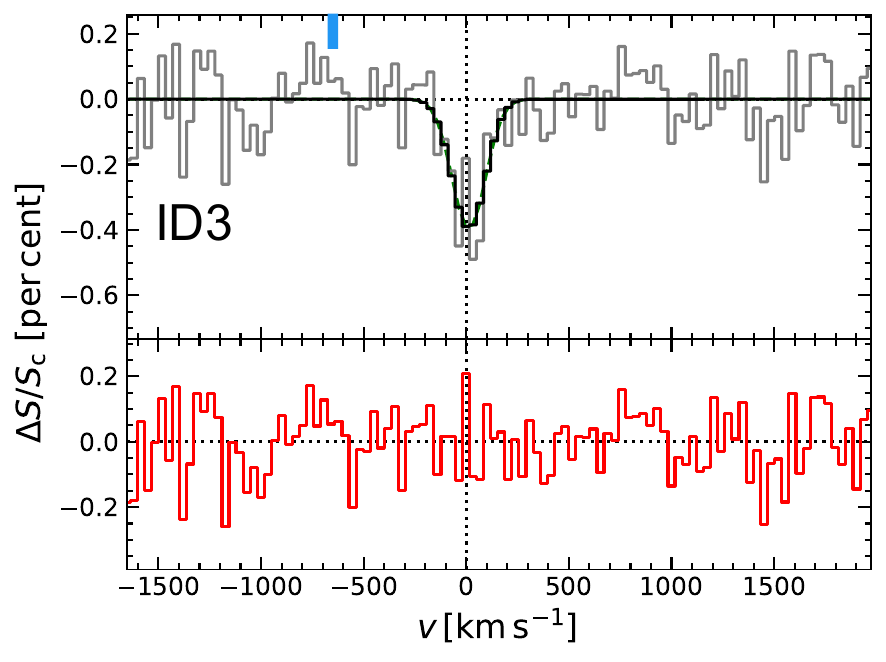}}%
\centering{\includegraphics[width=0.49\linewidth]{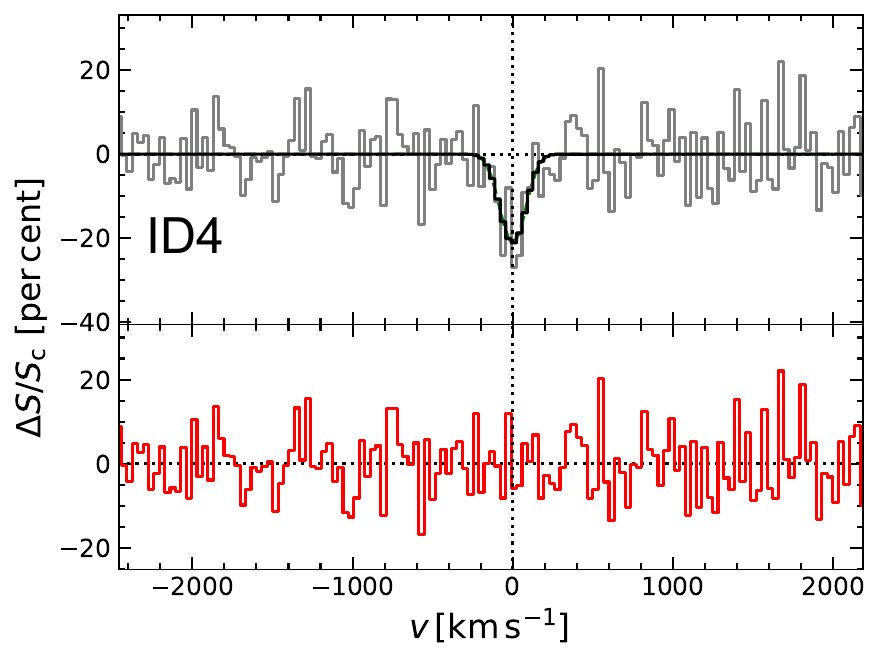}}
\caption{Fitted Gaussian profiles for the four \HI\ absorption candidates identified in the LADUMA field (IDs 1, 2, 3, and 4 shown in the upper left, upper right, lower left, and lower right, respectively), plotted as fractional absorption (fraction of flux divided by continuum flux $\Delta S/S_{\rm c}$) against optical velocity ($v$) defined relative to the deepest depth of the fitted \HI\ absorption feature(s) in the LSRK reference frame. The upper panel of each figure from FLASHfinder plots the input spectrum in grey and the fitted Gaussian profile(s) as green dashed lines, with the sum of all fitted Gaussian profiles as a solid black line. Blue rectangles at the top indicate optical spectroscopic redshifts (none available for ID4), although we note the large uncertainties in these measurements for ID2 and ID3 of over 1,000~km\,s$^{-1}$, and uncertainty about the primary optical host for ID3 (see Section~\ref{sec:detect3}). The lower panels show the residual spectra (spectrum minus fit).}
\label{fig:HIabs_flashfinder}
\end{figure*}

\begin{figure*}
\centering{\includegraphics[width=0.49\linewidth]{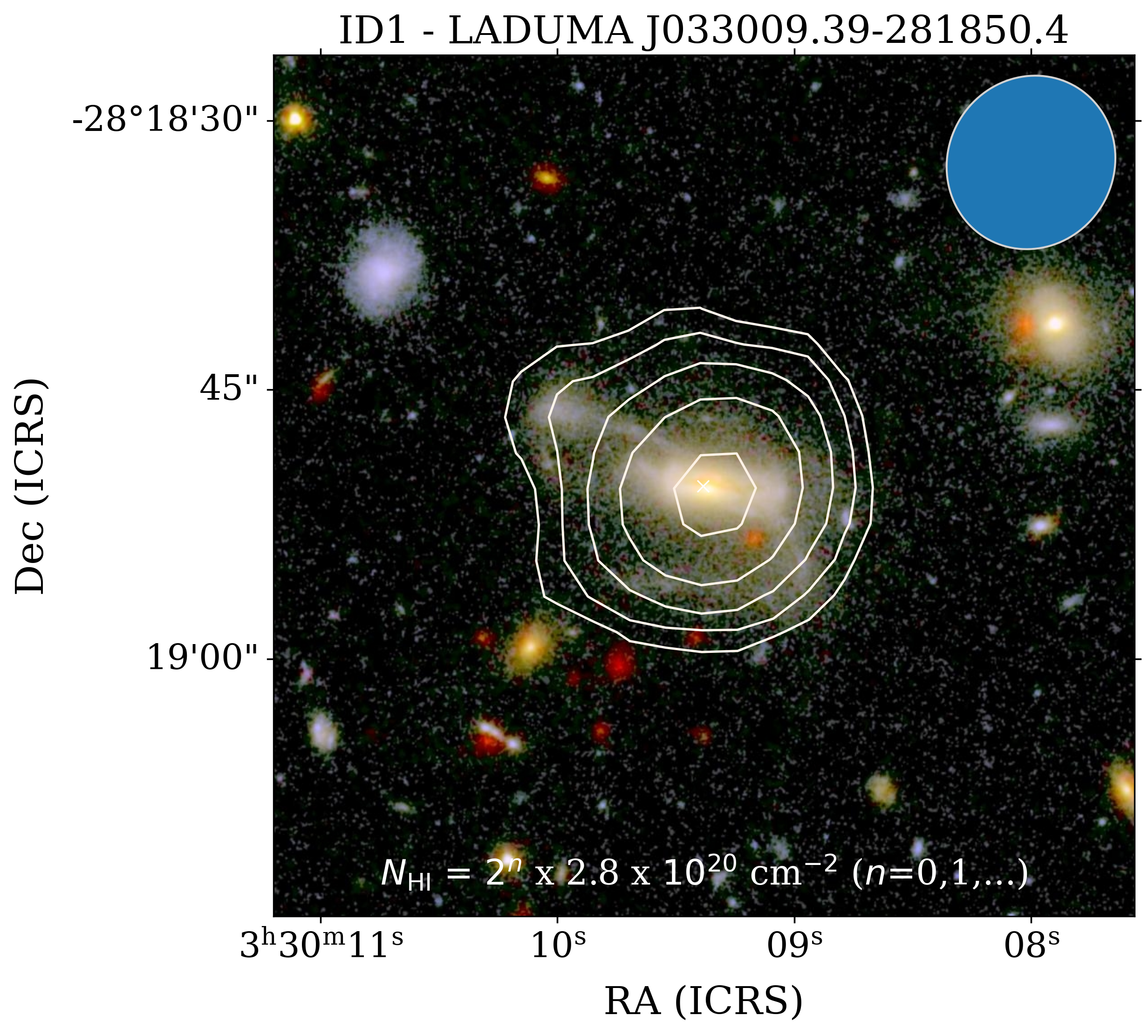}}
\centering{\includegraphics[width=0.49\linewidth]{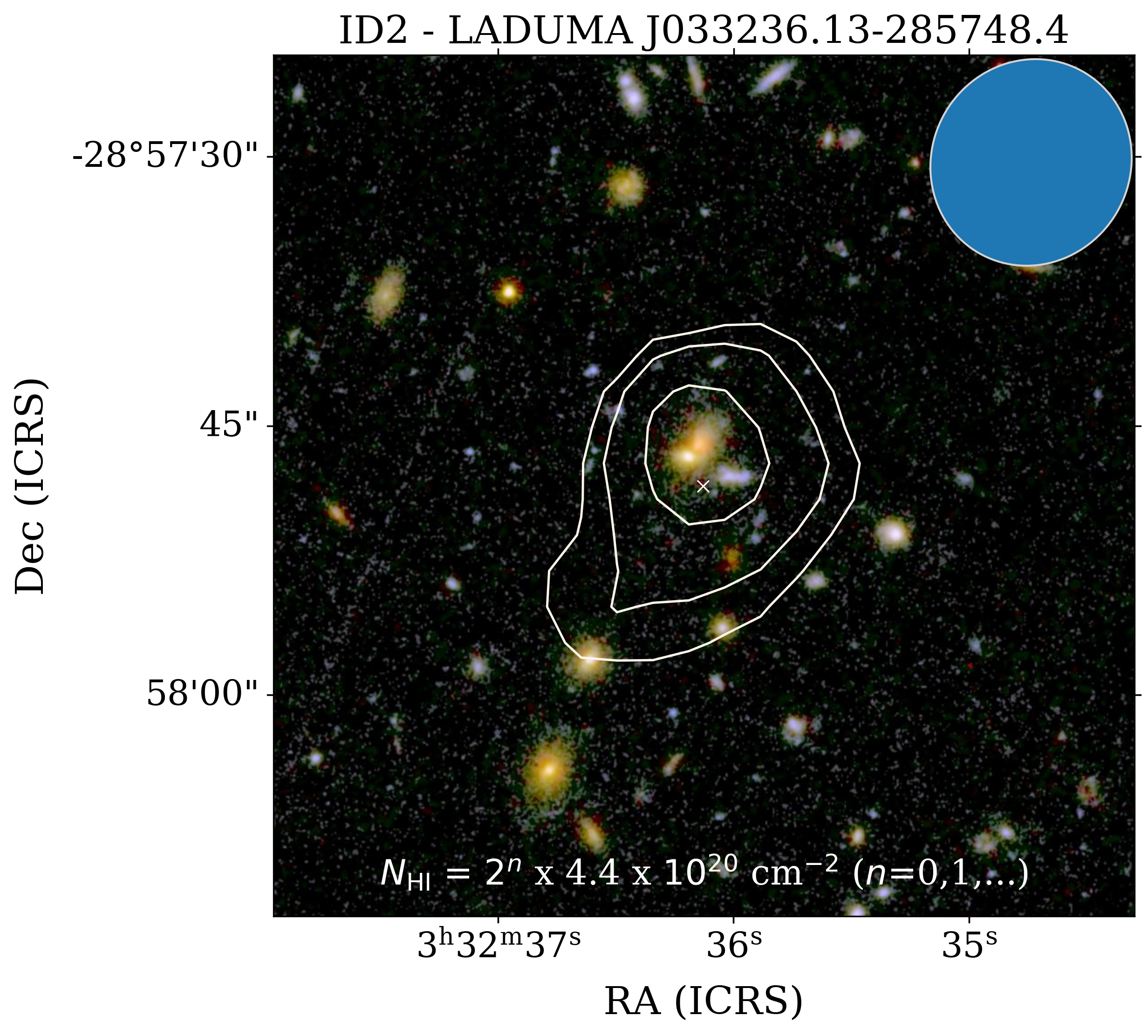}}
\centering{\includegraphics[width=0.49\linewidth]{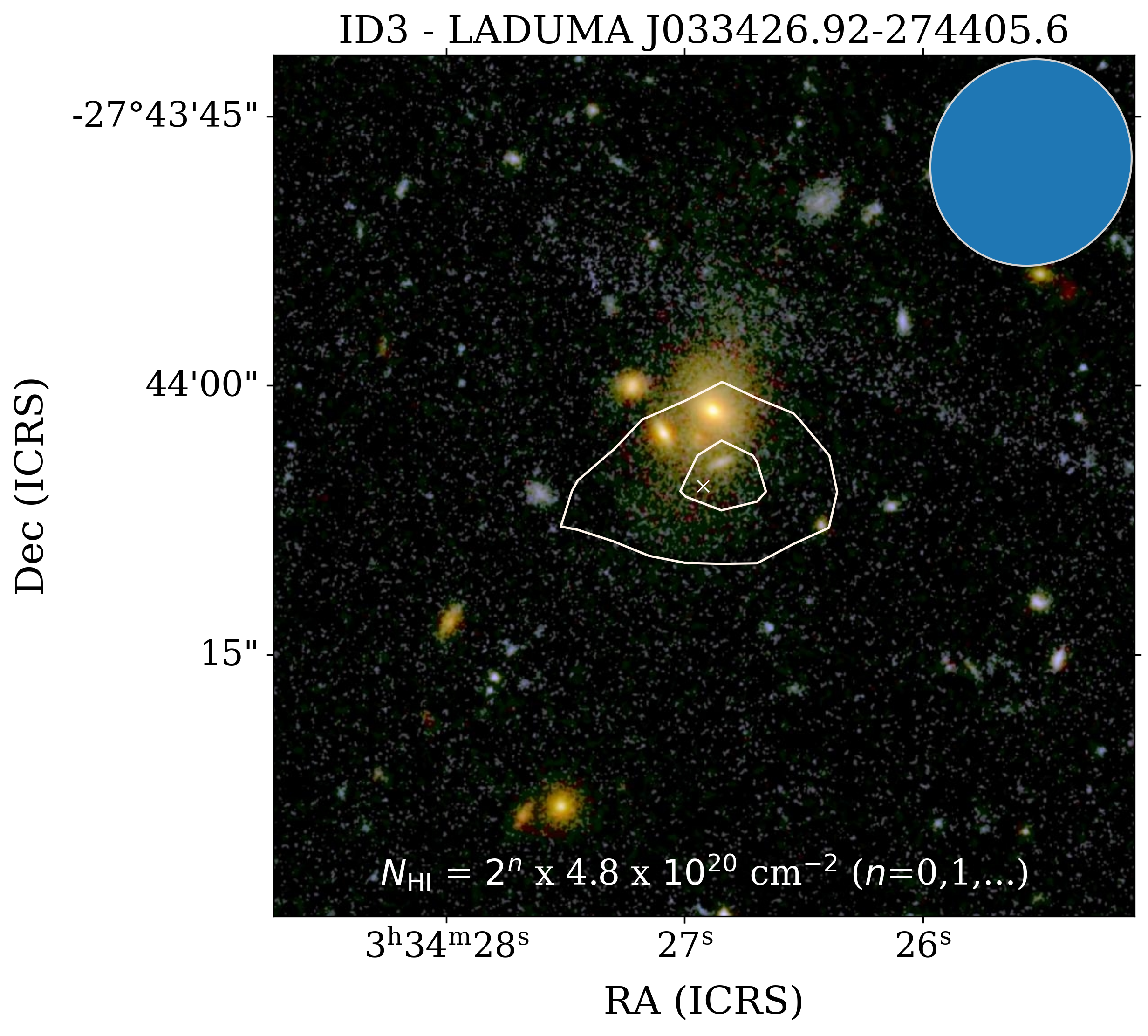}}
\centering{\includegraphics[width=0.49\linewidth]{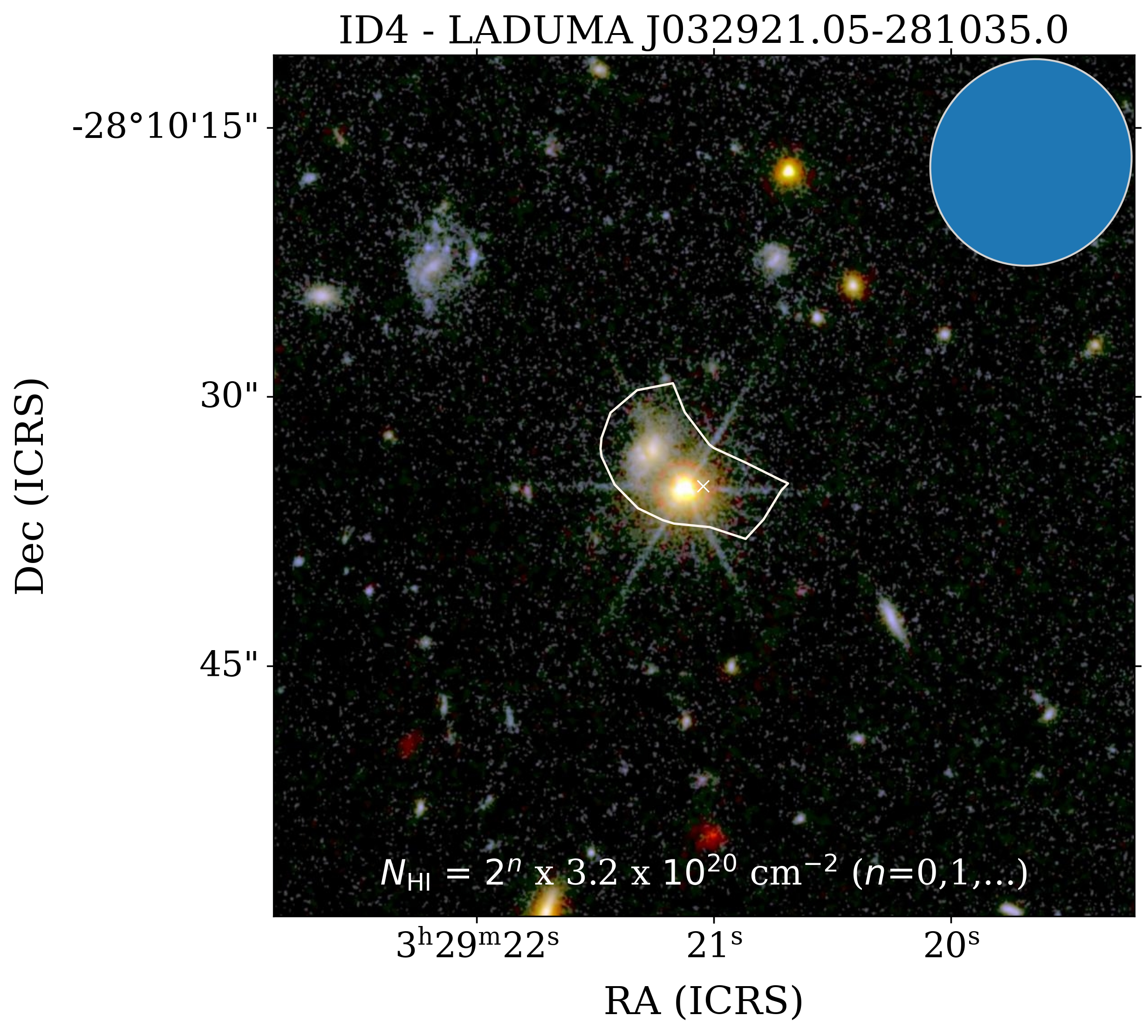}}
\caption{SoFiA image pipeline (SIP) outputs of the (inverted) \HI\ absorption candidates, laid out as in Figure~\ref{fig:HIabs_flashfinder}. \HI\ absorption contours (in \HI\ column density, performed on the non-primary beam corrected cubes) are overlaid on Euclid Quick Data Release 2 imaging. No \HI\ emission is seen at/near the positions of \HI\ absorption detections. ID1 (upper left) has a radio beam of (major axis, minor axis, position angle) 9.81", 9.26", -30.77$^{\circ}$, and IDs 2, 3, and 4 (upper right, lower left, and lower right, respectively) have a radio beam of 11.66", 11.07", -30.25$^{\circ}$. Pixels are 2" in size in all cubes. The lowest contour, corresponding to $n = 0$ in the column density text in each panel, is between $3-4\sigma$ significance for the cube on which SoFiA was run \citep{Hess2022}. Linear scales for each image at the \HI\ absorption redshift correspond to 4.4, 6.6, 6.6, and 6.4~kpc/" for IDs 1--4, respectively.}
\label{fig:HIabs_SIP}
\end{figure*}

\begin{figure*}
\centering{\includegraphics[width=0.49\linewidth]{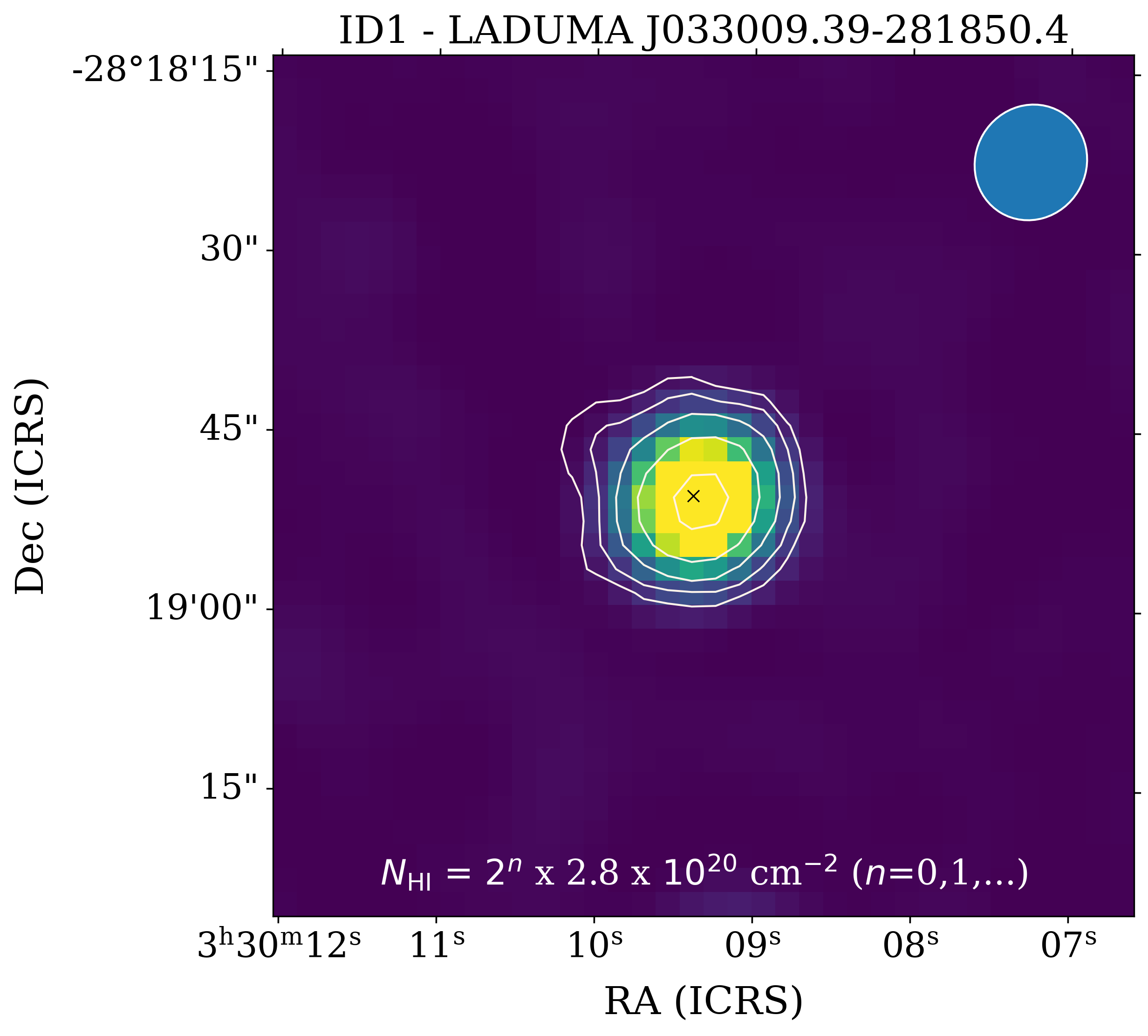}}
\centering{\includegraphics[width=0.49\linewidth]{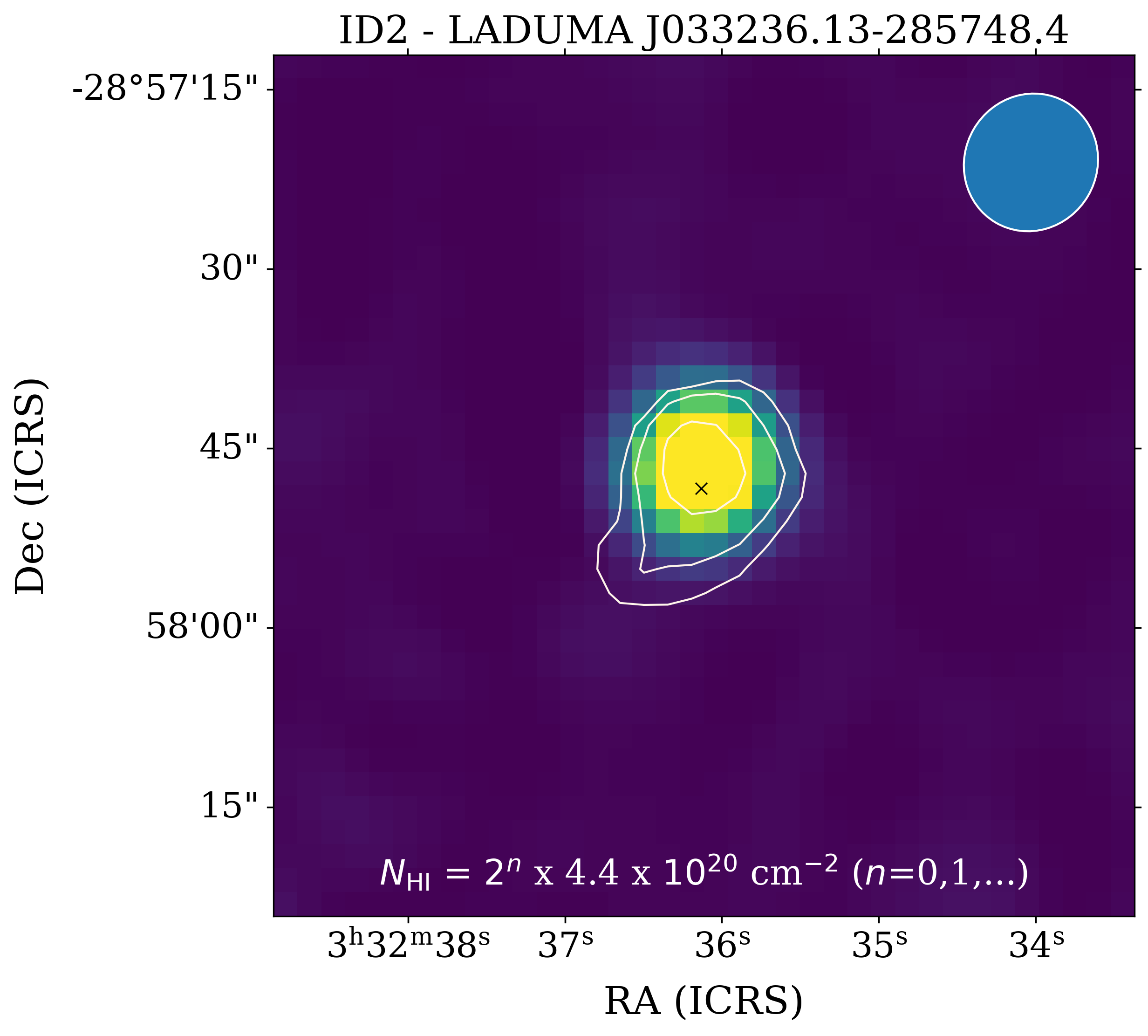}}
\centering{\includegraphics[width=0.49\linewidth]{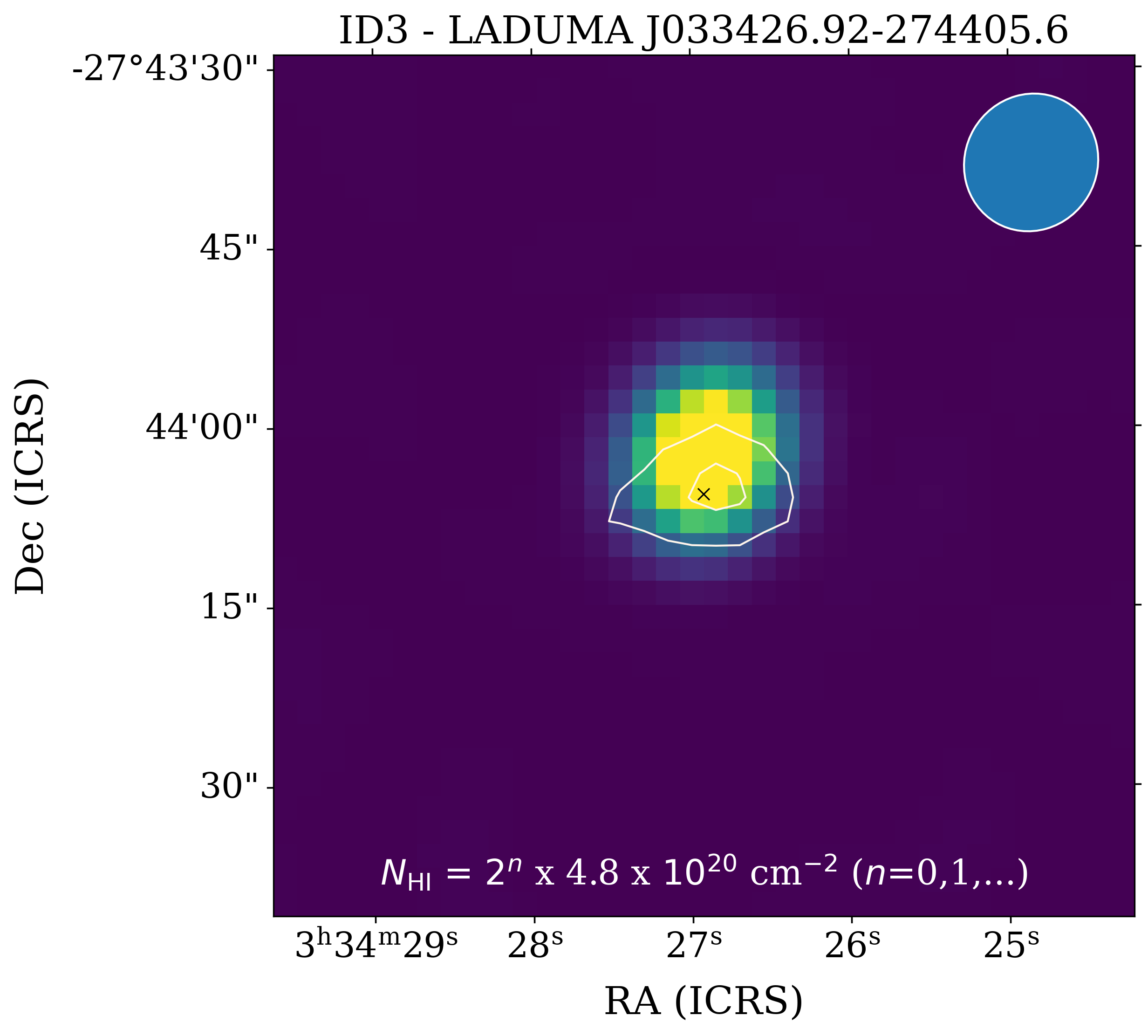}}
\centering{\includegraphics[width=0.49\linewidth]{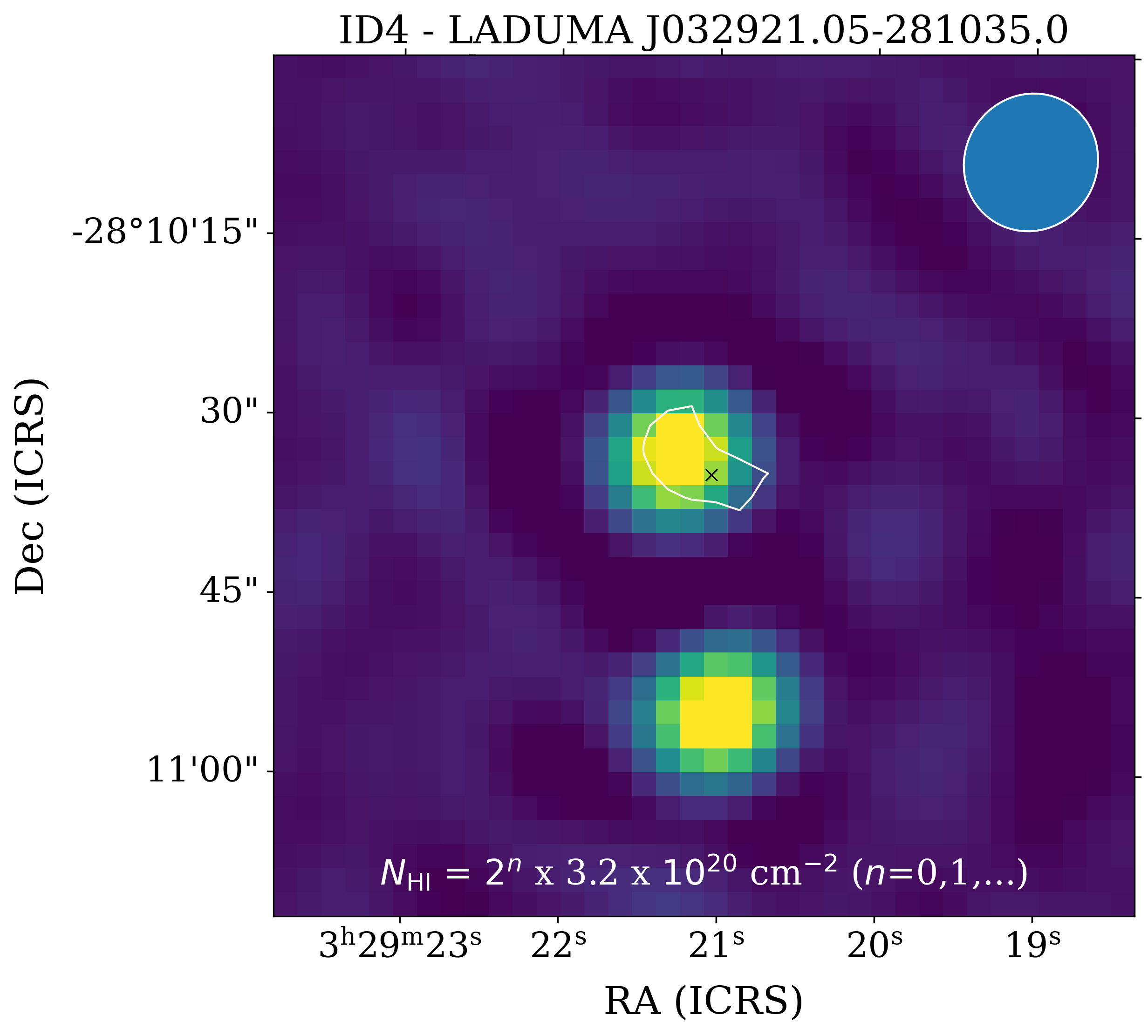}}
\caption{As in Figure~\ref{fig:HIabs_SIP}, but with \HI\ absorption contours overlaid on radio continuum imaging from LADUMA.} 
\label{fig:HIabs_SIP_cont}
\end{figure*}

\begin{figure*}
\centering{\includegraphics[width=0.7\linewidth]{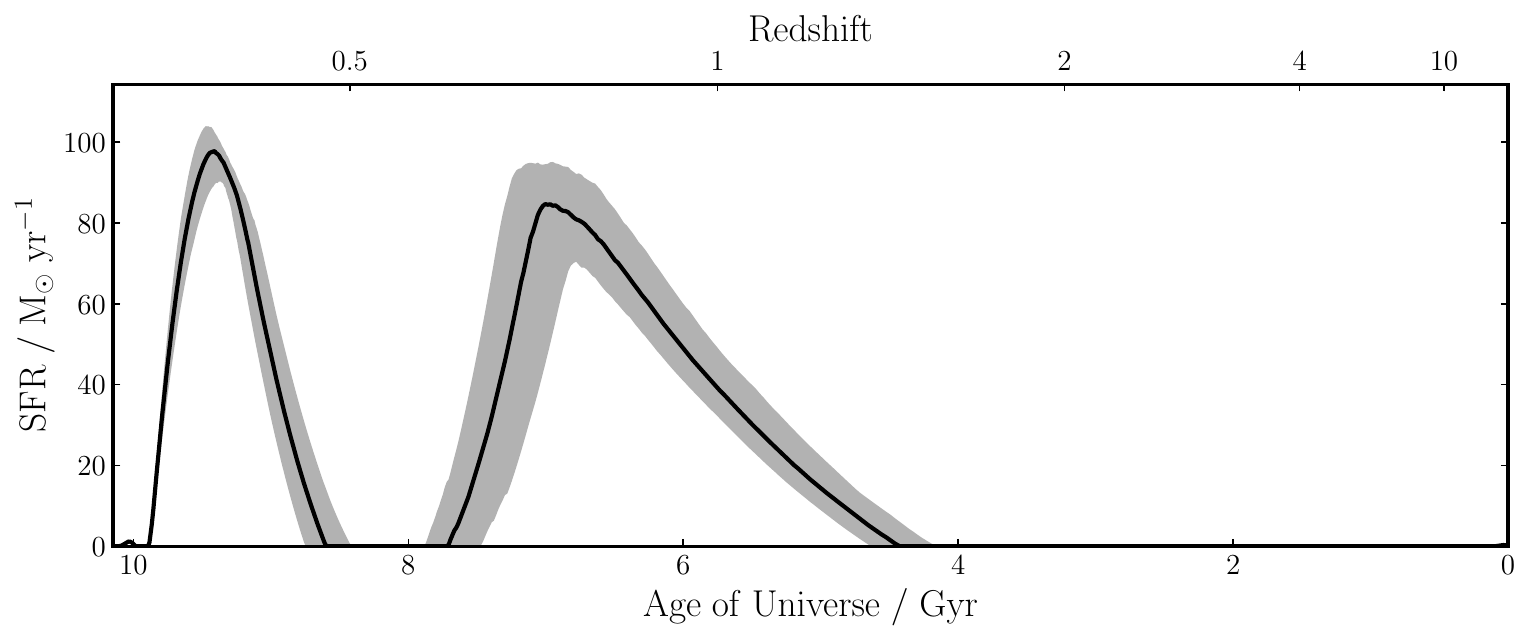}}
\centering{\includegraphics[width=0.7\linewidth]{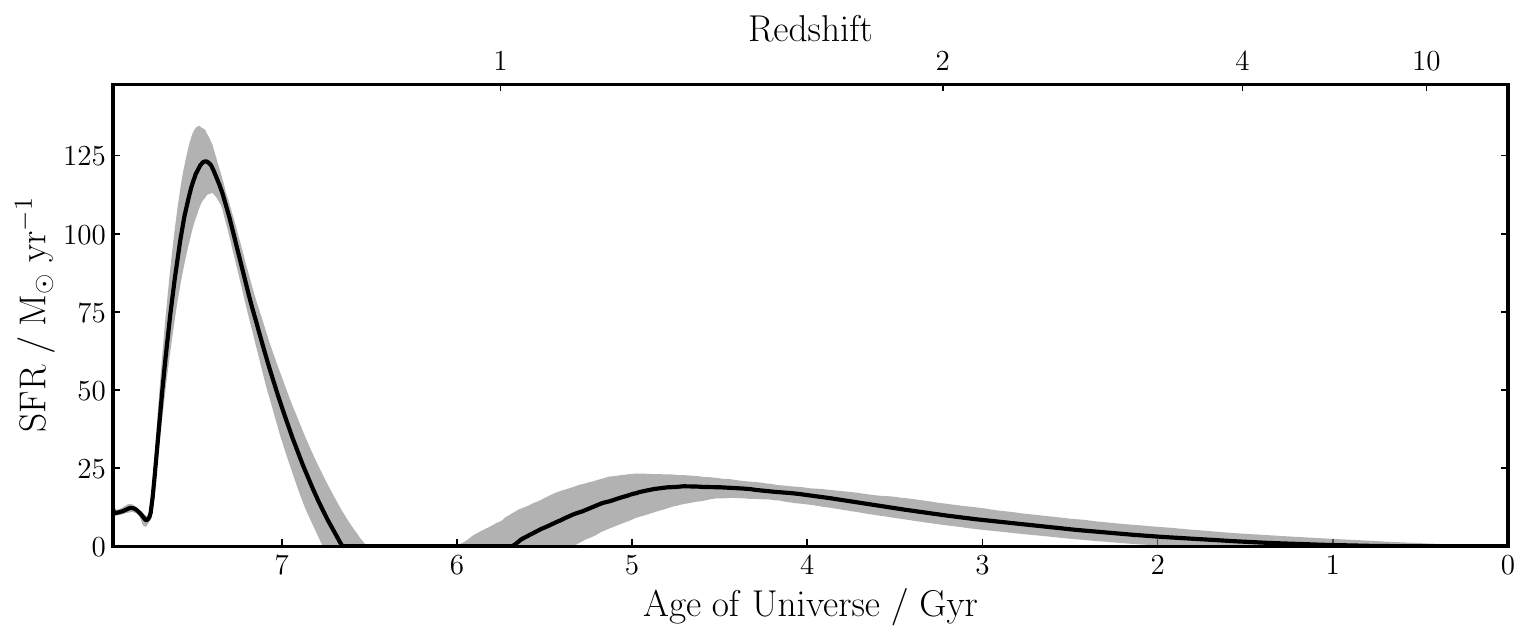}}
\centering{\includegraphics[width=0.7\linewidth]{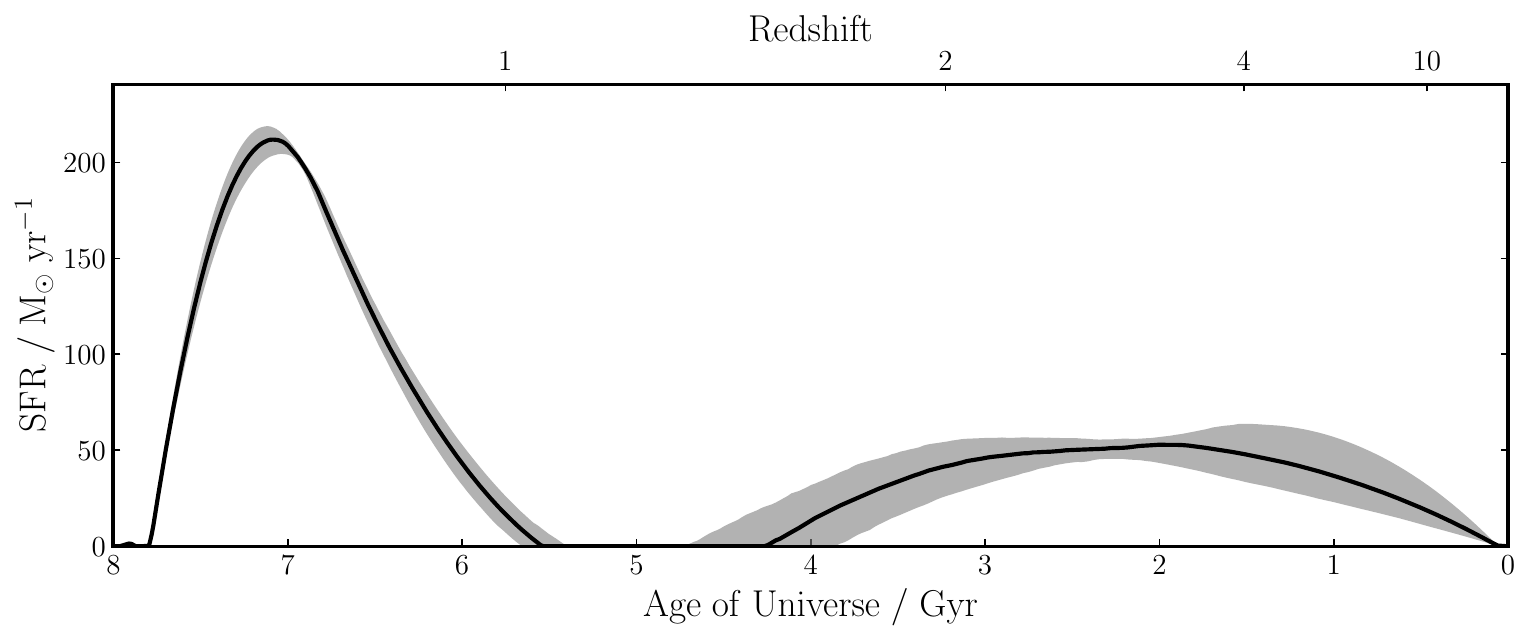}}
\centering{\includegraphics[width=0.7\linewidth]{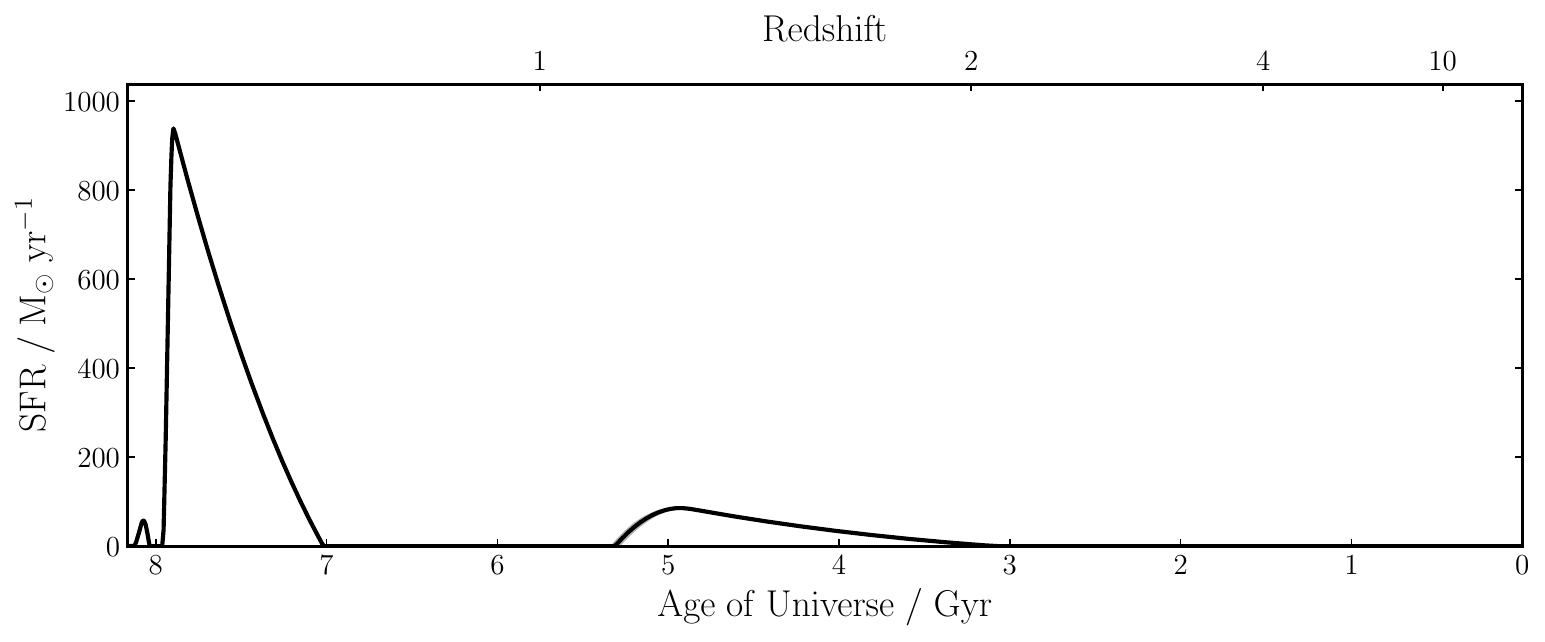}}
\caption{Star formation histories (SFHs) for the optical hosts determined using {\sc Bagpipes}. From top to bottom, SFHs are shown for ID1, ID2, ID3, and ID4. We note for ID3 that the host of the \HI\ absorption feature is assumed to be WISEA\,J033426.92$-$274401.5.}
\label{fig:SFH}
\end{figure*}

We report four detections of \HI\ absorption in the first 130 hours of LADUMA data. We give the FLASHfinder outputs (in units of 
fractional absorption versus optical velocity) for each detection in Figure~\ref{fig:HIabs_flashfinder}, where the spectrum extracted from the peak brightness pixel of each radio continuum source is shown in grey, fitted Gaussian components by FLASHfinder are shown in green, the combined fits are shown in black (overlapping the green line for ID2-4), and residual spectra (spectrum $-$ combined fit) are shown in red in the lower panels. The radio continuum source properties are given in Table~\ref{tab:hostinfo}, including the optical spectroscopic redshift if available, and radio source flux densities from MIGHTEE \citep{Hale2025} (or, for ID2, LADUMA self-calibration imaging), RACS \citep{Hale2021,Duchesne2023}, and the Australia Telescope Large Area Survey at 1.4 GHz \cite[ATLAS;][]{Hales2014}. The Spitzer Spectroscopic Data Fusion collection of spectroscopic redshift catalogues \citep{Vaccari2026} for widely studied extragalactic survey fields, including CDFS, was used as a basis for a literature redshift search.

The FLASHfinder reported measurements, as well as the peak brightnesses from which the spectra were taken, and the corresponding \HI\ column densities, are given in Table~\ref{tab:linefinder}. In Table~\ref{tab:bagpipes}, we list the stellar masses, SFRs, and sSFRs of the host galaxies as derived by {\sc Bagpipes}. In each case, the star formation history suggests an increase of SFR 1--3 Gyr ago before rapid quenching in each host, which we have confirmed does not appear to be the case for the majority of LADUMA \HI\ {\it emission} detections (Cook et al., in prep.). We present the star formation history (SFH) for each host in Figure~\ref{fig:SFH}. Lastly, in Figure~\ref{fig:HIabs_SIP} we present optical imaging from the Dark Energy Camera Legacy Survey \cite[DECaLS;][]{Dey2019}, on which we overlay the contours of (inverted) \HI\ absorption generated through the `optifind' mode of the Source Finding Algorithm 2.0 \cite[SoFiA;][]{Serra2015,Westmeier2021} program with the invert parameter set to true, for non-primary beam corrected cubes. These figures were generated through the SoFiA Image Pipeline \cite[SIP;][]{Hess2022}. Other products from SIP such as position-velocity diagrams were inspected, with no artefacts identified. 

All of our \HI\ absorption detections 
are seen toward seemingly compact (no extended lobes) radio galaxies, 
although the extent of the radio continuum is often larger (up to $\sim$2 times) than the resolving radio beam. It is possible that the continuum emission is due to confusion or blending of adjacent sources; at our depths, 
the continuum image is confusion-limited \citep[as are overlapping single-track pointings in other MIGHTEE fields;][]{Heywood2022,Hale2025}. 
Higher resolution continuum imaging would help confirm this possibility for each detection. We next describe attributes of each \HI\ absorption detection and its host galaxy (or galaxies). 

\begin{table*}
\addtolength{\tabcolsep}{-0.18em}
\begin{tabular}{llllllllll}
ID & Host name & Peak flux pixel position & $z_{\rm opt}$ & $z_{\rm HI}$ & $S_{\rm MeerKAT}$ & $S_{\rm RACS}$ & $S_{\rm ATLAS}$ \\
  &  &  &   & & mJy (1.4 GHz) & mJy (0.89 GHz) & mJy (1.4 GHz) \\
\hline
1  & WISEA J033009.35-281850.5 & 3:30:09.395 --28:18:50.45 & 0.2893 $\pm$ 0.0002 & 0.28987 & 2.710 ± 0.004  & 3.785 $\pm$ 1.066 & 2.509  $\pm$ 0.124 \\ 
2  & WISEA J033236.15-285746.6 & 3:32:36.189 --28:57:47.08 & 0.56555 $\pm$ 0.00470 & 0.56727 & 2.101 $\pm$ 0.006 & 2.225 $\pm$ 0.818 & -- \\
3  & WISEA J033426.92-274401.5 & 3:34:26.843 --27:44:01.89 & 0.56200 $\pm$ 0.00469 & 0.56420 & 63.53 $\pm$ 0.03 & 76.95$\pm$5.90 & 51.7$\pm$1.8 \\ 
4  & WISEA J032921.13-281035.1 & 3:29:21.321 --28:10:32.87 & -- & 0.53737 & 0.460~$\pm$~0.005 & -- & 0.299~$\pm$~0.038 & \\ 
\hline
\end{tabular}
\caption{Table describing the four \HI\ absorption detections and their hosts. We give the \HI\ absorption ID, the optical host name, the centre of the pixel used to extract the spectrum 
corresponding to the peak brightness 
of the radio continuum source (or in ID3's case, the peak absorption), the optical spectroscopic redshift if available, the \HI\ absorption redshift derived from the `peak' optical depth, and the integrated flux densities from the MIGHTEE continuum survey \citep{Hale2025} (or for ID2, the LADUMA self-calibration continuum image), RACS \citep{Hale2021}, and ATLAS surveys \citep{Hales2014,Franzen2015}, where available. Optical redshift uncertainties are taken from published average quoted uncertainties from the spectroscopic survey. 
$z_{\rm HI}$ uncertainties are given in Table~\ref{tab:linefinder}.}
\label{tab:hostinfo}
\end{table*}

\begin{table*}
\begin{tabular}{lllllllll}
ID & $S_{\rm peak\,pixel}$ & $z_{\rm H\,I}$ & $v_{\rm peak}$ & $\tau_{\rm peak}$ & $\tau_{\rm int}$ & ${\rm log}_{\rm 10}\,(N_{\rm H\,I}\,T_{\rm spin}^{-1}/$ & Linewidth  & ln(B) \\ 
  & mJy\,beam$^{-1}$ & &  km\,s$^{-1}$ & \%  & km\,s$^{-1}$ & cm$^{-2}$ K$^{-1})$  & km\,s$^{-1}$ &  \\
  \hline
1 & 3.21 & $0.28987\substack{+0.00008 \\ -0.00008}$ & $86\,862\substack{+1 \\ -2}$ & 56.31$\substack{+0.03 \\ -0.02}$ & 129.6$\substack{+3.1 \\ -2.9}$ & 20.37$\substack{+0.01 \\ -0.01}$ & 141$\substack{+7 \\ -5}$ & 1484.43$\pm$1.00 \\ 
2 & 2.20 & $0.56727\substack{+0.00015 \\ -0.00014}$ & $170\,060\substack{+22 \\ -19}$ & 18.62$\substack{+0.02 \\ -0.02}$ & 52.1$\substack{+4.8 \\ -4.3}$ & 19.98$\substack{+0.04 \\ -0.04}$ & 289$\substack{+33 \\ -32}$ & 114.25$\pm$0.02  \\ 
3 &  63.0 & $0.56422\substack{+0.00015 \\ -0.00019}$ &  $169\,153\substack{+22 \\ -35}$ & 0.30$\substack{+0.06 \\ -0.06}$ & 0.64$\substack{+0.13 \\ -0.12}$ & 18.07$\substack{+0.08 \\ -0.09}$ & 213$\substack{+56 \\ -41}$ & 12.16$\pm$0.18 \\ 
4 & 0.56 & $0.53737\substack{+0.00015 \\ -0.00023}$ & $161\,106\substack{+24 \\ -47}$ & 23.82$\substack{+6.55\\ -5.77}$& 44.1$\substack{+12.0 \\ -10.9}$ & 19.91$\substack{+0.12 \\ -0.11}$ & 206$\substack{+86 \\ -57}$ & 6.84$\pm$0.25\\  % 
\hline
\end{tabular}
\caption{Derived parameters of the \HI\ absorption fits 
obtained with the FLASHfinder code. ID1 was best fit by two Gaussian components, while all other sources were best fit by a single component. We give the peak brightness of the source from the LADUMA continuum imaging, \HI\ absorption redshift, optical velocity corresponding to the peak optical depth, the peak optical depth $\tau_{\rm peak}$ 
(which in the optically thin limit equals the highest fractional absorption $A$), 
integrated optical depth, the column density (divided by spin temperature $T_{\rm spin}$ with the assumption of a covering factor of 1), the linewidth, and the natural log of the Bayes factor from the best fit found by FLASHfinder. We note that ID1-3 are detected towards continuum sources larger than the radio beam, and are potentially susceptible to confusion.}
\label{tab:linefinder}
\end{table*}

\begin{table}
\centering
\begin{tabular}{llll}
ID & ${\rm log}_{\rm 10}\,(M_{*}/$ & SFR & ${\rm log}_{\rm 10}\,({\rm sSFR}/$ \\
  & $M_{\odot})$ & $M_{\odot}$\,yr$^{-1}$ & yr$^{-1}$)  \\
  \hline
1 & 11.06$\substack{+0.01 \\ -0.01}$  & 0.21$\substack{+0.05 \\ -0.04}$ & -11.73$\substack{+0.11 \\ -0.09}$  \\ 
2 & 10.84$\substack{+0.01 \\ -0.01}$  & 11.26$\substack{+1.14 \\ -0.94}$ & -9.75$\substack{+0.04 \\ -0.04}$  \\ 
3* & 11.35$\substack{+0.01 \\ -0.01}$  & 0.48$\substack{+0.06 \\ -0.04}$ & -11.66$\substack{+0.03 \\ -0.05}$  \\ 
4 & 11.46$\substack{+0.01 \\ -0.01}$  & 19.13$\substack{+0.38 \\ -0.32}$ & -10.18$\substack{+0.01 \\ -0.01}$  \\ 
\hline
\end{tabular}
\caption{Derived values for $M_{*}$, SFR, and sSFR for the host galaxies of our \HI\ absorption detections as obtained with {\sc Bagpipes}. For ID4, the \HI\ absorption redshift was used in the absence of an optical spectroscopic redshift measurement. Uncertainties represent the 16th and 84th percentile values. We tentatively identify ID3 with WISEA\,J033426.92$-$274401.5, but the true host could be a member of the compact group (at lower declinations) towards which the peak of the \HI\ absorption is seen.  There is insufficient photometry available for the latter source to enable {\sc Bagpipes} fits.}
\label{tab:bagpipes}
\end{table}

\subsection{Notes on individual detections}

\subsubsection{ID1: WISEA J033009.35-281850.5}\label{sec:detect1}

Our deepest \HI\ absorption detection (LADUMA\,J033009.39$-$281850.4) was originally identified visually from the first night of LADUMA observations \citep[i.e., the same dataset examined in][]{Glowacki2022} owing to its high optical depth of $>50\%$. The host has an optical redshift of $0.2893 \pm 0.0002$, which confirms the \HI\ absorption feature is associated with WISEA\,J033009.35$-$281850.5 \citep{Mao2012}.
The radio source has an ATCA 1.4~GHz flux density of 2.409~mJy \citep{Hales2014} and a flux density of 3.785~$\pm$~1.066~mJy in the RACS-low catalogue. The MIGHTEE survey \citep{Hale2025} reports a flux density of $2.710 \pm 0.004$\,mJy in the low-resolution catalogue. 

\citet{Mao2012} identify this galaxy as having an emission-line spectrum whose line ratios are indicative of AGN activity (`AGNe'), a characteristic of high-excitation radio galaxies (HERGs), which are believed to be fuelled by cold-mode accretion. Stellar streams evident from DECaLS imaging (Figure~\ref{fig:HIabs_SIP} top-left panel) indicate that the host is disturbed, and that a recent interaction or merger event may have occurred. This potential merger/interaction event could be the cause of the cold \HI\ gas we detect in absorption. 
WISEA\,J033009.35$-$281850.5 has a stellar mass of ${\rm log}_{\rm 10}\,(M_*/M_\odot) = 11.06 \pm 0.01$ and a star formation rate (SFR) of $0.21^{+0.05}_{-0.04}\,M_{\odot}\,{\rm yr}^{-1}$. 
These measurements mark the host of ID1 as a quiescent galaxy rather than a star-forming system on the specific SFR (sSFR)-stellar mass relation. We find a value of ${\rm log}_{\rm 10}\,({\rm sSFR}/{\rm yr}^{-1}) = - 11.73$.
The detected \HI\ absorption could be gas accreting onto the supermassive black hole rather than distributed throughout the galaxy disk, which has been quenched following the assumed merger/interaction event (see Figure~\ref{fig:SFH}).

We consider the mid-infrared colour information for WISEA\,J033009.35-281850.5 from the Wide-field Infrared Survey Explorer \cite[WISE;][]{Wright2010} survey. The host has WISE band magnitudes W1, W2, and W3 (at 3.4, 4.6, and 12 $\mu$m, Vega system) of 14.659$\pm$0.028, 14.238$\pm$0.037, and 11.992$\pm$0.163~mag respectively. The resulting W2--W3 colour of 2.246~mag is indicative of broad emission features from polycyclic aromatic hydrocarbons (PAHs), typically traced by the W3 band and found in regions of recent star formation \citep{Lee2013, Cluver2014}. Hence, this host galaxy may have acquired cold gas through a recent merger that we observe through \HI\ absorption, and hence recently triggered star formation before its current quenching, supported by our {\sc Bagpipes} analysis. We also note that in the work by \citet{Chandola2017} \citep[as also discussed by][] {Glowacki2017}, which examined the \HI\ absorption survey carried out by \citet{Gereb2015}, a higher \HI\ absorption detection rate was seen for radio sources with W2--W3~$> 2$~mag. 

Two narrow Gaussian components make up the best fit to the spectrum from FLASHfinder, with a linewidth of 141~km\,s$^{-1}$. The derived ratio of column density to spin temperature, where a covering factor $f$ of 1 can be safely assumed given this absorption feature is derived from the pixel with the peak brightness of the radio continuum, is ${\rm log}_{10}\,(N_{\rm H\,I}\,T_{\rm spin}^{-1}/{\rm cm}^{-2}\,{\rm K}^{-1}) = $ 20.37. 
This high column density is reminiscent of the median column densities found by \citet{Dutta2019} in merging and post-merger systems (${\rm log}_{\rm 10}\,(N_{\rm H\,I}/{\rm cm}^{-2}) = 21.7$ and 21.8, respectively, for assumed 100~K spin temperatures), which exceed those for non-merger systems (${\rm log}_{\rm 10}\,(N_{\rm H\,I}/{\rm cm^{-2}}) = 21.0$). Higher detection rates of \HI\ absorption were also found by \citet{Dutta2019} in merging systems. 

\subsubsection{ID2: WISEA\,J033236.15--285746.6}\label{sec:detect2}

The second detection of \HI\ absorption in the LADUMA observations (LADUMA\,J033236.20$-$285749.3) was obtained using a `guided source finding' approach, in which existing optical spectroscopic redshift information was used to create candidate spectra to search for corresponding \HI\ emission (Naidoo et al., in prep.). WISEA\,J033236.15$-$285746.6 has an optical redshift of 0.56555 from the PRIsm MUlti-object Survey \cite[PRIMUS;][]{Coil2011,Cool2013}, and is also included in the Herschel Extragalactic Legacy Project \cite[HELP;][]{Shirley2021}. The redshift uncertainty of $\Delta z/(1+z) \sim 0.003$ corresponds to $\Delta z = 0.00470$; therefore, the observed central \HI\ absorption redshift of 0.56727 supports an associated detection. We note that the source has an OzDES redshift of 0.56799 \citep{Abbott2021}, slightly higher than the \HI\ absorption redshift. Optical imaging from DECaLS suggests the possibility of two interacting galaxies, which again could be a source of the \HI\ gas detected in absorption. The source has a flux density of $2.225 \pm 0.818$~mJy in RACS-low, and 2.101~mJy in MIGHTEE. 

The absorption profile is best fitted by a single Gaussian component. While there is slight visual evidence of a shallower, broader component within the spectrum (with an optical depth of a few percent), a second component is not currently preferred by the Bayesian approach employed by FLASHfinder. Deeper L-band and UHF-band data will help confirm if there is a shallower absorption feature, e.g., broad `wings' that could be attributed to an outflow. We find an \HI\ column density of ${\rm log}_{10}\,(N_{\rm H\,I}\,T_{\rm spin}^{-1}/{\rm cm}^{-2}\,{\rm K}^{-1}) = 19.98$
and a linewidth of 289~km\,s$^{-1}$, the broadest of our four detections. This column density is again characteristic of merger systems \citep{Dutta2019}, consistent with the available optical imaging. 

Similarly to ID1, for the host of ID2, WISE W1, W2, and W3 band magnitudes of $15.770 \pm 0.038$, $15.873 \pm 0.106$, and $12.200 \pm 0.227$~mag imply a high W2--W3 colour of 3.673~mag. This value is typical of the luminous infrared galaxy (LIRG) population \cite[see figure 12 of][]{Wright2010}, often found to be mergers of two or more gas-rich spiral galaxies. A negative W1--W2 colour, meanwhile, does not suggest the presence of an AGN. 
{\sc Bagpipes} measurements indicate the host is still currently star forming (SFR~$>$11~$M_{\odot}$\,yr$^{-1}$), presumably due to the potential merger system the \HI\ gas is detected against (apparent from the DECaLS imaging in Figure~\ref{fig:HIabs_SIP}), but the reported values from {\sc Bagpipes} could be somewhat contaminated by the merging system identified here.

\subsubsection{ID3: LADUMA\,J033426.80--274405.7}\label{sec:detect3}

\begin{figure*}
\centering{\includegraphics[width=0.55\linewidth,valign=c]{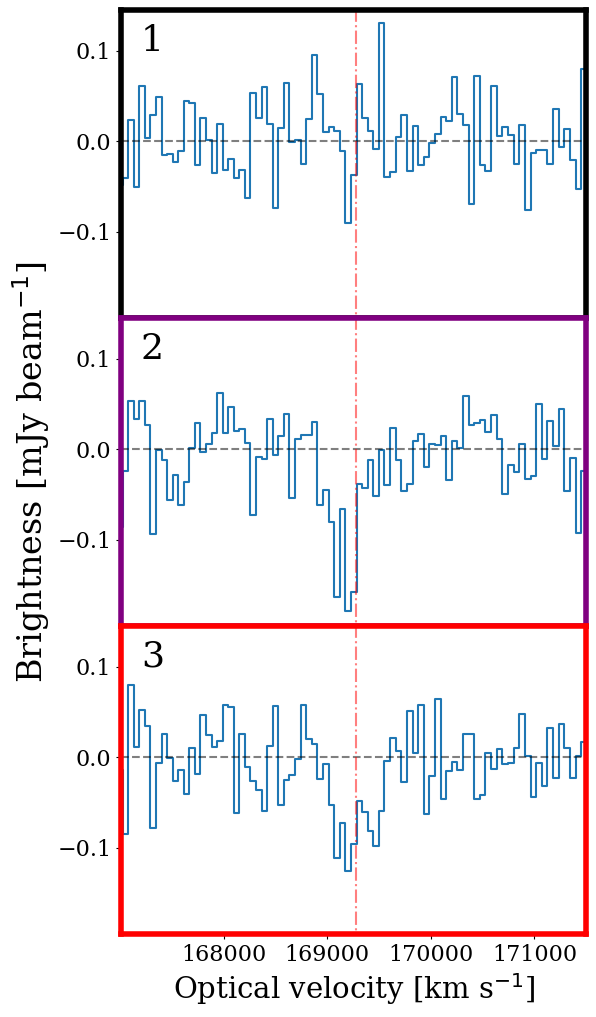}}
\begin{minipage}{.429\linewidth}
\centering{\includegraphics[width=0.99\linewidth]{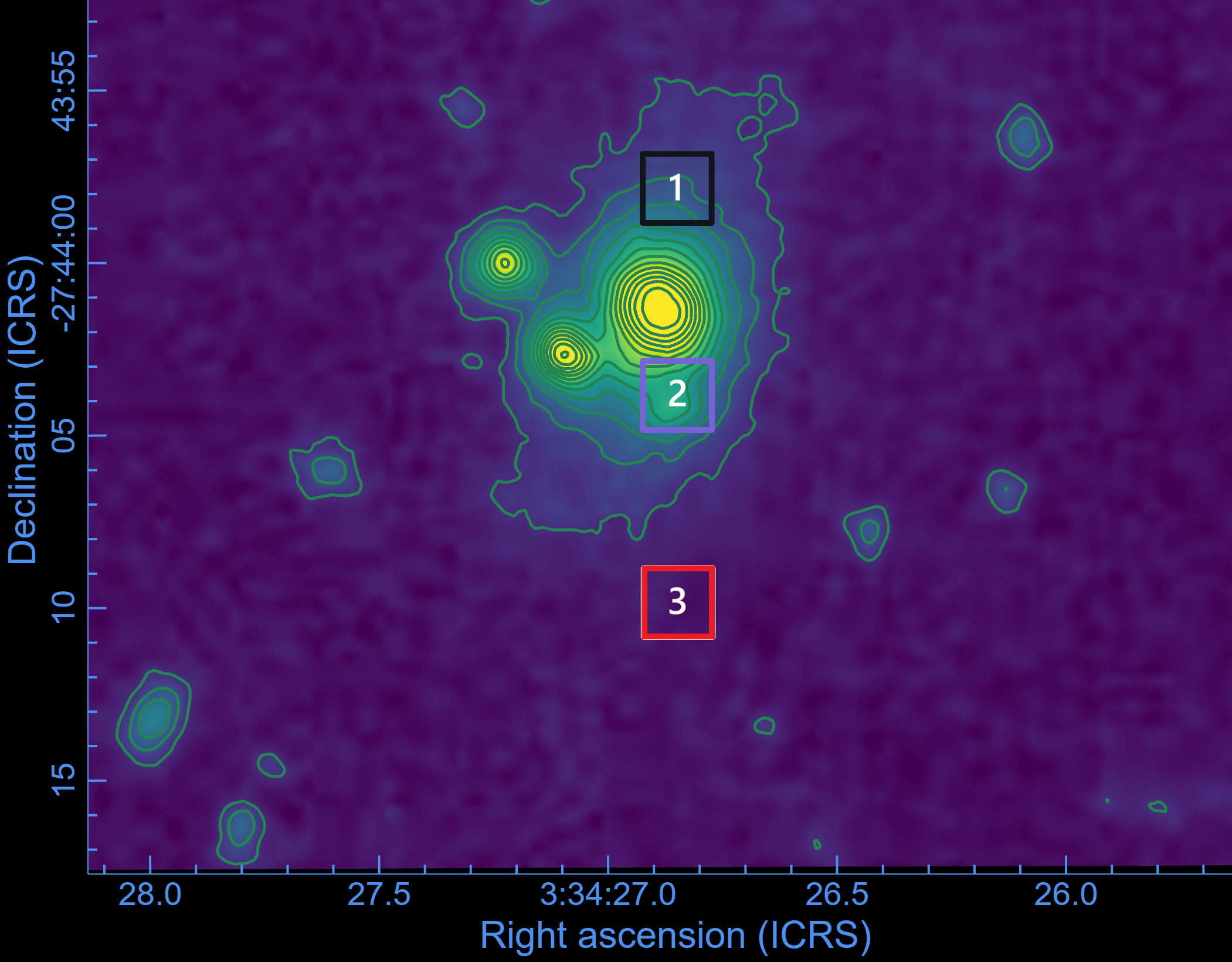}}
\centering{\includegraphics[width=0.99\linewidth]{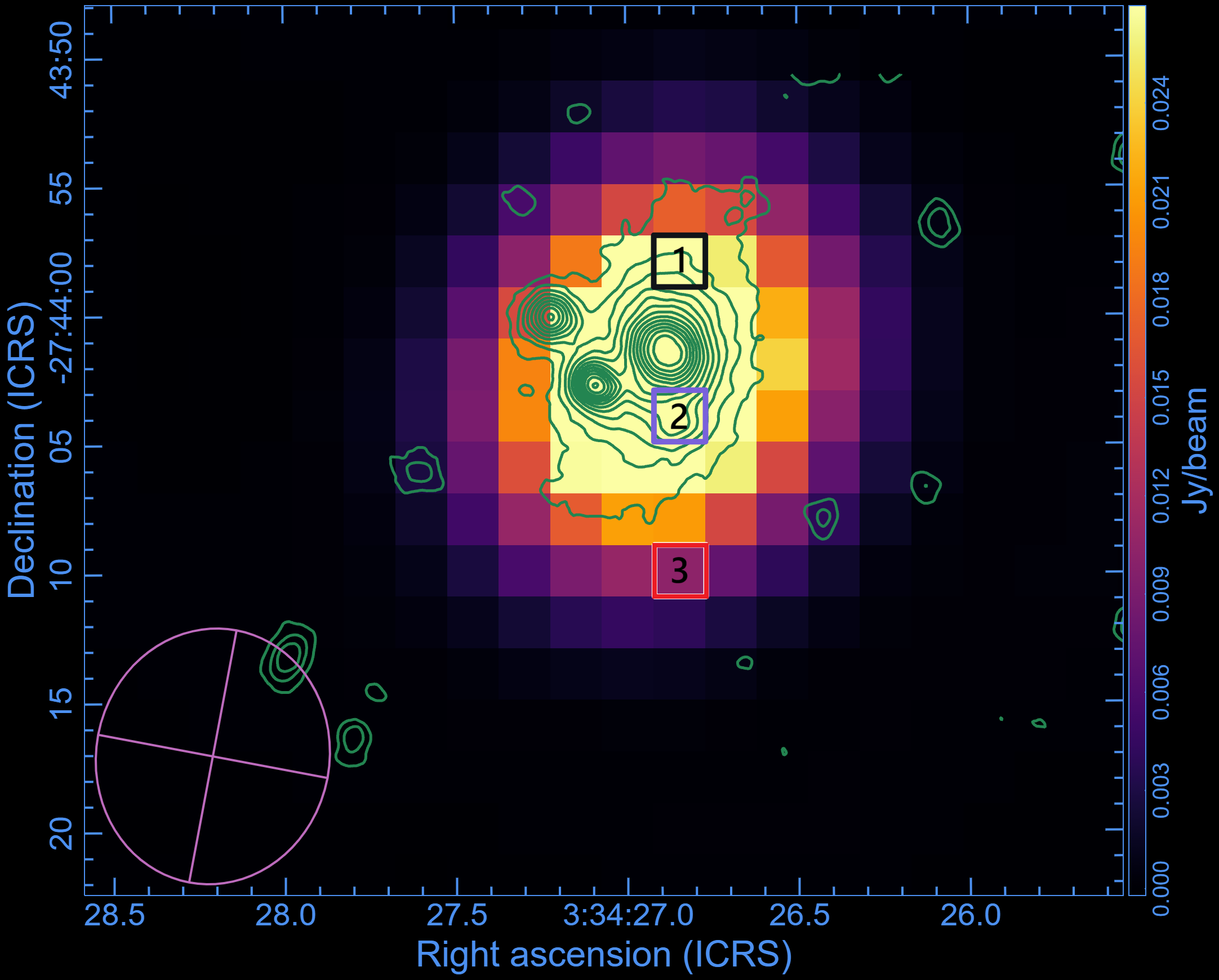}}
\end{minipage}
\caption{Left: Spectra extracted for 2"$\times$2" pixels in three separate regions, separated north-south by 3 pixels each toward the radio continuum source lying behind LADUMA\,J033426.80$-$274405.7 (ID3), which coincides with WISEA\,J033426.92$-$274401.5 and its multiple optical neighbours. Panel 2, highlighted in a purple border, is the spectrum taken from the pixel containing the peak \HI\ absorption as shown in Fig.~\ref{fig:HIabs_SIP} (lower-left panel). The red dashed vertical line is included in each spectrum to guide the eye; it marks the boundary of the highest-velocity channel with $> 1\sigma$ absorption seen in Pixel 2. The most southern (lower declination) spectrum contains an additional absorption component that appears at higher optical velocities (up to 169,550~km\,s$^{-1}$). No significant absorption is seen for pixels at even lower declination, nor in the top spectrum. Right: The radio continuum source from LADUMA continuum imaging (bottom panel), with green contours (at 0.5, 1, 2, 4, 8$\sigma$ significance) from DECaLS DR10 imaging overlaid, and the DECaLS DR10 imaging displayed alone (upper panel).  The boxes correspond to the three spectra presented on the left (black/top corresponding to spectrum 1; purple/middle box aligned with the suspected galaxy host to spectrum 2; and red/bottom to spectrum 3). The radio continuum beam is shown in the lower left corner of the lower right panel.}
\label{fig:HIabs3_pixels}
\end{figure*}

\begin{table*}
\addtolength{\tabcolsep}{-0.10em}
\begin{tabular}{lllllllllll}
Pixel ID & \#Pixels away  & $S_{\rm peak\,pixel}$ & $z_{\rm HI}$ & $\nu_{\rm peak}$ & $\tau_{\rm peak}$ &  $\tau_{\rm int}$ & ${\rm log}_{\rm 10}\,(N_{\rm H\,I}\,T_{\rm spin}^{-1}/$ & $N_{\rm HI}$ ratio & Linewidth  & ln(B) \\
  & peak pixel & mJy\,beam$^{-1}$ &  & km\,s$^{-1}$ & \%  & km\,s$^{-1}$ & cm$^{-2}$\,K$^{-1})$ &  & km\,s$^{-1}$ &  \\
  \hline
1  & 3 north & 24.6 & -- &  -- & -- & -- & -- & -- & -- & -- \\
2  & -- & 62.9 & 0.56422 &  $169\,153\substack{+22 \\ -35}$ & 0.30$\substack{+0.06 \\ -0.06}$ & 0.643$\substack{+0.125 \\ -0.116}$ & 18.07$\substack{+0.08 \\ -0.09}$ & -- & 213$\substack{+56 \\ -41}$ & 12.16$\pm$0.18 \\ 
3  & 3 south & 14.33 & 0.56448 & $169\,226\substack{+50 \\ -50}$ & 0.93$\substack{+0.19 \\ -0.18}$ & 2.680$\substack{+0.559 \\ -0.536}$ & 18.69$\substack{+0.07 \\ -0.08}$ & 4.19 & 288$\substack{+63 \\ -54}$ & 9.15$\pm$0.16 \\
\hline
\end{tabular}
\caption{Derived parameters of three spectra extracted from individual pixels in the radio continuum source associated with the apparent compact group including WISEA\,J033426.92$-$274401.5 (\HI\ absorption detection ID3). Columns are similar to those in Table~\ref{tab:linefinder}. The first column corresponds to the region ID depicted in Fig.~\ref{fig:HIabs3_pixels}, with the second row corresponding to
the peak brightness pixel that is closest to WISEA\,J033426.92$-$274401.5. The second column indicates how many 2"$\times$2" pixels that region is offset from the peak pixel. The third-last column gives the ratio of column densities between that pixel and the peak pixel. At lower declinations (more southern pixels), FLASHfinder finds both broader profiles and higher \HI\ column densities, indicating the presence of diffuse \HI\ gas in a potential halo for the apparent optical compact group.}
\label{tab:hiabs3_pixels_linefinder}
\end{table*}

This \HI\ absorption detection (LADUMA\,J033426.80$-$274405.7) may be associated with a compact galaxy group seen in DECaLS imaging. This group includes WISEA\,J033426.92$-$274401.5, which spans the entire projected area of the group due to the poor WISE imaging resolution. The optical redshift of 0.562 for WISEA\,J033426.92$-$274401.5 (the largest source in this group) reported by \cite{Mao2012} is slightly offset from the derived \HI\ absorption redshift of 0.56415. However, the typical uncertainty in redshift measurements for observations taken with the AAT/AAOmega 580V grating and 385R grating is assumed to be $\Delta z/(1+z) >$ 0.003 \citep{Childress2017}. An assumed lower limit on the redshift uncertainty for this host is hence $\Delta z = 0.004686$, and therefore no significant offset with $z_{\rm HI}$ is found. Higher-quality optical spectra would be required to determine if the \HI\ absorption is associated with, or intervening relative to, this WISE galaxy and/or the nearby optical sources. No other source has an optical spectroscopic redshift in this group; we note there is a fainter, nameless optical source that better aligns with the peak of the \HI\ absorption that could be the true host (Figure~\ref{fig:HIabs_SIP}).

The current spatial resolution of our radio continuum imaging is larger than the optical extent of this compact group, and confusion of multiple radio sources is possible. It is hence possible that the observed radio emission is associated with the halo of the compact group rather than with an individual galaxy within the group. Future spectral-index information from L-band and UHF-band MIGHTEE/LADUMA imaging may inform further analysis of this scenario. 
The largest galaxy in the compact group is also identified by \cite{Mao2012} as exhibiting an absorption-line spectrum with some low-ionisation emission lines such as [O {\sc ii}] (3726\,\AA, 3729\,\AA). 
WISEA J033426.92-274401.5 has a flux density at 1.4~GHz of 59.1$\pm$1.8~mJy as measured by ATCA, and a RACS-low flux density of 76.95$\pm$5.90~mJy --- comfortably the brightest radio continuum source among our four detections.

The \HI\ absorption towards the peak brightness pixel is best modelled by a single Gaussian component. We find an \HI\ column density of 
${\rm log}_{10}\,(N_{\rm H\,I}\,T_{\rm spin}^{-1}/{\rm cm}^{-2}\,{\rm K}^{-1}) = 18.07$, the lowest in our sample. However, toward the south side (lower declinations) of the optical galaxies, including and beyond the over-density seen in DECaLS imaging, a second higher-velocity absorption component becomes evident. We highlight spectra for three individual pixels in Figure~\ref{fig:HIabs3_pixels}, and present the results of FLASHfinder for pixels 1 (to the north of the extent of the optical group), 2 (three pixels south of pixel 1, and where the peak of the \HI\ absorption shown in Figure~\ref{fig:HIabs_SIP} lower-left panel lies), and 3 (a further 3 pixels south, at lower declination) in Table~\ref{tab:hiabs3_pixels_linefinder}. These FLASHfinder results are for single Gaussian component fits, which are preferred in each case over zero or multiple components for pixels 2 and 3, although no absorption is found for pixel 1. We note that pixel 2 is within a synthesised beam of both pixels 1 and 3, such that their extracted spectra are not independent. However, pixels 1 and 3 are separated by at least a synthesised beam. 
Nonetheless, some caution must be taken to avoid over-interpreting these differences.

The FLASHfinder Bayesian algorithm favours fits that include a new additional visual component with a logarithmic Bayes factor $>11$ for pixel 3 relative to pixel 2 (see 
Table~\ref{tab:hiabs3_pixels_linefinder}), and recovers a wider absorption profile, a centre shifting to higher optical velocities, and higher column density by over a factor of 4. We note that we see larger widths and higher column densities in pixels moving further south from the peak absorption pixel, despite decreasing brightness values of the background radio continuum source.

No such higher-velocity feature is seen in pixels to the north, left, or right (higher or lower right ascension) of the continuum peak brightness pixel, nor is any \HI\ absorption feature seen in spectra extracted further south than pixel 3 (i.e., beyond the optical extent of the apparent surrounding halo of the compact group). We also highlight that the \HI\ absorption across the whole source in Fig.~\ref{fig:HIabs_SIP} (lower-left panel) has a peak to the south of WISEA\,J033426.92-274401.5 and aligned with pixel 2.  
The linear scale of Fig.~\ref{fig:HIabs_SIP} (lower-left panel) is 6.6~kpc/", and so the extent of the \HI\ absorption is $\sim$11"$\times$6.6 = 66~kpc, which could span the circum-galactic medium (CGM) of the radio continuum host galaxy, or a galaxy group. 

If the host of the \HI\ absorption (and the radio source) is WISEA\,J033426.92$-$274401.5, then a higher velocity component (above 169,280~km\,s$^{-1}$) in \HI\ absorption as seen for the spectrum extracted from Pixel 3 exists in the compact group's halo. However, based on the pixel-by-pixel analysis and SIP image, the \HI\ absorption may be more likely associated with the southern-most optical galaxy in the apparent group. The wider (higher velocity) absorption feature does not extend beyond a single synthesised beam, suggesting its origin is spatially compact. We do still see some \HI\ absorption to the north of WISEA\,J033426.92-274401.5 (in the two pixels to the north of pixel 2, between it and pixel 1), so there may still be gas outside of either optical galaxy. As pixels 1 and 2 (and those in-between) are not independent, we cannot yet be sure.
It is possible that gas in this system is inflowing or outflowing, but we currently cannot assess this scenario given the uncertainty in the optical spectroscopic redshift measurement for WISEA\,J033426.92$-$274401.5, the correlations between spectra extracted from neighbouring pixels separated by less than a beam, and the absence of redshifts for any other galaxies in the group. 

As the fainter absorption feature in ID3 is only seen at optical depths of $\sim 0.3\%$, it is clear that MeerKAT is currently the only telescope able to reveal such systems at these redshifts without a considerably brighter associated radio continuum source. We note this detection has required a deep integration of over 100 hours on-target, and would not have been detectable with the original data reduction 
workflow used for the low-$z$ SPW. Deeper LADUMA data, alongside higher spatial resolution radio imaging through very long baseline interferometry, may be able to shed further light on the gas dynamics of this system and constrain the coherence scale of the absorbing gas, although higher resolution imaging would be hard to obtain without a prohibitively long integration time. The UHF band of MeerKAT 
also contains the observed frequency of this detection, so future LADUMA work is expected to be informative on the diffuse gas kinematics of this system. 

WISEA\,J033426.92$-$274401.5 has a mid-infrared W1--W2 colour of 0~mag and an upper limit W2--W3 $<$ 1.672~mag, offering little evidence of PAHs within the compact galaxy group halo. WISEA\,J033426.92$-$274401.5 is also apparently quiescent (${\rm log}_{\rm 10}\,({\rm sSFR}/{\rm yr}^{-1}) = -$11.66). Its proximity to its neighbours could be contaminating the {\sc Bagpipes} measurements of $M_{*}$ and SFR; that said, no obvious discontinuity between the photometric bands was found.  

\subsubsection{ID4: LADUMA\,J032921.13--281035.7}\label{sec:detect4}

\begin{figure}
\centering{\includegraphics[width=0.99\linewidth]{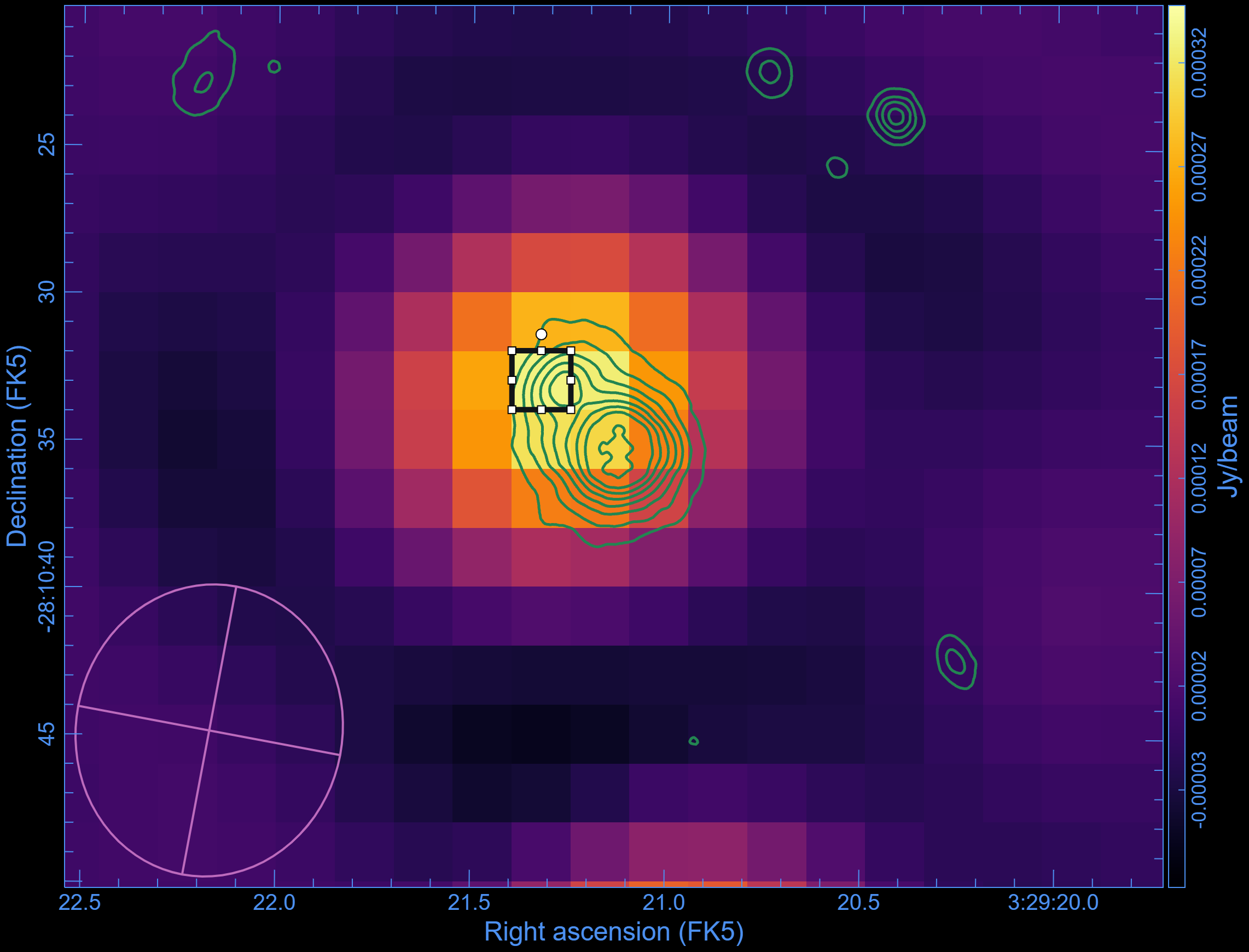}}
\caption{Radio continuum source in LADUMA self-calibration imaging toward which ID4, LADUMA\,J032921.13$-$281035.7, was detected, as imaged with CARTA. DECaLS DR10 imaging is shown in green contours. Contours for a fainter and smaller optical source, with a DECaLS DR9 photometric redshift of $z_{\rm phot} = 0.515 \pm 0.064$, align with the continuum peak brightness pixel (black square), as well as the centre of the radio continuum source. A larger optical source lies to the lower-right of the image and is identified as WISEA~J032921.13-281035.1 at $z = 0.0001$ (potentially a star, or a galaxy with an incorrect redshift), and is hence therefore most likely in the foreground relative to the true host galaxy of the radio source.} 
\label{fig:HIabs4_contopt}
\end{figure}

For LADUMA\,J032921.13$-$281035.7, we see an absorption feature in both the L-band and UHF-band data, and a single Gaussian component is favoured over no absorption by FLASHfinder. However, the radio continuum against which we see absorption spans two optical sources. The upper-left optical source of the two, as shown in Figure~\ref{fig:HIabs_SIP} (lower-right panel), is aligned with both the centre of the radio continuum source and its peak brightness pixel (see Figure~\ref{fig:HIabs4_contopt}). However, this source does not appear in the literature (e.g., the NASA Extragalactic Database) or in our internal spectroscopic database, including \citet{Vaccari2026}. 
A photometric redshift of $z_{\rm phot} = 0.515 \pm 0.064$ is provided for this source by DECaLS DR9 \cite[see][]{Zhou2023}, which is in agreement with our measured absorption redshift of $z_{\rm HI} = 0.53737$.
The larger and brighter source, identified as both WISEA~J032921.13$-$281035.1 and GALEXMSC~J032921.17$-$281033.1, has an optical redshift of $z = 0.0001$, and may explain why the smaller source has not been identified previously. We note that \HI\ absorption dips are also seen towards neighbouring pixels similar to that towards the continuum peak brightness. 

WISEA~J032921.13$-$281035.1 is identified as the host of the radio continuum in the literature (e.g., its 1.4~GHz flux density from ATCA is reported as 0.299~$\pm$~0.038~mJy in NED). However, our observed \HI\ absorption feature and Figure~\ref{fig:HIabs4_contopt} suggest that the radio source is instead associated with the fainter optical counterpart. This radio source is too faint to have been detected in either RACS-low or RACS-mid (perhaps another factor contributing to its association with WISEA~J032921.13-281035.1 in the literature), while a radio flux density of 0.46~$\pm$~0.005~mJy is reported by MIGHTEE. Our measurements of stellar mass and SFR for the host of ID4 are less reliable than for IDs 1-3 due to the nearby optical source, but they indicate some star formation (19.13~$M_{\odot}$\,yr$^{-1}$) is occurring.

While this \HI\ absorption candidate is detected against the background source with the lowest flux density (both of the total source and the peak brightness pixel) of our sample of detections, the feature is preferred by FLASHFinder with a single Gaussian component at $\sim$23\% optical depth. We find an \HI\ column density of 
${\rm log}_{10}\,(N_{\rm H\,I}\,T_{\rm spin}^{-1}/{\rm cm}^{-2}\,{\rm K}^{-1}) = 19.91$. This relatively high column density is more typical of associated absorption systems. We have further confidence this feature is real owing to its presence in preliminary UHF datacubes. Further investigation is planned once deeper LADUMA data in both the L and UHF bands are available. Without improved optical spectroscopic information, we cannot currently confirm that the proposed \HI\ absorption found here is associated with the fainter optical source; it could instead be intervening, 
although the linewidth of 206~km\,s$^{-1}$ is not typical of the narrower profiles typically seen for intervening \HI\ absorption \citep{Curran2021}. 

\section{Discussion}\label{sec:comparison}
\vspace{-2mm}
\begin{figure*}
\centering{\includegraphics[width=0.49\linewidth]{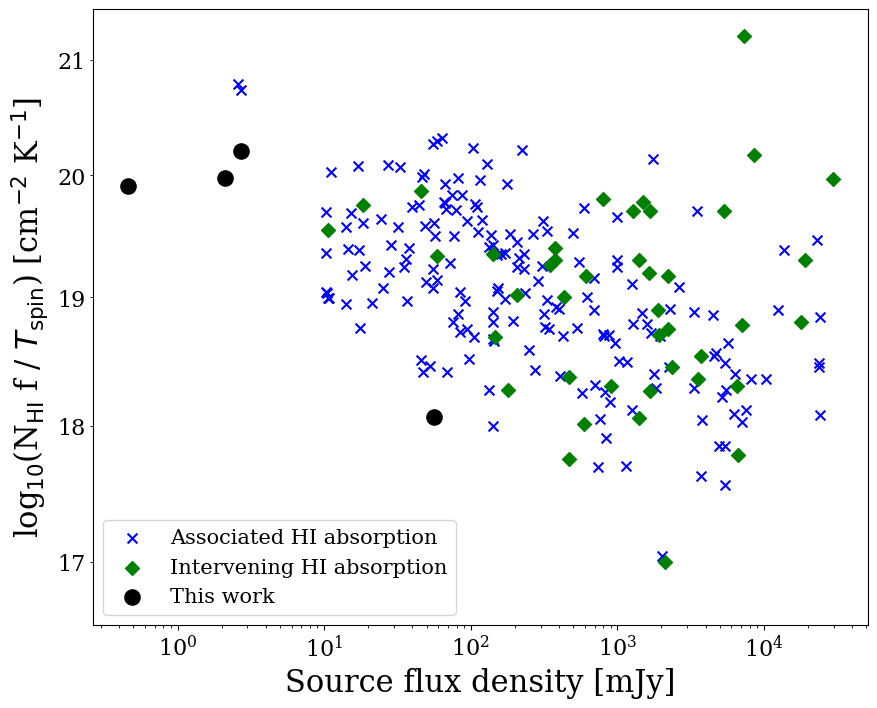}}%
\centering{\includegraphics[width=0.49\linewidth]{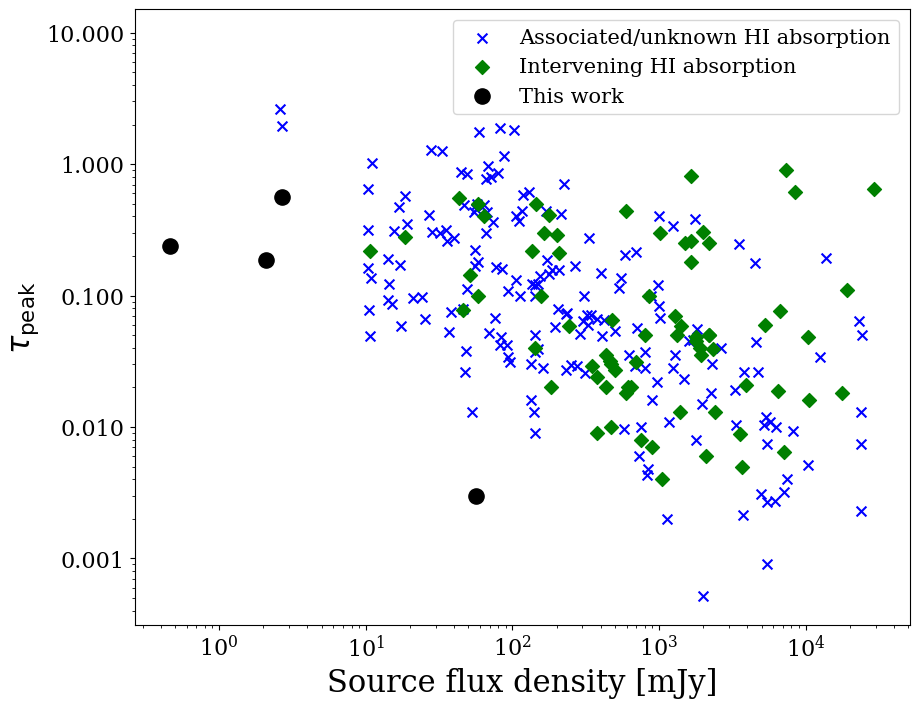}}
\vspace{-1mm}
\centering{\includegraphics[width=0.49\linewidth]{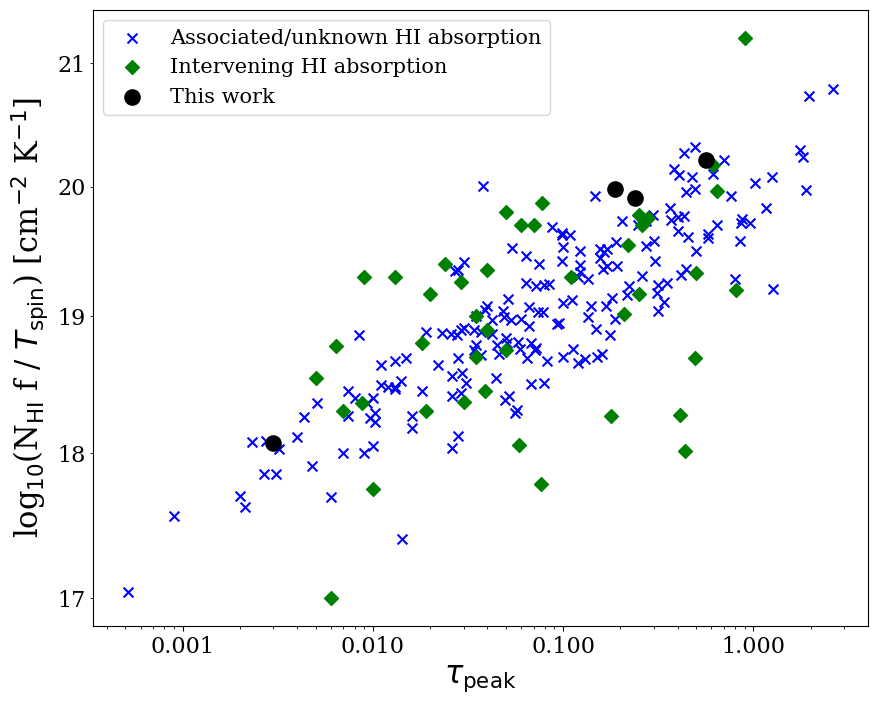}}%
\centering{\includegraphics[width=0.49\linewidth]{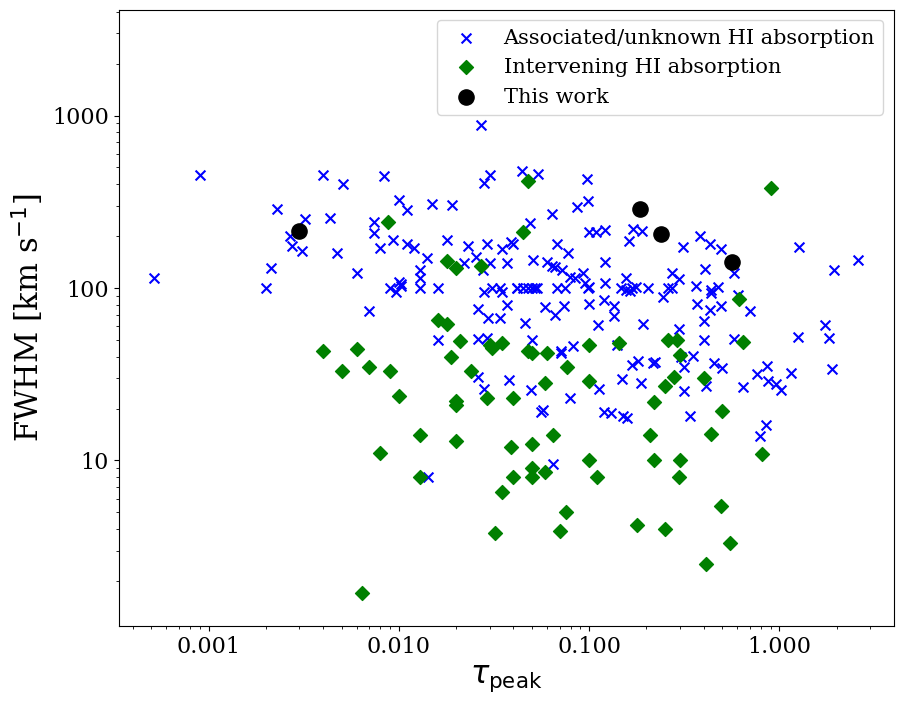}}
\vspace{-1mm}
\centering{\includegraphics[width=0.49\linewidth]{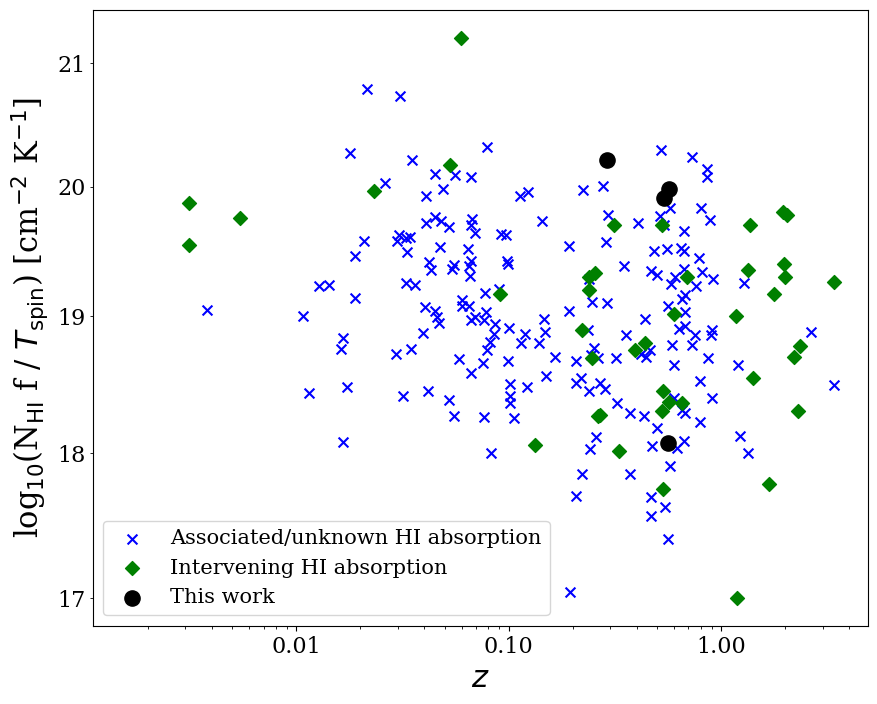}}%
\centering{\includegraphics[width=0.49\linewidth]{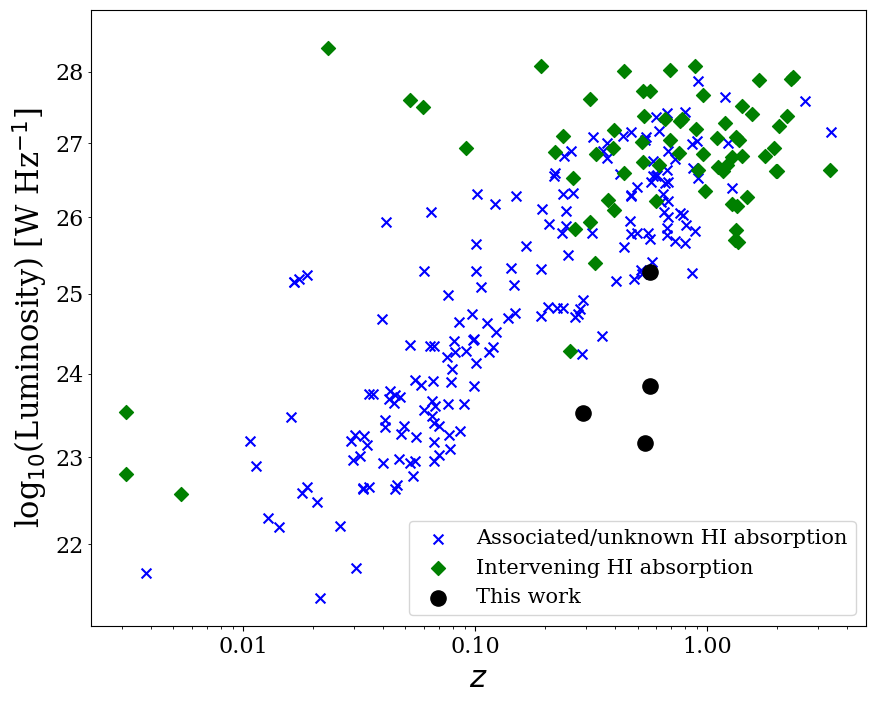}}
\vspace{-2.5mm}
\caption{Comparison of measured properties of \HI\ absorption detections from this study with those from the literature. Our detections are plotted as black circles. Associated (or undetermined) \HI\ absorption detections from the literature are plotted as blue crosses, and intervening \HI\ absorption detections from the literature as green diamonds. Literature values come from those examined in \citet{Curran2021}, and various studies since then \citep{Glowacki2017,Chandola2024,Hu2025,Zhang2025,Deka2026,deBlok2026,Su2026,Morganti2026,Mohapatra2026}. Top left: \HI\ column density, scaled by covering factor and spin temperature as appropriate for the low-optical-depth approximation (see Equation \ref{eq1c}), versus source flux density. Top right: optical depth $\tau$ versus source flux density. Middle left: \HI\ column density versus optical depth, where our detections largely span the ranges from the literature. Middle right: FWHM versus optical depth, where our detections have the higher widths typically seen for associated \HI\ absorption as per \citet{Curran2021}. Bottom left: \HI\ column density versus \HI\ absorption redshift. Bottom right: Radio continuum luminosity versus \HI\ absorption redshift.}
\label{fig:litcomp}
\end{figure*}

\subsection{\HI\ absorption and radio source properties}

No other \HI\ absorption search has as yet been conducted to the same depth (with respect to root-mean square noise achieved) as has been done for LADUMA thus far, and future tranches of LADUMA data will push to even higher sensitivities. Has this translated to any new \HI\ absorption parameter space being explored through the four detections found in this study? 

In Figure~\ref{fig:litcomp} we compare our points (black circles) to associated (or otherwise unknown; blue crosses) and intervening (green diamonds) \HI\ absorption detections across a wide range of previous studies in the literature. We use the Consolidated \HI\ Absorption Database (CHAD) which is used for the literature study conducted by \citet{Curran2021}, and supplement with detections from other studies 
\citep{Glowacki2017,Chandola2024,Hu2025,Zhang2025,Deka2026,deBlok2026,Su2026,Morganti2026,Mohapatra2026}. We consider the \HI\ column density (scaled by covering factor and spin temperature as appropriate for the low-optical-depth approximation; see Equation \ref{eq1low}), 
background source flux density, optical depth, FWHM, and redshift. The majority of previous studies were targeted searches, with the FLASH Pilot survey \citep{Yoon2025} and the FAST blind searches in the FASHI and CRAFTS surveys \citep{Hu2025, Zhang2025} being recent exceptions. 

In the top row of panels of Figure~\ref{fig:litcomp}, we see that our detections probe to nearly an order of magnitude lower flux densities than previous work, including \citet{Su2026}, which specifically targeted low-power radio galaxies, and \citet{Zhang2025}, which yielded two detections toward sources with flux densities $\sim 3$~mJy in their blind search. 
We also find that our detections span the bulk of the ranges in \HI\ column density and optical depth (see middle left panel of Figure~\ref{fig:litcomp}). The former may vary based on the true spin temperature of the \HI\ gas in individual systems, but the optical depth measured for ID4 is one of the lowest observed thus far. The FWHMs of all four of our detections (middle right panel) are $>100$~km\,s$^{-1}$, and are more typical of associated \HI\ absorption than the generally more narrow lines of intervening detections. Only ID4 is currently unconfirmed as either associated or intervening from spectroscopic information; the rest are consistent with associated absorption, although ID3 also exhibits additional \HI\ absorption in the outer halo of a compact galaxy group, and improved optical spectroscopic precision for redshift measurements will be useful, e.g., for ID2.

Lastly, the redshift distribution of our detections happens to fall in the higher redshift end of the range searched in this work (see bottom panels of Figure \ref{fig:litcomp}). We note that until recently there was a larger deficit of \HI\ absorption detections between $0.4 < z < 1$ in the literature. The FLASH survey has recently reported 30 detections in this redshift range from Pilot survey observations \citep{Yoon2025} and is expected to detect hundreds more, while the full MALS survey will also fill in the higher redshift end through its targeted survey of bright radio galaxies. When considering the radio luminosity or power of our detections' background sources (bottom right panel of Figure \ref{fig:litcomp}), we see three of our detections have significantly lower luminosities than the majority of those in the literature, and also occupy the higher redshift end of the range probed. Detections toward (or in) such sources at $z > 0.1$ have not been observed until now, highlighting the strength of MeerKAT.

Full L-band data from LADUMA will bring close to a $\sqrt{2}$ improvement in sensitivity (240 hours on-source versus the current 130 hours examined in this work), and hence potentially result in further detections at lower \HI\ column densities and towards fainter radio sources. The UHF dataset is even more promising, with close to 1,000 hours on-source that will enable a higher redshift search ($0.337 < z < 1.532$). This dataset may result in more associated \HI\ absorption detections, given the median redshift of a radio source (with flux density $<10$~Jy) is $\approx 0.8$ \citep{Condon1989}. The UHF band LADUMA data will also allow an \HI\ absorption search towards even lower flux density sources, and a combination of low-power radio sources in higher redshift space. 

We note other \HI\ absorption searches with new radio telescopes show promise. As demonstrated by \cite{Zhang2025} and \citet{Su2026}, FAST has great sensitivity and can effectively detect \HI\ absorption in low flux density and low power radio galaxies. By targeting bright galaxies, MALS data will be able to reveal features at low optical depths, as demonstrated by \citet{Deka2026}, who find \HI\ absorption detections with $<1$\% optical depth. The MIGHTEE-HI survey has $>6$~hr on-source integrations on its fields \citep{Heywood2024}, and so would also be able to detect \HI\ in absorption towards low flux density sources, with an advantage over LADUMA in spatial coverage, if not in sensitivity (Charlton et al., in prep.). \citet{Hale2025} report a typical radio continuum sensitivity of $\sim$1.3--2.7~$\micro$Jy\,beam$^{-1}$ at the centres of MIGHTEE pointings. In fact, even relatively short (1--2 hour) observations with MeerKAT through Open Time projects can reveal new \HI\ absorption detections within the field of view (Glowacki et al., in prep.). Lastly, next generation radio telescopes can further improve on sensitivity, particularly as in most \HI\ absorption studies spatial resolution is not a necessity \citep[although intervening absorption studies do benefit from increased resolution, e.g.,][]{deBlok2026}. We note that the detections reported by \citet{Morganti2026} do span a range of \HI\ column densities similar to that of our detections, but their study focuses on higher radio luminosity targets (see their Figure 1). The SKA-Mid telescope, into which MeerKAT will be incorporated in the future, is one obvious example of an instrument that can further push towards fainter radio galaxies in \HI\ absorption searches. 

\subsection{Detection rate}\label{sec:detectrate}

We searched for \HI\ absorption towards 1,411 sources, although this number decreased for the mid-$z$ and low-$z$ SPWs due to their smaller fields of view with increasing frequency (Section~\ref{sec:datamethods}). Fainter continuum sources from deeper MIGHTEE continuum imaging with future deeper LADUMA cubes in the L- and UHF-bands will allow us to extend this preliminary \HI\ absorption search. \\

With the naive assumption that all sources searched either reside in, or have an intervening system within, the redshift spaces we searched (and not for instance in RFI-afflicted frequencies or at higher redshift), we find a blind \HI\ absorption detection rate of $\sim 0.3\%$.  \citet{Hu2025} consider sources greater than 40~mJy for their detection rates of $\sim$2--3\%; for our single (1) detection towards the 11 $>40$~mJy sources in the MIGHTEE catalogue for the CDFS field \citep{Hale2025}, we find a detection rate of $9.1\%^{+17.9\%}_{-7.4\%}$, with high uncertainties calculated following \citet{gehrels1986}. 
Future \HI\ absorption searches with deeper LADUMA datasets will better quantify the detection rate based on fixed optical depth thresholds and as a function of source flux density, based on the approach of, e.g., \citet{Gupta2021}.

\cite{Zhang2025} find 0.0051 \HI\ absorption detections per square degree for sources with a `typical spectral detection sensitivity of $\sim$1.50 mJy', although they only search at $z < 0.09$. Our lack of \HI\ absorption detections in the low-$z$ SPW, spanning barely 1 square degree field of view, is seemingly unsurprising. Most background sources in the CDFS are faint, making the survey sensitive to only relatively high \HI\ column densities, which are intrinsically rare. 

We can also compare our results to the expected number of intervening damped Lyman-$\alpha$ absorption (DLA) systems in our field. \citet{Rao2017} show that the number of DLAs with column density $N_{\rm HI} > 2 \times 10^{20}$~cm$^{-2}$ per unit redshift is given by: 

\begin{equation}
    \frac{dN}{dz} = 0.027 \times (1 + z)^{1.682}.
\end{equation}

Integrating this function over the three redshift ranges corresponding to our three L-band SPWs, we find that the predicted number of DLAs per sightline is $N_{\rm los} \simeq 0.0187$. As shown in Figure~\ref{fig:rms}, all sightlines searched towards sources with integrated flux densities of 1~mJy are sensitive to the assumed DLA column density of $2 \times 10^{20}$~cm$^{-2}$. However, this conclusion only holds if a low spin temperature of $\sim$10~K is assumed. 
For a more typically assumed spin temperature of $T_{\rm spin}$~=~100~K, an integrated flux density of 10~mJy or higher is required. We find 35 MIGHTEE sources in the CDFS (the central sub-field of the area searched) with a minimum flux density of 10~mJy (174 with $>1$~mJy) from the catalogue presented by \cite{Hale2025}, implying an expected number density of $\sim 0.65$ DLAs (3.25 for 174 sightlines toward $>1$~mJy sources). (Note that this calculation assumes all these MIGHTEE continuum sources lie at $z > 0.621$, which is not the case.) Our detection of three systems with DLA-level column density (assuming a spin temperature of 100~K) could be considered in agreement with this prediction; however, these three are associated with the radio continuum sources rather than intervening DLA systems. This prediction is an upper limit, as many radio sources in the CDFS have redshifts $z \ll 0.614$ (known from existing optical redshifts, detections in \HI\ emission, or both); however, we note we also searched for \HI\ absorption toward radio sources outside the MIGHTEE DR1 area of 1.5~deg$^{2}$. 

As an alternative approach, from Figure~\ref{fig:rms}, assuming a typical spin temperature of 100~K and covering factor of 1, we are sensitive to systems with ${\rm log}_{\rm 10}\,(N_{\rm H\,I}/{\rm cm^{-2}}) \geq 21.2$ over a total path length of $\Delta z = 0.405$ (for radio sources at $z > 0.614$). For 35 sources with flux density $> 10$~mJy, the expected number of detections can be approximated as $35 \times \left<dN/dz\right> \times \Delta z_{\rm total}$. An incidence rate of $\left<dN/dz\right> \approx 0.037$ at $z \approx 0.3$ gives an expected $N_{\rm los} \approx 0.015$ (compatible with our estimate above, within uncertainties) and an expected number of detections for 35 sightlines of $\approx 0.52$. Our lack of obvious intervening detections in the L-band data alone is hence in line with these expectations. We note that sensitivity variation as a function of distance from the pointing centre, redshift dependence of the incidence rate, and completeness corrections have not been applied here. \citet{Gupta2021} find a detection rate of 1.6\% toward 88 AGN with high radio power between $2 < z < 5$ using the uGMRT.

\citet{sadler20} find in a FLASH commissioning survey toward 53 bright radio continuum sources that they are sensitive to \HI\ column densities typical of DLAs for spin temperatures below 300--500~K. The four \HI\ absorption detections they report have DLA-like \HI\ column densities when assuming a 100~K spin temperature, or even as low as 50~K in cases. In comparison, this and future \HI\ absorption studies with LADUMA observations are capable of detecting DLA systems with much colder gas, or DLAs whose background radio sources have lower flux densities/luminosities (i.e., fainter radio galaxies/AGN than the population that can be searched against by FLASH). 

A more in-depth analysis that leverages LADUMA/MIGHTEE ancillary spectroscopic redshifts, cross-matched with radio sources and used to search deeper LADUMA data, and that considers detection rates as a function of optical depth sensitivity, will be undertaken in a future study. 

\section{Conclusions}\label{sec:conclusions}

We report four new detections of \HI\ absorption in the CDFS from the first tranche of LADUMA data, amounting to 130~hours of on-source observations. Three are associated with the radio sources, and one currently lacks spectroscopic information to confirm whether the \HI\ absorption feature is associated or intervening. Two of the three associated sources have relatively high W2--W3 WISE colours, suggesting high dust content, and may lie in merger or post-merger systems or group environments, based on optical imaging. Two detections also have high column densities consistent with typical values found in merging or post-merger systems. These results suggest that the radio hosts associated with these detections are more reminiscent of high-excitation radio galaxies with relatively low jet power, and differ in radio power from the radio continuum sources associated with the detections found in the targeted sample studied by \citet{Morganti2026} (sources with radio power of 10$^{27}$~W\,Hz$^{-1}$).

An updated approach to data processing for our lower frequency (higher \HI\ redshift) datasets yielded two detections of \HI\ absorption that were either low column density and low optical depth detections, or were found along sightlines to sub-mJy sources. In one case, we also potentially observe diffuse \HI\ absorption in the outer halo of an apparent compact galaxy group, although further spectroscopic follow-up is necessary to confirm this scenario.

This preliminary search in early LADUMA data already pushes into a new regime of \HI\ absorption towards the faintest radio sources in flux density and radio luminosity. Future LADUMA data releases, as well as other MeerKAT studies and later those with the SKA-Mid telescope, will further fill in this parameter space and help us determine if the gas content in these lower flux density sources, and relatively low power radio galaxies at high redshifts, differs from that in the brighter population that has dominated \HI\ absorption studies to date. 

\section*{Acknowledgements}

We thank the anonymous referee for useful feedback that has helped improve the manuscript. We thank Adam Carnall for useful advice on {\sc Bagpipes} usage for this study, and Vanessa Moss for sharing access to CHAD for \HI\ absorption literature. We also thank Romeel Davé, Neal Katz, and Marc Verheijen for useful feedback. 

M.G. is supported by the Australian Government through the Australian Research Council’s Discovery Projects funding scheme (DP210102103), and through UK STFC Grant ST/Y001117/1. M.G. acknowledges support from the Inter-University Institute for Data Intensive Astronomy (IDIA). IDIA is a partnership of the University of Cape Town, the University of Pretoria and the University of the Western Cape. For the purpose of open access, the author has applied a Creative Commons Attribution (CC BY) licence to any Author Accepted Manuscript version arising from this submission. A.M. acknowledges the financial assistance of the South African Radio Astronomy Observatory (SARAO) (\url{www.sarao.ac.za}). K.C. is supported by NASA ADAP through grant number 80NSSC24K0624. A.J.B. acknowledges support from NSF grant AST-2308161 and from the Radcliffe Institute for Advanced Study at Harvard University. Ja.D. acknowledges partial research support by the National Research Foundation of South Africa (Ref Number CSUR240426216203). K.M.H. acknowledges financial support from the grant CEX2021-001131-S funded by MCIN/AEI/ 10.13039/501100011033 from the
coordination of the participation in SKA-SPAIN funded by the Ministry of Science and Innovation (MCIN); from grant PID2021-123930OB-C21 funded by
MCIN/AEI/ 10.13039/501100011033 by ``ERDF A way of making Europe" and by the ``European Union". N.S. and R.V. acknowledges funding from a UKRI Frontiers Research Grant [EP/X026639/1]. M.V. acknowledges financial support from the Inter-University Institute for Data Intensive Astronomy (IDIA), a partnership of the University of Cape Town, the University of Pretoria and the University of the Western Cape, and from the South African Department of Science and Innovation's National Research Foundation under the ISARP RADIOMAP Joint Research Scheme (DSI-NRF Grant Number 150551) and the CPRR HIPPO Project (DSI-NRF Grant Number SRUG22031677). 

The MeerKAT telescope is operated by the South African Radio Astronomy Observatory, which is a facility of the National Research Foundation, an agency of the Department of Science and Innovation. We acknowledge the use of the ilifu cloud computing facility – \url{www.ilifu.ac.za}, a partnership between the University of Cape Town, the University of the Western Cape, Stellenbosch University, Sol Plaatje University and the Cape Peninsula University of Technology. The ilifu facility is supported by contributions from the Inter-University Institute for Data Intensive Astronomy (IDIA – a partnership between the University of Cape Town, the University of Pretoria and the University of the Western Cape), the Computational Biology division at UCT and the Data Intensive Research Initiative of South Africa (DIRISA). This work was carried out using the data processing pipelines developed at the Inter-University Institute for Data Intensive Astronomy (IDIA) and available at \url{https://idia-pipelines.github.io} (DOI: \url{10.23919/URSIGASS51995.2021.9560276}). This work made use of the CARTA (Cube Analysis and Rendering Tool for Astronomy) software (DOI 10.5281/zenodo.3377984 - \url{https://cartavis.github.io}). Part of the data published here have been reduced using the CARACal pipeline, partially supported by ERC Starting grant number 679629 "FORNAX", MAECI Grant Number ZA18GR02, DST-NRF Grant Number 113121 as part of the ISARP Joint Research Scheme, and BMBF project 05A17PC2 for D-MeerKAT, and partially supported by the South African Research Chairs Initiative of the Department of Science and Technology and National Research Foundation. Information about CARACal can be obtained online under the URL: \url{https://caracal.readthedocs.io/en/latest/}.

%%%%%%%%%%%%%%%%%%%%%%%%%%%%%%%%%%%%%%%%%%%%%%%%%%
\section*{Data Availability}

LADUMA data products used in this work will be released publicly alongside an upcoming publication (e.g. Kazemi-Moridani et al., in prep.). Individual data products can be made available upon reasonable request.



\bibliographystyle{mnras}
\bibliography{bibliography} % if your bibtex file is called example.bib

@ARTICLE{gehrels1986,
       author = {{Gehrels}, N.},
        title = "{Confidence Limits for Small Numbers of Events in Astrophysical Data}",
      journal = {\apj},
         year = 1986,
        month = apr,
       volume = {303},
        pages = {336},
          doi = {10.1086/164079},
       adsurl = {https://ui.adsabs.harvard.edu/abs/1986ApJ...303..336G}
}

@article{carnall2023,
	title = {A massive quiescent galaxy at redshift 4.658},
	volume = {619},
	copyright = {2023 The Author(s)},
	issn = {1476-4687},
	url = {https://www.nature.com/articles/s41586-023-06158-6},
	doi = {10.1038/s41586-023-06158-6},
	language = {en},
	number = {7971},
	urldate = {2026-06-23},
	journal = {Nature},
	publisher = {Nature Publishing Group},
	author = {Carnall, Adam C. and McLure, Ross J. and Dunlop, James S. and McLeod, Derek J. and Wild, Vivienne and Cullen, Fergus and Magee, Dan and Begley, Ryan and Cimatti, Andrea and Donnan, Callum T. and Hamadouche, Massissilia L. and Jewell, Sophie M. and Walker, Sam},
	month = jul,
	year = {2023},
	pages = {716--719},
}

@article{lonsdale2003,
	title = {{SWIRE}: {The} {SIRTF} {Wide}-{Area} {Infrared} {Extragalactic} {Survey}},
	volume = {115},
	issn = {0004-6280},
	shorttitle = {{SWIRE}},
	url = {https://ui.adsabs.harvard.edu/abs/2003PASP..115..897L},
	doi = {10.1086/376850},
	urldate = {2026-02-17},
	journal = {Publications of the Astronomical Society of the Pacific},
	publisher = {IOP},
	author = {Lonsdale, Carol J. and Smith, Harding E. and Rowan-Robinson, Michael and Surace, Jason and Shupe, David and Xu, Cong and Oliver, Sebastian and Padgett, Deborah and Fang, Fan and Conrow, Tim and Franceschini, Alberto and Gautier, Nick and Griffin, Matt and Hacking, Perry and Masci, Frank and Morrison, Glenn and O'Linger, Joanne and Owen, Frazer and Pérez-Fournon, Ismael and Pierre, Marguerite and Puetter, Rick and Stacey, Gordon and Castro, Sandra and Polletta, Maria del Carmen and Farrah, Duncan and Jarrett, Tom and Frayer, Dave and Siana, Brian and Babbedge, Tom and Dye, Simon and Fox, Matt and Gonzalez-Solares, Eduardo and Salaman, Malcolm and Berta, Stefano and Condon, Jim J. and Dole, Hervé and Serjeant, Steve},
	month = aug,
	year = {2003},
	note = {ADS Bibcode: 2003PASP..115..897L},
	pages = {897--927},
}

@article{euclidcollaboration2022,
	title = {Euclid preparation. {XVII}. {Cosmic} {Dawn} {Survey}: {Spitzer} {Space} {Telescope} observations of the {Euclid} deep fields and calibration fields},
	volume = {658},
	issn = {0004-6361},
	shorttitle = {Euclid preparation. {XVII}. {Cosmic} {Dawn} {Survey}},
	url = {https://ui.adsabs.harvard.edu/abs/2022A&A...658A.126E},
	doi = {10.1051/0004-6361/202142361},
	urldate = {2026-02-16},
	journal = {Astronomy and Astrophysics},
	publisher = {EDP},
	author = {{Euclid Collaboration} and Moneti, A. and McCracken, H. J. and Shuntov, M. and Kauffmann, O. B. and Capak, P. and Davidzon, I. and Ilbert, O. and Scarlata, C. and Toft, S. and Weaver, J. and Chary, R. and Cuby, J. and Faisst, A. L. and Masters, D. C. and McPartland, C. and Mobasher, B. and Sanders, D. B. and Scaramella, R. and Stern, D. and Szapudi, I. and Teplitz, H. and Zalesky, L. and Amara, A. and Auricchio, N. and Bodendorf, C. and Bonino, D. and Branchini, E. and Brau-Nogue, S. and Brescia, M. and Brinchmann, J. and Capobianco, V. and Carbone, C. and Carretero, J. and Castander, F. J. and Castellano, M. and Cavuoti, S. and Cimatti, A. and Cledassou, R. and Congedo, G. and Conselice, C. J. and Conversi, L. and Copin, Y. and Corcione, L. and Costille, A. and Cropper, M. and Da Silva, A. and Degaudenzi, H. and Douspis, M. and Dubath, F. and Duncan, C. A. J. and Dupac, X. and Dusini, S. and Farrens, S. and Ferriol, S. and Fosalba, P. and Frailis, M. and Franceschi, E. and Fumana, M. and Garilli, B. and Gillis, B. and Giocoli, C. and Granett, B. R. and Grazian, A. and Grupp, F. and Haugan, S. V. H. and Hoekstra, H. and Holmes, W. and Hormuth, F. and Hudelot, P. and Jahnke, K. and Kermiche, S. and Kiessling, A. and Kilbinger, M. and Kitching, T. and Kohley, R. and Kümmel, M. and Kunz, M. and Kurki-Suonio, H. and Ligori, S. and Lilje, P. B. and Lloro, I. and Maiorano, E. and Mansutti, O. and Marggraf, O. and Markovic, K. and Marulli, F. and Massey, R. and Maurogordato, S. and Meneghetti, M. and Merlin, E. and Meylan, G. and Moresco, M. and Moscardini, L. and Munari, E. and Niemi, S. M. and Padilla, C. and Paltani, S. and Pasian, F. and Pedersen, K. and Pires, S. and Poncet, M. and Popa, L. and Pozzetti, L. and Raison, F. and Rebolo, R. and Rhodes, J. and Rix, H. and Roncarelli, M. and Rossetti, E. and Saglia, R. and Schneider, P. and Secroun, A. and Seidel, G. and Serrano, S. and Sirignano, C. and Sirri, G. and Stanco, L. and Tallada-Crespí, P. and Taylor, A. N. and Tereno, I. and Toledo-Moreo, R. and Torradeflot, F. and Wang, Y. and Welikala, N. and Weller, J. and Zamorani, G. and Zoubian, J. and Andreon, S. and Bardelli, S. and Camera, S. and Graciá-Carpio, J. and Medinaceli, E. and Mei, S. and Polenta, G. and Romelli, E. and Sureau, F. and Tenti, M. and Vassallo, T. and Zacchei, A. and Zucca, E. and Baccigalupi, C. and Balaguera-Antolínez, A. and Bernardeau, F. and Biviano, A. and Bolzonella, M. and Bozzo, E. and Burigana, C. and Cabanac, R. and Cappi, A. and Carvalho, C. S. and Casas, S. and Castignani, G. and Colodro-Conde, C. and Coupon, J. and Courtois, H. M. and Di Ferdinando, D. and Farina, M. and Finelli, F. and Flose-Reimberg, P. and Fotopoulou, S. and Galeotta, S. and Ganga, K. and Garcia-Bellido, J. and Gaztanaga, E. and Gozaliasl, G. and Hook, I. and Joachimi, B. and Kansal, V. and Keihanen, E. and Kirkpatrick, C. C. and Lindholm, V. and Mainetti, G. and Maino, D. and Maoli, R. and Martinelli, M. and Martinet, N. and Maturi, M. and Metcalf, R. B. and Morgante, G. and Morisset, N. and Nucita, A. and Patrizii, L. and Potter, D. and Renzi, A. and Riccio, G. and Sánchez, A. G. and Sapone, D. and Schirmer, M. and Schultheis, M. and Scottez, V. and Sefusatti, E. and Teyssier, R. and Tubio, O. and Tutusaus, I. and Valiviita, J. and Viel, M. and Hildebrandt, H.},
	month = feb,
	year = {2022},
	note = {ADS Bibcode: 2022A\&A...658A.126E},
	pages = {A126},
}

@inproceedings{vaccari2016,
	address = {eprint: arXiv:1704.01495},
	title = {The {VOICE} {Survey} : {VST} {Optical} {Imaging} of the {CDFS} and {ES1} {Fields}},
	shorttitle = {The {VOICE} {Survey}},
	url = {https://ui.adsabs.harvard.edu/abs/2016heas.confE..26V},
	doi = {10.22323/1.275.0026},
	urldate = {2025-11-11},
	author = {Vaccari, M. and Covone, G. and Radovich, M. and Grado, A. and Limatola, L. and Botticella, M. T. and Cappellaro, E. and Paolillo, M. and Pignata, G. and De Cicco, D. and Falocco, S. and Marchetti, L. and Brescia, M. and Cavuoti, S. and Longo, G. and Capaccioli, M. and Napolitano, N. and Schipani, P.},
	month = jan,
	year = {2016},
	note = {ADS Bibcode: 2016heas.confE..26V},
	pages = {26},
}

@article{jarvis2013,
	title = {The {VISTA} {Deep} {Extragalactic} {Observations} ({VIDEO}) {Survey}},
	volume = {428},
	issn = {1365-2966, 0035-8711},
	url = {http://arxiv.org/abs/1206.4263},
	doi = {10.1093/mnras/sts118},
	number = {2},
	urldate = {2024-09-17},
	journal = {Monthly Notices of the Royal Astronomical Society},
	author = {Jarvis, Matt J. and Bonfield, D. G. and Bruce, V. A. and Geach, J. E. and McAlpine, K. and McLure, R. J. and Gonzalez-Solares, E. and Irwin, M. and Lewis, J. and Yoldas, A. Kupcu and Andreon, S. and Cross, N. J. G. and Emerson, J. P. and Dalton, G. and Dunlop, J. S. and Hodgkin, S. T. and Fevre, O. Le and Karouzos, M. and Meisenheimer, K. and Oliver, S. and Rawlings, S. and Simpson, C. and Smail, I. and Smith, D. J. B. and Sullivan, M. and Sutherland, W. and White, S. V. and Zwart, J. T. L.},
	month = jan,
	year = {2013},
	note = {arXiv:1206.4263 [astro-ph]},
	pages = {1281--1295},
}

@article{nagaraj2021a,
	title = {Measuring {Stellar} {Masses} of {Emission}-line {Galaxies} at 1.2 {\textless} z {\textless} 1.9},
	volume = {912},
	issn = {0004-637X, 1538-4357},
	url = {https://iopscience.iop.org/article/10.3847/1538-4357/abefcf},
	doi = {10.3847/1538-4357/abefcf},
	language = {en},
	number = {2},
	urldate = {2024-05-31},
	journal = {The Astrophysical Journal},
	author = {Nagaraj, Gautam and Ciardullo, Robin and Lawson, Alex and Bowman, William P. and Zeimann, Greg and Yang, Guang and Gronwall, Caryl},
	month = may,
	year = {2021},
	pages = {145},
}

@misc{saha2024,
	title = {{AstroSat} {UV} {Deep} {Field} {South} -- {I}. {Far} and {Near}-ultraviolet {Source} {Catalog} of the {GOODS} {South} region},
	url = {http://arxiv.org/abs/2408.03629},
	language = {en},
	urldate = {2024-09-03},
	publisher = {arXiv},
	author = {Saha, Kanak and Maulick, Soumil and Pandey, Pushpak and Bhattacharya, Souradeep and Borgohain, Anshuman and Mondal, Chayan and Rafelski, Marc and Kataria, Manish and Teplitz, Harry I. and Tandon, Shyam N. and Windhorst, Rogier A. and Elmegreen, Bruce G. and Herenz, Edmund Christian and Rutkowski, Michael},
	month = aug,
	year = {2024},
	note = {arXiv:2408.03629 [astro-ph]},
}

@article{haberzettl2012,
	title = {{GALEX}-selected {Lyman} {Break} {Galaxies} at z {\textasciitilde} 2: {Comparison} with {Other} {Populations}},
	volume = {745},
	issn = {0004-637X},
	shorttitle = {{GALEX}-selected {Lyman} {Break} {Galaxies} at z {\textasciitilde} 2},
	url = {https://ui.adsabs.harvard.edu/abs/2012ApJ...745...96H},
	doi = {10.1088/0004-637X/745/1/96},
	urldate = {2025-05-06},
	journal = {The Astrophysical Journal},
	publisher = {IOP},
	author = {Haberzettl, L. and Williger, G. and Lehnert, M. D. and Nesvadba, N. and Davies, L.},
	month = jan,
	year = {2012},
	note = {ADS Bibcode: 2012ApJ...745...96H},
	pages = {96},
}

@article{Feroz:2008xx,
	title = {{MultiNest}: an efficient and robust {Bayesian} inference tool for cosmology and particle physics},
	volume = {398},
	issn = {00358711, 13652966},
	shorttitle = {{MultiNest}},
	url = {https://academic.oup.com/mnras/article-lookup/doi/10.1111/j.1365-2966.2009.14548.x},
	doi = {10.1111/j.1365-2966.2009.14548.x},
	language = {en},
	number = {4},
	urldate = {2026-03-21},
	journal = {Monthly Notices of the Royal Astronomical Society},
	author = {Feroz, F. and Hobson, M. P. and Bridges, M.},
	month = oct,
	year = {2009},
	pages = {1601--1614},
}

@article{iyer2019,
	title = {Nonparametric {Star} {Formation} {History} {Reconstruction} with {Gaussian} {Processes}. {I}. {Counting} {Major} {Episodes} of {Star} {Formation}},
	volume = {879},
	issn = {0004-637X},
	url = {https://ui.adsabs.harvard.edu/abs/2019ApJ...879..116I},
	doi = {10.3847/1538-4357/ab2052},
	urldate = {2025-04-27},
	journal = {The Astrophysical Journal},
	publisher = {IOP},
	author = {Iyer, Kartheik G. and Gawiser, Eric and Faber, Sandra M. and Ferguson, Henry C. and Kartaltepe, Jeyhan and Koekemoer, Anton M. and Pacifici, Camilla and Somerville, Rachel S.},
	month = jul,
	year = {2019},
	note = {ADS Bibcode: 2019ApJ...879..116I},
	pages = {116},
}

@misc{Ramaila2023,
       author = {{Ramaila}, Athanaseus Javas and {Smirnov}, Oleg and {Heywood}, Ian},
        title = "{breizorro: Image masking tool}",
 howpublished = {Astrophysics Source Code Library, record ascl:2305.009},
         year = 2023,
        month = may,
          eid = {ascl:2305.009},
archivePrefix = {ascl},
       eprint = {2305.009},
       adsurl = {https://ui.adsabs.harvard.edu/abs/2023ascl.soft05009R}
}

@ARTICLE{Offringa2014,
       author = {{Offringa}, A.~R. and {McKinley}, B. and {Hurley-Walker}, N. and {Briggs}, F.~H. and {Wayth}, R.~B. and {Kaplan}, D.~L. and {Bell}, M.~E. and {Feng}, L. and {Neben}, A.~R. and {Hughes}, J.~D. and {Rhee}, J. and {Murphy}, T. and {Bhat}, N.~D.~R. and {Bernardi}, G. and {Bowman}, J.~D. and {Cappallo}, R.~J. and {Corey}, B.~E. and {Deshpande}, A.~A. and {Emrich}, D. and {Ewall-Wice}, A. and {Gaensler}, B.~M. and {Goeke}, R. and {Greenhill}, L.~J. and {Hazelton}, B.~J. and {Hindson}, L. and {Johnston-Hollitt}, M. and {Jacobs}, D.~C. and {Kasper}, J.~C. and {Kratzenberg}, E. and {Lenc}, E. and {Lonsdale}, C.~J. and {Lynch}, M.~J. and {McWhirter}, S.~R. and {Mitchell}, D.~A. and {Morales}, M.~F. and {Morgan}, E. and {Kudryavtseva}, N. and {Oberoi}, D. and {Ord}, S.~M. and {Pindor}, B. and {Procopio}, P. and {Prabu}, T. and {Riding}, J. and {Roshi}, D.~A. and {Shankar}, N. Udaya and {Srivani}, K.~S. and {Subrahmanyan}, R. and {Tingay}, S.~J. and {Waterson}, M. and {Webster}, R.~L. and {Whitney}, A.~R. and {Williams}, A. and {Williams}, C.~L.},
        title = "{WSCLEAN: an implementation of a fast, generic wide-field imager for radio astronomy}",
      journal = {\mnras},
         year = 2014,
        month = oct,
       volume = {444},
       number = {1},
        pages = {606-619},
          doi = {10.1093/mnras/stu1368},
archivePrefix = {arXiv},
       eprint = {1407.1943},
 primaryClass = {astro-ph.IM},
       adsurl = {https://ui.adsabs.harvard.edu/abs/2014MNRAS.444..606O}
}

@article{Kenyon2025,
title = {Africanus II. QuartiCal: Calibrating radio interferometer data at scale using Numba and Dask},
journal = {Astronomy and Computing},
volume = {52},
pages = {100962},
year = {2025},
issn = {2213-1337},
doi = {https://doi.org/10.1016/j.ascom.2025.100962},
url = {https://www.sciencedirect.com/science/article/pii/S2213133725000356},
author = {J.S. Kenyon and S.J. Perkins and H.L. Bester and O.M. Smirnov and C. Russeeawon and B.V. Hugo}
}

@article{Smirnov2025,
title = {Africanus IV. The Stimela2 framework: Scalable and repeatable workflows, from local to cloud compute},
journal = {Astronomy and Computing},
volume = {52},
pages = {100959},
year = {2025},
issn = {2213-1337},
doi = {https://doi.org/10.1016/j.ascom.2025.100959},
url = {https://www.sciencedirect.com/science/article/pii/S2213133725000320},
author = {O.M. Smirnov and S. Makhathini and J.S. Kenyon and H.L. Bester and S.J. Perkins and A.J.T. Ramaila and B.V. Hugo}
}

@INPROCEEDINGS{Jonas2016,
       author = {{Jonas}, J. and {MeerKAT Team}},
        title = "{The MeerKAT Radio Telescope}",
    booktitle = {MeerKAT Science: On the Pathway to the SKA},
         year = 2016,
        month = jan,
          eid = {1},
        pages = {1},
       adsurl = {https://ui.adsabs.harvard.edu/abs/2016mks..confE...1J}
}

@article{carnall2018,
	title = {Inferring the star-formation histories of massive quiescent galaxies with {BAGPIPES}: {Evidence} for multiple quenching mechanisms},
	volume = {480},
	issn = {0035-8711, 1365-2966},
	shorttitle = {Inferring the star-formation histories of massive quiescent galaxies with {BAGPIPES}},
	url = {http://arxiv.org/abs/1712.04452},
	doi = {10.1093/mnras/sty2169},
	number = {4},
	urldate = {2024-01-30},
	journal = {Monthly Notices of the Royal Astronomical Society},
	author = {Carnall, A. C. and McLure, R. J. and Dunlop, J. S. and Davé, R.},
	month = nov,
	year = {2018},
	note = {arXiv:1712.04452 [astro-ph]},
	pages = {4379--4401},
}

@ARTICLE{sadler20,
       author = {{Sadler}, Elaine M. and {Moss}, Vanessa A. and {Allison}, James R. and {Mahony}, Elizabeth K. and {Whiting}, Matthew T. and {Johnston}, Helen M. and {Ellison}, Sara L. and {Lagos}, Claudia del P. and {Koribalski}, B{\"a}rbel S.},
        title = "{A successful search for intervening 21 cm H I absorption in galaxies at 0.4 < z <1.0 with the Australian square kilometre array pathfinder (ASKAP)}",
      journal = {\mnras},
         year = 2020,
        month = dec,
       volume = {499},
       number = {3},
        pages = {4293-4311},
          doi = {10.1093/mnras/staa2390},
archivePrefix = {arXiv},
       eprint = {2007.05648},
 primaryClass = {astro-ph.GA},
       adsurl = {https://ui.adsabs.harvard.edu/abs/2020MNRAS.499.4293S}
}

@article{Aditya2018,
archivePrefix = {arXiv},
arxivId = {1710.00711},
author = {Aditya, J. N.H.S. and Kanekar, Nissim},
doi = {10.1093/mnras/stx2325},
eprint = {1710.00711},
issn = {13652966},
journal = {Monthly Notices of the Royal Astronomical Society},
number = {1},
pages = {59--67},
title = {{A Giant Metrewave Radio Telescope search for associated HI 21 cm absorption in GHz-peaked-spectrum sources}},
volume = {473},
year = {2018}
}

@INPROCEEDINGS{Gupta2016,
       author = {{Gupta}, N. and {Srianand}, R. and {Baan}, W. and {Baker}, A.~J. and {Beswick}, R.~J. and {Bhatnagar}, S. and {Bhattacharya}, D. and {Bosma}, A. and {Carilli}, C. and {Cluver}, M. and {Combes}, F. and {Cress}, C. and {Dutta}, R. and {Fynbo}, J. and {Heald}, G. and {Hilton}, M. and {Hussain}, T. and {Jarvis}, M. and {Jozsa}, G. and {Kamphuis}, P. and {Kembhavi}, A. and {Kerp}, J. and {Kloeckner}, H.~R. and {Krogager}, J. and {Kulkarni}, V.~P. and {Ledoux}, C. and {Mahabal}, A. and {Mauch}, T. and {Moodley}, K. and {Momjian}, E. and {Morganti}, R. and {Noterdaeme}, P. and {Oosterloo}, T. and {Petitjean}, P. and {Schroeder}, A. and {Serra}, P. and {Sievers}, J. and {Spekkens}, K. and {Vaisanen}, P. and {van der Hulst}, T. and {Vivek}, M. and {Wang}, J. and {Wong}, O.~I. and {Zungu}, A.~R.},
        title = "{The MeerKAT Absorption Line Survey (MALS)}",
    booktitle = {MeerKAT Science: On the Pathway to the SKA},
         year = 2016,
        month = jan,
          eid = {14},
        pages = {14},
archivePrefix = {arXiv},
       eprint = {1708.07371},
 primaryClass = {astro-ph.GA},
       adsurl = {https://ui.adsabs.harvard.edu/abs/2016mks..confE..14G}
}

@ARTICLE{Rao2017,
   author = {{Rao}, S.~M. and {Turnshek}, D.~A. and {Sardane}, G.~M. and 
	{Monier}, E.~M.},
    title = "{The statistical properties of neutral gas at z $\lt$ 1.65 from UV measurements of Damped Lyman Alpha systems}",
  journal = {MNRAS},
archivePrefix = "arXiv",
   eprint = {1704.01634},
     year = 2017,
    month = nov,
   volume = 471,
    pages = {3428-3442},
      doi = {10.1093/mnras/stx1787},
   adsurl = {http://adsabs.harvard.edu/abs/2017MNRAS.471.3428R}
}

@ARTICLE{Vermeulen2003,
       author = {{Vermeulen}, R.~C. and {Pihlstr{\"o}m}, Y.~M. and {Tschager}, W. and {de Vries}, W.~H. and {Conway}, J.~E. and {Barthel}, P.~D. and {Baum}, S.~A. and {Braun}, R. and {Bremer}, M.~N. and {Miley}, G.~K. and {O'Dea}, C.~P. and {R{\"o}ttgering}, H.~J.~A. and {Schilizzi}, R.~T. and {Snellen}, I.~A.~G. and {Taylor}, G.~B.},
        title = "{Observations of H I absorbing gas in compact radio sources at cosmological redshifts}",
      journal = {\aap},
         year = 2003,
        month = jun,
       volume = {404},
        pages = {861-870},
          doi = {10.1051/0004-6361:20030468},
archivePrefix = {arXiv},
       eprint = {astro-ph/0304291},
 primaryClass = {astro-ph},
       adsurl = {https://ui.adsabs.harvard.edu/abs/2003A&A...404..861V}
}

@ARTICLE{Allison2012,
       author = {{Allison}, J.~R. and {Curran}, S.~J. and {Emonts}, B.~H.~C. and {Ger{\'e}b}, K. and {Mahony}, E.~K. and {Reeves}, S. and {Sadler}, E.~M. and {Tanna}, A. and {Whiting}, M.~T. and {Zwaan}, M.~A.},
        title = "{A search for 21 cm H I absorption in AT20G compact radio galaxies}",
      journal = {\mnras},
         year = 2012,
        month = jul,
       volume = {423},
       number = {3},
        pages = {2601-2616},
          doi = {10.1111/j.1365-2966.2012.21062.x},
archivePrefix = {arXiv},
       eprint = {1204.1391},
 primaryClass = {astro-ph.CO},
       adsurl = {https://ui.adsabs.harvard.edu/abs/2012MNRAS.423.2601A}
}

@ARTICLE{Gereb2015,
       author = {{Ger{\'e}b}, K. and {Maccagni}, F.~M. and {Morganti}, R. and {Oosterloo}, T.~A.},
        title = "{The HI absorption ``Zoo''}",
      journal = {\aap},
         year = 2015,
        month = mar,
       volume = {575},
          eid = {A44},
        pages = {A44},
          doi = {10.1051/0004-6361/201424655},
archivePrefix = {arXiv},
       eprint = {1411.0361},
 primaryClass = {astro-ph.GA},
       adsurl = {https://ui.adsabs.harvard.edu/abs/2015A&A...575A..44G}
}

@ARTICLE{Glowacki2017,
       author = {{Glowacki}, M. and {Allison}, J.~R. and {Sadler}, E.~M. and {Moss}, V.~A. and {Curran}, S.~J. and {Musaeva}, A. and {Deng}, C. and {Parry}, R. and {Sligo}, M.~C.},
        title = "{H I absorption in nearby compact radio galaxies}",
      journal = {\mnras},
         year = 2017,
        month = may,
       volume = {467},
       number = {3},
        pages = {2766-2786},
          doi = {10.1093/mnras/stx214},
archivePrefix = {arXiv},
       eprint = {1701.07036},
 primaryClass = {astro-ph.GA},
       adsurl = {https://ui.adsabs.harvard.edu/abs/2017MNRAS.467.2766G}
}

@ARTICLE{Yoon2025,
       author = {{Yoon}, Hyein and {Sadler}, Elaine M. and {Mahony}, Elizabeth K. and {Aditya}, J.~N.~H.~S. and {Allison}, James R. and {Glowacki}, Marcin and {Kerrison}, Emily F. and {Moss}, Vanessa A. and {Su}, Renzhi and {Weng}, Simon and {Whiting}, Matthew and {Wong}, O. Ivy and {Callingham}, Joseph R. and {Curran}, Stephen J. and {Darling}, Jeremy and {Edge}, Alastair C. and {Ellison}, Sara L. and {Emig}, Kimberly L. and {Garratt-Smithson}, Lilian and {German}, Gordon and {Grasha}, Kathryn and {Koribalski}, B{\"a}rbel S. and {Morganti}, Raffaella and {Oosterloo}, Tom and {P{\'e}roux}, C{\'e}line and {Pettini}, Max and {Pimbblet}, Kevin A. and {Zheng}, Zheng and {Zwaan}, Martin and {Ball}, Lewis and {Bock}, Douglas C. -J. and {Brodrick}, David and {Bunton}, John D. and {Cooray}, F.~R. and {Edwards}, Philip G. and {Hayman}, Douglas B. and {Hotan}, Aidan W. and {Lee-Waddell}, K. and {McClure-Griffiths}, N.~M. and {Ng}, A. and {Phillips}, Chris J. and {Raja}, Wasim and {Voronkov}, Maxim A. and {Westmeier}, Tobias},
        title = "{The first large absorption survey in H I (FLASH): II. Pilot survey data release and first results}",
      journal = {\pasa},
         year = 2025,
        month = jun,
       volume = {42},
          eid = {e088},
        pages = {e088},
          doi = {10.1017/pasa.2025.10046},
archivePrefix = {arXiv},
       eprint = {2408.06626},
 primaryClass = {astro-ph.GA},
       adsurl = {https://ui.adsabs.harvard.edu/abs/2025PASA...42...88Y}
}

@INPROCEEDINGS{Blyth2016,
       author = {{Blyth}, S. and {Baker}, A.~J. and {Holwerda}, B. and {Bouchard}, A. and {Catinella}, B. and {Chemin}, L. and {Cunnama}, D. and {Dav{\'e}}, R. and {Faltenbacher}, A. and {February}, S. and {Fern{\'a}ndez}, X. and {Gawiser}, E. and {Heywood}, I. and {Kere{\v{s}}}, D. and {Kl{\"o}ckner}, H.~R. and {Lah}, P. and {Lochner}, M. and {Maddox}, N. and {Makhathini}, S. and {Moodley}, K. and {Morganti}, R. and {Obreschkow}, D. and {Oh}, S.~H. and {Pisano}, D.~J. and {Popping}, A. and {Popping}, G. and {Ravindranath}, S. and {Schinnerer}, E. and {Sheth}, K. and {Skelton}, R. and {Smith}, M. and {Srianand}, R. and {Staveley-Smith}, L. and {Vaccari}, M. and {Vaisanen}, P. and {Walter}, F. and {Rawlings}, S. and {Bassett}, B.~A. and {Bershady}, M.~A. and {Briggs}, F.~H. and {Crawford}, S.~M. and {Cress}, C.~M. and {Darling}, J.~K. and {Deane}, R.~P. and {de Blok}, G. and {Elson}, E.~C. and {Frank}, B.~S. and {Henning}, P.~A. and {Hess}, K.~M. and {Hughes}, J.~P. and {Jarvis}, M.~J. and {Kannappan}, S.~J. and {Katz}, N.~S. and {Kraan-Korteweg}, R.~C. and {Lehnert}, M.~D. and {Leroy}, A.~K. and {Meurer}, G.~R. and {Meyer}, M.~J. and {Pisano}, D.~J. and {Schr{\"o}der}, A.~C. and {Smirnov}, O.~M. and {Somerville}, R.~S. and {Stewart}, I.~M. and {van der Heyden}, K.~J. and {Verheijen}, M.~A.~W. and {Wilcots}, E.~M. and {Williams}, T.~B. and {Woudt}, P.~A. and {Wu}, J.~F. and {Zwaan}, M.~A. and {Zwart}, J.~T.~L. and {Oosterloo}, T.~A. and {van Drie}, W.},
        title = "{LADUMA: Looking at the Distant Universe with the MeerKAT Array}",
    booktitle = {MeerKAT Science: On the Pathway to the SKA},
         year = 2016,
        month = jan,
          eid = {4},
        pages = {4},
          doi = {10.22323/1.277.0004},
       adsurl = {https://ui.adsabs.harvard.edu/abs/2016mks..confE...4B}
}

@ARTICLE{Curran2011,
       author = {{Curran}, S.~J. and {Whiting}, M.~T. and {Murphy}, M.~T. and {Webb}, J.~K. and {Bignell}, C. and {Polatidis}, A.~G. and {Wiklind}, T. and {Francis}, P. and {Langston}, G.},
        title = "{Redshifted H I and OH absorption in radio galaxies and quasars}",
      journal = {\mnras},
         year = 2011,
        month = may,
       volume = {413},
       number = {2},
        pages = {1165-1173},
          doi = {10.1111/j.1365-2966.2011.18209.x},
archivePrefix = {arXiv},
       eprint = {1012.1972},
 primaryClass = {astro-ph.CO},
       adsurl = {https://ui.adsabs.harvard.edu/abs/2011MNRAS.413.1165C}
}

@ARTICLE{Yan2016,
       author = {{Yan}, Ting and {Stocke}, John T. and {Darling}, Jeremy and {Momjian}, Emmanuel and {Sharma}, Soniya and {Kanekar}, Nissim},
        title = "{Invisible Active Galactic Nuclei. II. Radio Morphologies and Five New H I 21cm Absorption Line Detectors}",
      journal = {\aj},
         year = 2016,
        month = mar,
       volume = {151},
       number = {3},
          eid = {74},
        pages = {74},
          doi = {10.3847/0004-6256/151/3/74},
archivePrefix = {arXiv},
       eprint = {1512.07707},
 primaryClass = {astro-ph.GA},
       adsurl = {https://ui.adsabs.harvard.edu/abs/2016AJ....151...74Y}
}

@ARTICLE{Chandola2011,
       author = {{Chandola}, Yogesh and {Sirothia}, S.~K. and {Saikia}, D.~J.},
        title = "{H I absorption towards nearby compact radio sources}",
      journal = {\mnras},
         year = 2011,
        month = dec,
       volume = {418},
       number = {3},
        pages = {1787-1795},
          doi = {10.1111/j.1365-2966.2011.19607.x},
archivePrefix = {arXiv},
       eprint = {1108.2242},
 primaryClass = {astro-ph.CO},
       adsurl = {https://ui.adsabs.harvard.edu/abs/2011MNRAS.418.1787C}
}

@ARTICLE{vanGorkom1989,
       author = {{van Gorkom}, J.~H. and {Knapp}, G.~R. and {Ekers}, R.~D. and {Ekers}, D.~D. and {Laing}, R.~A. and {Polk}, K.~S.},
        title = "{H I Absorption in Radio Elliptical Galaxies---Evidence for Infall}",
      journal = {\aj},
         year = 1989,
        month = mar,
       volume = {97},
        pages = {708},
          doi = {10.1086/115016},
       adsurl = {https://ui.adsabs.harvard.edu/abs/1989AJ.....97..708V}
}

@ARTICLE{Carilli1998,
       author = {{Carilli}, C.~L. and {Menten}, Karl M. and {Reid}, Mark J. and {Rupen}, M.~P. and {Yun}, Min Su},
        title = "{Redshifted Neutral Hydrogen 21 Centimeter Absorption toward Red Quasars}",
      journal = {\apj},
         year = 1998,
        month = feb,
       volume = {494},
       number = {1},
        pages = {175-182},
          doi = {10.1086/305191},
archivePrefix = {arXiv},
       eprint = {astro-ph/9709030},
 primaryClass = {astro-ph},
       adsurl = {https://ui.adsabs.harvard.edu/abs/1998ApJ...494..175C}
}

@ARTICLE{Gupta2006,
       author = {{Gupta}, Neeraj and {Salter}, C.~J. and {Saikia}, D.~J. and {Ghosh}, T. and {Jeyakumar}, S.},
        title = "{Probing radio source environments via HI and OH absorption}",
      journal = {\mnras},
         year = 2006,
        month = dec,
       volume = {373},
       number = {3},
        pages = {972-992},
          doi = {10.1111/j.1365-2966.2006.11064.x},
archivePrefix = {arXiv},
       eprint = {astro-ph/0605423},
 primaryClass = {astro-ph},
       adsurl = {https://ui.adsabs.harvard.edu/abs/2006MNRAS.373..972G}
}

@ARTICLE{Morganti2026,
       author = {{Morganti}, Raffaella and {Oosterloo}, Tom and {Tadhunter}, Clive and {Murthy}, Suma},
        title = "{A deep MeerKAT view of associated H I absorption in radio AGNs at intermediate redshift: Role of absorber geometry and conditions of the gas}",
      journal = {\aap},
         year = 2026,
        month = mar,
       volume = {707},
          eid = {A350},
        pages = {A350},
          doi = {10.1051/0004-6361/202558729},
archivePrefix = {arXiv},
       eprint = {2602.09478},
 primaryClass = {astro-ph.GA},
       adsurl = {https://ui.adsabs.harvard.edu/abs/2026A&A...707A.350M}
}

@ARTICLE{Nan2011,
       author = {{Nan}, Rendong and {Li}, Di and {Jin}, Chengjin and {Wang}, Qiming and {Zhu}, Lichun and {Zhu}, Wenbai and {Zhang}, Haiyan and {Yue}, Youling and {Qian}, Lei},
        title = "{The Five-Hundred Aperture Spherical Radio Telescope (fast) Project}",
      journal = {International Journal of Modern Physics D},
         year = 2011,
        month = jan,
       volume = {20},
       number = {6},
        pages = {989-1024},
          doi = {10.1142/S0218271811019335},
archivePrefix = {arXiv},
       eprint = {1105.3794},
 primaryClass = {astro-ph.IM},
       adsurl = {https://ui.adsabs.harvard.edu/abs/2011IJMPD..20..989N}
}

@ARTICLE{Jiang2020,
       author = {{Jiang}, Peng and {Tang}, Ning-Yu and {Hou}, Li-Gang and {Liu}, Meng-Ting and {Kr{\v{c}}o}, Marko and {Qian}, Lei and {Sun}, Jing-Hai and {Ching}, Tao-Chung and {Liu}, Bin and {Duan}, Yan and {Yue}, You-Ling and {Gan}, Heng-Qian and {Yao}, Rui and {Li}, Hui and {Pan}, Gao-Feng and {Yu}, Dong-Jun and {Liu}, Hong-Fei and {Li}, Di and {Peng}, Bo and {Yan}, Jun and {FAST Collaboration}},
        title = "{The fundamental performance of FAST with 19-beam receiver at L band}",
      journal = {Research in Astronomy and Astrophysics},
         year = 2020,
        month = may,
       volume = {20},
       number = {5},
          eid = {064},
        pages = {064},
          doi = {10.1088/1674-4527/20/5/64},
archivePrefix = {arXiv},
       eprint = {2002.01786},
 primaryClass = {astro-ph.IM},
       adsurl = {https://ui.adsabs.harvard.edu/abs/2020RAA....20...64J}
}

@ARTICLE{Su2026,
       author = {{Su}, Yang and {Yu}, Qingzheng and {Fang}, Taotao and {Wang}, Junfeng and {Wu}, Jianfeng and {Zhang}, Bo},
        title = "{A FAST Survey of H I Absorption in Low-power Radio Sources}",
      journal = {\apj},
         year = 2026,
        month = mar,
       volume = {1000},
       number = {1},
          eid = {108},
        pages = {108},
          doi = {10.3847/1538-4357/ae4591},
archivePrefix = {arXiv},
       eprint = {2603.05477},
 primaryClass = {astro-ph.GA},
       adsurl = {https://ui.adsabs.harvard.edu/abs/2026ApJ..1000..108S}
}

@ARTICLE{Hu2025,
       author = {{Hu}, Wenkai and {Wang}, Yougang and {Li}, Yichao and {Yang}, Wenxiu and {Xu}, Yidong and {Wu}, Fengquan and {Pen}, Ue-Li and {Wang}, Jie and {Jing}, Yingjie and {Xu}, Chen and {Chen}, Qingze and {Zheng}, Zheng and {Li}, Di and {Zhu}, Ming and {Zhang}, Xin and {Chen}, Xuelei},
        title = "{The FAST H I 21 cm Absorption Blind Survey. II. Statistical Exploration for Associated and Intervening Systems}",
      journal = {\apjs},
         year = 2025,
        month = mar,
       volume = {277},
       number = {1},
          eid = {25},
        pages = {25},
          doi = {10.3847/1538-4365/adb0c0},
archivePrefix = {arXiv},
       eprint = {2407.14411},
 primaryClass = {astro-ph.GA},
       adsurl = {https://ui.adsabs.harvard.edu/abs/2025ApJS..277...25H}
}

@ARTICLE{Zhang2025,
       author = {{Zhang}, Chuan-Peng and {Zhu}, Ming and {Jiang}, Peng and {Cheng}, Cheng and {Xu}, Jin-Long and {Yu}, Nai-Ping and {Liu}, Xiao-Lan and {Zhang}, Bo},
        title = "{FASHI: An Untargeted Survey of the 21 cm H I Absorption Galaxies with FAST}",
      journal = {\apjs},
         year = 2025,
        month = jan,
       volume = {276},
       number = {1},
          eid = {6},
        pages = {6},
          doi = {10.3847/1538-4365/ad8cd1},
archivePrefix = {arXiv},
       eprint = {2407.15467},
 primaryClass = {astro-ph.GA},
       adsurl = {https://ui.adsabs.harvard.edu/abs/2025ApJS..276....6Z}
}

@ARTICLE{Zhang2024,
       author = {{Zhang}, Chuan-Peng and {Zhu}, Ming and {Jiang}, Peng and {Cheng}, Cheng and {Wang}, Jing and {Wang}, Jie and {Xu}, Jin-Long and {Liu}, Xiao-Lan and {Yu}, Nai-Ping and {Qian}, Lei and {Yu}, Haiyang and {Ai}, Mei and {Jing}, Yingjie and {Xu}, Chen and {Liu}, Ziming and {Guan}, Xin and {Sun}, Chun and {Yang}, Qingliang and {Huang}, Menglin and {Hao}, Qiaoli and {FAST Collaboration}},
        title = "{The FAST all sky H I survey (FASHI): The first release of catalog}",
      journal = {Science China Physics, Mechanics, and Astronomy},
         year = 2024,
        month = jan,
       volume = {67},
       number = {1},
          eid = {219511},
        pages = {219511},
          doi = {10.1007/s11433-023-2219-7},
archivePrefix = {arXiv},
       eprint = {2312.06097},
 primaryClass = {astro-ph.GA},
       adsurl = {https://ui.adsabs.harvard.edu/abs/2024SCPMA..6719511Z}
}

@ARTICLE{Li2018,
       author = {{Li}, Di and {Wang}, Pei and {Qian}, Lei and {Krco}, Marko and {Jiang}, Peng and {Yue}, Youling and {Jin}, Chenjin and {Zhu}, Yan and {Pan}, Zhichen and {Nan}, Rendong and {Dunning}, Alex},
        title = "{FAST in Space: Considerations for a Multibeam, Multipurpose Survey Using China's 500-m Aperture Spherical Radio Telescope (FAST)}",
      journal = {IEEE Microwave Magazine},
         year = 2018,
        month = apr,
       volume = {19},
       number = {3},
        pages = {112-119},
          doi = {10.1109/MMM.2018.2802178},
archivePrefix = {arXiv},
       eprint = {1802.03709},
 primaryClass = {astro-ph.IM},
       adsurl = {https://ui.adsabs.harvard.edu/abs/2018IMMag..19..112L}
}

@ARTICLE{Allison2022,
       author = {{Allison}, James R. and {Sadler}, E.~M. and {Amaral}, A.~D. and {An}, T. and {Curran}, S.~J. and {Darling}, J. and {Edge}, A.~C. and {Ellison}, S.~L. and {Emig}, K.~L. and {Gaensler}, B.~M. and {Garratt-Smithson}, L. and {Glowacki}, M. and {Grasha}, K. and {Koribalski}, B.~S. and {Lagos}, C. del P. and {Lah}, P. and {Mahony}, E.~K. and {Mao}, S.~A. and {Morganti}, R. and {Moss}, V.~A. and {Pettini}, M. and {Pimbblet}, K.~A. and {Power}, C. and {Salas}, P. and {Staveley-Smith}, L. and {Whiting}, M.~T. and {Wong}, O.~I. and {Yoon}, H. and {Zheng}, Z. and {Zwaan}, M.~A.},
        title = "{The First Large Absorption Survey in H I (FLASH): I. Science goals and survey design}",
      journal = {\pasa},
         year = 2022,
        month = jan,
       volume = {39},
          eid = {e010},
        pages = {e010},
          doi = {10.1017/pasa.2022.3},
archivePrefix = {arXiv},
       eprint = {2110.00469},
 primaryClass = {astro-ph.GA},
       adsurl = {https://ui.adsabs.harvard.edu/abs/2022PASA...39...10A}
}

@ARTICLE{Glowacki2019,
       author = {{Glowacki}, M. and {Allison}, J.~R. and {Moss}, V.~A. and {Mahony}, E.~K. and {Sadler}, E.~M. and {Callingham}, J.~R. and {Ellison}, S.~L. and {Whiting}, M.~T. and {Bunton}, J.~D. and {Chippendale}, A.~P. and {Heywood}, I. and {McConnell}, D. and {Raja}, W. and {Voronkov}, M.~A.},
        title = "{An ASKAP survey for H I absorption towards dust-obscured quasars}",
      journal = {\mnras},
         year = 2019,
        month = nov,
       volume = {489},
       number = {4},
        pages = {4926-4943},
          doi = {10.1093/mnras/stz2452},
archivePrefix = {arXiv},
       eprint = {1909.00813},
 primaryClass = {astro-ph.GA},
       adsurl = {https://ui.adsabs.harvard.edu/abs/2019MNRAS.489.4926G}
}

@ARTICLE{Mahony2022,
       author = {{Mahony}, Elizabeth K. and {Allison}, James R. and {Sadler}, Elaine M. and {Ellison}, Sara L. and {Mao}, Sui Ann and {Morganti}, Raffaella and {Moss}, Vanessa A. and {Seta}, Amit and {Tadhunter}, Clive N. and {Weng}, Simon and {Whiting}, Matthew T. and {Yoon}, Hyein and {Bell}, Martin and {Bunton}, John D. and {Harvey-Smith}, Lisa and {Kimball}, Amy and {Koribalski}, B{\"a}rbel S. and {Voronkov}, Max A.},
        title = "{H I absorption at z   0.7 against the lobe of the powerful radio galaxy PKS 0409-75}",
      journal = {\mnras},
         year = 2022,
        month = jan,
       volume = {509},
       number = {2},
        pages = {1690-1702},
          doi = {10.1093/mnras/stab3041},
archivePrefix = {arXiv},
       eprint = {2110.09737},
 primaryClass = {astro-ph.GA},
       adsurl = {https://ui.adsabs.harvard.edu/abs/2022MNRAS.509.1690M}
}

@ARTICLE{Moss2017,
       author = {{Moss}, V.~A. and {Allison}, J.~R. and {Sadler}, E.~M. and {Urquhart}, R. and {Soria}, R. and {Callingham}, J.~R. and {Curran}, S.~J. and {Musaeva}, A. and {Mahony}, E.~K. and {Glowacki}, M. and {Farrell}, S.~A. and {Bannister}, K.~W. and {Chippendale}, A.~P. and {Edwards}, P.~G. and {Harvey-Smith}, L. and {Heywood}, I. and {Hotan}, A.~W. and {Indermuehle}, B.~T. and {Lenc}, E. and {Marvil}, J. and {McConnell}, D. and {Reynolds}, J.~E. and {Voronkov}, M.~A. and {Wark}, R.~M. and {Whiting}, M.~T.},
        title = "{Connecting X-ray absorption and 21 cm neutral hydrogen absorption in obscured radio AGN}",
      journal = {\mnras},
         year = 2017,
        month = nov,
       volume = {471},
       number = {3},
        pages = {2952-2973},
          doi = {10.1093/mnras/stx1679},
archivePrefix = {arXiv},
       eprint = {1707.01542},
 primaryClass = {astro-ph.GA},
       adsurl = {https://ui.adsabs.harvard.edu/abs/2017MNRAS.471.2952M}
}

@ARTICLE{Maddox2021,
       author = {{Maddox}, N. and {Frank}, B.~S. and {Ponomareva}, A.~A. and {Jarvis}, M.~J. and {Adams}, E.~A.~K. and {Dav{\'e}}, R. and {Oosterloo}, T.~A. and {Santos}, M.~G. and {Blyth}, S.~L. and {Glowacki}, M. and {Kraan-Korteweg}, R.~C. and {Mulaudzi}, W. and {Namumba}, B. and {Prandoni}, I. and {Rajohnson}, S.~H.~A. and {Spekkens}, K. and {Adams}, N.~J. and {Bowler}, R.~A.~A. and {Collier}, J.~D. and {Heywood}, I. and {Sekhar}, S. and {Taylor}, A.~R.},
        title = "{MIGHTEE-HI: The H I emission project of the MeerKAT MIGHTEE survey}",
      journal = {\aap},
         year = 2021,
        month = feb,
       volume = {646},
          eid = {A35},
        pages = {A35},
          doi = {10.1051/0004-6361/202039655},
archivePrefix = {arXiv},
       eprint = {2011.09470},
 primaryClass = {astro-ph.GA},
       adsurl = {https://ui.adsabs.harvard.edu/abs/2021A&A...646A..35M}
}

@ARTICLE{Jarvis2025,
       author = {{Jarvis}, Matt J. and {Tudorache}, Madalina N. and {Heywood}, I. and {Ponomareva}, Anastasia A. and {Baes}, M. and {Maddox}, Natasha and {Spekkens}, Kristine and {V{\u{a}}r{\u{a}}{\textcommabelow s}teanu}, Andreea and {Hale}, C.~L. and {Santos}, Mario G. and {Varadaraj}, R.~G. and {Adams}, Elizabeth A.~K. and {Bianchetti}, Alessandro and {Catinella}, Barbara and {Delhaize}, Jacinta and {Maksymowicz-Maciata}, M. and {Pi{\~n}a}, Pavel E. Mancera and {Pan}, Hengxing and {Saintonge}, Am{\'e}lie and {Sharma}, Gauri and {Wong}, O. Ivy},
        title = "{MIGHTEE-H I: the direct detection of neutral hydrogen in galaxies at z > 0.25}",
      journal = {\mnras},
         year = 2025,
        month = nov,
       volume = {544},
       number = {1},
        pages = {193-210},
          doi = {10.1093/mnras/staf1702},
archivePrefix = {arXiv},
       eprint = {2506.11935},
 primaryClass = {astro-ph.GA},
       adsurl = {https://ui.adsabs.harvard.edu/abs/2025MNRAS.544..193J}
}

@ARTICLE{Heywood2024,
       author = {{Heywood}, I. and {Ponomareva}, A.~A. and {Maddox}, N. and {Jarvis}, M.~J. and {Frank}, B.~S. and {Adams}, E.~A.~K. and {Baes}, M. and {Bianchetti}, A. and {Collier}, J.~D. and {Deane}, R.~P. and {Glowacki}, M. and {Jung}, S.~L. and {Pan}, H. and {Rajohnson}, S.~H.~A. and {Rodighiero}, G. and {Ruffa}, I. and {Santos}, M.~G. and {Sinigaglia}, F. and {Vaccari}, M.},
        title = "{MIGHTEE-H I: deep spectral line observations of the COSMOS field}",
      journal = {\mnras},
         year = 2024,
        month = oct,
       volume = {534},
       number = {1},
        pages = {76-96},
          doi = {10.1093/mnras/stae2081},
archivePrefix = {arXiv},
       eprint = {2409.17713},
 primaryClass = {astro-ph.GA},
       adsurl = {https://ui.adsabs.harvard.edu/abs/2024MNRAS.534...76H}
}

@ARTICLE{Glowacki2022,
       author = {{Glowacki}, Marcin and {Collier}, Jordan D. and {Kazemi-Moridani}, Amir and {Frank}, Bradley and {Roberts}, Hayley and {Darling}, Jeremy and {Kl{\"o}ckner}, Hans-Rainer and {Adams}, Nathan and {Baker}, Andrew J. and {Bershady}, Matthew and {Blecher}, Tariq and {Blyth}, Sarah-Louise and {Bowler}, Rebecca and {Catinella}, Barbara and {Chemin}, Laurent and {Crawford}, Steven M. and {Cress}, Catherine and {Dav{\'e}}, Romeel and {Deane}, Roger and {de Blok}, Erwin and {Delhaize}, Jacinta and {Duncan}, Kenneth and {Elson}, Ed and {February}, Sean and {Gawiser}, Eric and {Hatfield}, Peter and {Healy}, Julia and {Henning}, Patricia and {Hess}, Kelley M. and {Heywood}, Ian and {Holwerda}, Benne W. and {Hoosain}, Munira and {Hughes}, John P. and {Hutchens}, Zackary L. and {Jarvis}, Matt and {Kannappan}, Sheila and {Katz}, Neal and {Kere{\v{s}}}, Du{\v{s}}an and {Korsaga}, Marie and {Kraan-Korteweg}, Ren{\'e}e C. and {Lah}, Philip and {Lochner}, Michelle and {Maddox}, Natasha and {Makhathini}, Sphesihle and {Meurer}, Gerhardt R. and {Meyer}, Martin and {Obreschkow}, Danail and {Oh}, Se-Heon and {Oosterloo}, Tom and {Oppor}, Joshua and {Pan}, Hengxing and {Pisano}, D.~J. and {Randriamiarinarivo}, Nandrianina and {Ravindranath}, Swara and {Schr{\"o}der}, Anja C. and {Skelton}, Rosalind and {Smirnov}, Oleg and {Smith}, Mathew and {Somerville}, Rachel S. and {Srianand}, Raghunathan and {Staveley-Smith}, Lister and {Tanaka}, Masayuki and {Vaccari}, Mattia and {van Driel}, Wim and {Verheijen}, Marc and {Walter}, Fabian and {Wu}, John F. and {Zwaan}, Martin A.},
        title = "{Looking at the Distant Universe with the MeerKAT Array: Discovery of a Luminous OH Megamaser at z > 0.5}",
      journal = {\apjl},
         year = 2022,
        month = may,
       volume = {931},
       number = {1},
          eid = {L7},
        pages = {L7},
          doi = {10.3847/2041-8213/ac63b0},
archivePrefix = {arXiv},
       eprint = {2204.02523},
 primaryClass = {astro-ph.GA},
       adsurl = {https://ui.adsabs.harvard.edu/abs/2022ApJ...931L...7G}
}

@ARTICLE{Kazemi-Moridani2025,
       author = {{Kazemi-Moridani}, Amir and {Baker}, Andrew J. and {Verheijen}, Marc and {Gawiser}, Eric and {Blyth}, Sarah-Louise and {Obreschkow}, Danail and {Chemin}, Laurent and {Collier}, Jordan D. and {Cook}, Kyle W. and {Delhaize}, Jacinta and {Elson}, Ed and {Frank}, Bradley S. and {Glowacki}, Marcin and {Hess}, Kelley M. and {Holwerda}, Benne W. and {Hutchens}, Zackary L. and {Jarvis}, Matt J. and {Kaasinen}, Melanie and {Makhathini}, Sphesihle and {Mohapatra}, Abhisek and {Pan}, Hengxing and {Schr{\"o}der}, Anja C. and {Stockenstroom}, Leyya and {Vaccari}, Mattia and {Westmeier}, Tobias and {Wu}, John F. and {Zwaan}, Martin},
        title = "{Looking at the Distant Universe with the MeerKAT Array: The H I Mass Function in the Local Universe}",
      journal = {\apj},
         year = 2025,
        month = mar,
       volume = {981},
       number = {2},
          eid = {208},
        pages = {208},
          doi = {10.3847/1538-4357/ad9f3f},
archivePrefix = {arXiv},
       eprint = {2412.11426},
 primaryClass = {astro-ph.GA},
       adsurl = {https://ui.adsabs.harvard.edu/abs/2025ApJ...981..208K}
}

@INPROCEEDINGS{Collier2021,
       author = {{Collier}, Jordan D. and {Frank}, Bradley and {Sekhar}, Srikrishna and {Taylor}, Andrew R.},
        title = "{The IDIA PROCESSMEERKAT pipeline: Fast CASA Processing on a Cloud-Based HPC Cluster}",
    booktitle = {2021 XXXIVth General Assembly and Scientific Symposium of the International Union of Radio Science (URSI GASS)},
         year = 2021,
        month = oct,
    publisher = {IEEE},
          eid = {4},
        pages = {4},
          doi = {10.23919/URSIGASS51995.2021.9560276},
       adsurl = {https://ui.adsabs.harvard.edu/abs/2021ursi.confE...4C}
}

@ARTICLE{Duchesne2023,
       author = {{Duchesne}, S.~W. and {Thomson}, A.~J.~M. and {Pritchard}, J. and {Lenc}, E. and {Moss}, V.~A. and {McConnell}, D. and {Wieringa}, M.~H. and {Whiting}, M.~T. and {Wang}, Z. and {Wang}, Y. and {Rose}, K. and {Raja}, W. and {Murphy}, Tara and {Leung}, J.~K. and {Huynh}, M.~T. and {Hotan}, A.~W. and {Hodgson}, T. and {Heald}, G.~H.},
        title = "{The Rapid ASKAP Continuum Survey IV: continuum imaging at 1367.5 MHz and the first data release of RACS-mid}",
      journal = {\pasa},
         year = 2023,
        month = aug,
       volume = {40},
          eid = {e034},
        pages = {e034},
          doi = {10.1017/pasa.2023.31},
archivePrefix = {arXiv},
       eprint = {2306.07194},
 primaryClass = {astro-ph.IM},
       adsurl = {https://ui.adsabs.harvard.edu/abs/2023PASA...40...34D}
}

@ARTICLE{Hale2025,
       author = {{Hale}, C.~L. and {Heywood}, I. and {Jarvis}, M.~J. and {Whittam}, I.~H. and {Best}, P.~N. and {An}, Fangxia and {Bowler}, R.~A.~A. and {Harrison}, I. and {Matthews}, A. and {Smith}, D.~J.~B. and {Taylor}, A.~R. and {Vaccari}, M.},
        title = "{MIGHTEE: the continuum survey Data Release 1}",
      journal = {\mnras},
         year = 2025,
        month = jan,
       volume = {536},
       number = {3},
        pages = {2187-2211},
          doi = {10.1093/mnras/stae2528},
archivePrefix = {arXiv},
       eprint = {2411.04958},
 primaryClass = {astro-ph.GA},
       adsurl = {https://ui.adsabs.harvard.edu/abs/2025MNRAS.536.2187H}
}

@ARTICLE{Hotan2021,
       author = {{Hotan}, A.~W. and {Bunton}, J.~D. and {Chippendale}, A.~P. and {Whiting}, M. and {Tuthill}, J. and {Moss}, V.~A. and {McConnell}, D. and {Amy}, S.~W. and {Huynh}, M.~T. and {Allison}, J.~R. and {Anderson}, C.~S. and {Bannister}, K.~W. and {Bastholm}, E. and {Beresford}, R. and {Bock}, D.~C.-J. and {Bolton}, R. and {Chapman}, J.~M. and {Chow}, K. and {Collier}, J.~D. and {Cooray}, F.~R. and {Cornwell}, T.~J. and {Diamond}, P.~J. and {Edwards}, P.~G. and {Feain}, I.~J. and {Franzen}, T.~M.~O. and {George}, D. and {Gupta}, N. and {Hampson}, G.~A. and {Harvey-Smith}, L. and {Hayman}, D.~B. and {Heywood}, I. and {Jacka}, C. and {Jackson}, C.~A. and {Jackson}, S. and {Jeganathan}, K. and {Johnston}, S. and {Kesteven}, M. and {Kleiner}, D. and {Koribalski}, B.~S. and {Lee-Waddell}, K. and {Lenc}, E. and {Lensson}, E.~S. and {Mackay}, S. and {Mahony}, E.~K. and {McClure-Griffiths}, N.~M. and {McConigley}, R. and {Mirtschin}, P. and {Ng}, A.~K. and {Norris}, R.~P. and {Pearce}, S.~E. and {Phillips}, C. and {Pilawa}, M.~A. and {Raja}, W. and {Reynolds}, J.~E. and {Roberts}, P. and {Roxby}, D.~N. and {Sadler}, E.~M. and {Shields}, M. and {Schinckel}, A.~E.~T. and {Serra}, P. and {Shaw}, R.~D. and {Sweetnam}, T. and {Troup}, E.~R. and {Tzioumis}, A. and {Voronkov}, M.~A. and {Westmeier}, T.},
        title = "{Australian square kilometre array pathfinder: I. system description}",
      journal = {\pasa},
         year = 2021,
        month = mar,
       volume = {38},
          eid = {e009},
        pages = {e009},
          doi = {10.1017/pasa.2021.1},
archivePrefix = {arXiv},
       eprint = {2102.01870},
 primaryClass = {astro-ph.IM},
       adsurl = {https://ui.adsabs.harvard.edu/abs/2021PASA...38....9H}
}

@ARTICLE{Wang2026,
       author = {{Wang}, Kuo-Song and {Simmonds}, Robert and {Comrie}, Angus and {Hwang}, Yu-Hsuan and {Pi{\'n}ska}, Adrianna and {Harris}, Pamela and {Moraghan}, Anthony and {Pang}, Qi and {Raul-Omar}, Carli and {Hou}, Kuan-Chou and {Aikema}, David and {Chiang}, Cheng-Chin and {Chang}, Tien-Hao and {Hsu}, Shou-Chieh and {Lin}, Ming-Yi and {Gao}, Zhen-Kai and {Huang}, Po-Sheng and {Hibbard}, John and {Ott}, Juergen and {Collier}, Jordan and {Stoehr}, Felix and {Raba}, Ryan and {Kirkham}, Kechil and {Rosolowsky}, Erik and {Kern}, Jeff and {Lee}, Chin-Fei and {Taylor}, Russ and {CARTA Collaboration}},
        title = "{CARTA{\textemdash}Cube Analysis and Rendering Tool for Astronomy: A Tool for Big Imaging Data}",
      journal = {\pasp},
         year = 2026,
        month = feb,
       volume = {138},
       number = {2},
          eid = {024506},
        pages = {024506},
          doi = {10.1088/1538-3873/ae3eb4},
       adsurl = {https://ui.adsabs.harvard.edu/abs/2026PASP..138b4506W}
}

@ARTICLE{Comrie2020,
       author = {{Comrie}, A. and {Pi{\'n}ska}, A. and {Simmonds}, R. and {Taylor}, A.~R.},
        title = "{Development and application of an HDF5 schema for SKA-scale image cube visualization}",
      journal = {Astronomy and Computing},
         year = 2020,
        month = jul,
       volume = {32},
          eid = {100389},
        pages = {100389},
          doi = {10.1016/j.ascom.2020.100389},
       adsurl = {https://ui.adsabs.harvard.edu/abs/2020A&C....3200389C}
}

@ARTICLE{Morganti2018,
       author = {{Morganti}, Raffaella and {Oosterloo}, Tom},
        title = "{The interstellar and circumnuclear medium of active nuclei traced by H i 21 cm absorption}",
      journal = {\aapr},
         year = 2018,
        month = jul,
       volume = {26},
       number = {1},
          eid = {4},
        pages = {4},
          doi = {10.1007/s00159-018-0109-x},
archivePrefix = {arXiv},
       eprint = {1807.01475},
 primaryClass = {astro-ph.GA},
       adsurl = {https://ui.adsabs.harvard.edu/abs/2018A&ARv..26....4M}
}

@ARTICLE{Wolfe1975,
       author = {{Wolfe}, A.~M. and {Burbidge}, G.~R.},
        title = "{Physical conditions and the location of the absorption-line systems in the QSO 3C 286 and the BL Lacertae object PKS 0735+178.}",
      journal = {\apj},
         year = 1975,
        month = sep,
       volume = {200},
        pages = {548-557},
          doi = {10.1086/153821},
       adsurl = {https://ui.adsabs.harvard.edu/abs/1975ApJ...200..548W}
}

@ARTICLE{Hales2014,
       author = {{Hales}, C.~A. and {Norris}, R.~P. and {Gaensler}, B.~M. and {Middelberg}, E. and {Chow}, K.~E. and {Hopkins}, A.~M. and {Huynh}, M.~T. and {Lenc}, E. and {Mao}, M.~Y.},
        title = "{ATLAS 1.4 GHz Data Release 2 - I. Observations of the CDF-S and ELAIS-S1 fields and methods for constructing differential number counts}",
      journal = {\mnras},
         year = 2014,
        month = jul,
       volume = {441},
       number = {3},
        pages = {2555-2592},
          doi = {10.1093/mnras/stu576},
archivePrefix = {arXiv},
       eprint = {1403.5307},
 primaryClass = {astro-ph.GA},
       adsurl = {https://ui.adsabs.harvard.edu/abs/2014MNRAS.441.2555H}
}

@ARTICLE{Wright2010,
       author = {{Wright}, Edward L. and {Eisenhardt}, Peter R.~M. and {Mainzer}, Amy K. and {Ressler}, Michael E. and {Cutri}, Roc M. and {Jarrett}, Thomas and {Kirkpatrick}, J. Davy and {Padgett}, Deborah and {McMillan}, Robert S. and {Skrutskie}, Michael and {Stanford}, S.~A. and {Cohen}, Martin and {Walker}, Russell G. and {Mather}, John C. and {Leisawitz}, David and {Gautier}, III, Thomas N. and {McLean}, Ian and {Benford}, Dominic and {Lonsdale}, Carol J. and {Blain}, Andrew and {Mendez}, Bryan and {Irace}, William R. and {Duval}, Valerie and {Liu}, Fengchuan and {Royer}, Don and {Heinrichsen}, Ingolf and {Howard}, Joan and {Shannon}, Mark and {Kendall}, Martha and {Walsh}, Amy L. and {Larsen}, Mark and {Cardon}, Joel G. and {Schick}, Scott and {Schwalm}, Mark and {Abid}, Mohamed and {Fabinsky}, Beth and {Naes}, Larry and {Tsai}, Chao-Wei},
        title = "{The Wide-field Infrared Survey Explorer (WISE): Mission Description and Initial On-orbit Performance}",
      journal = {\aj},
         year = 2010,
        month = dec,
       volume = {140},
       number = {6},
        pages = {1868-1881},
          doi = {10.1088/0004-6256/140/6/1868},
archivePrefix = {arXiv},
       eprint = {1008.0031},
 primaryClass = {astro-ph.IM},
       adsurl = {https://ui.adsabs.harvard.edu/abs/2010AJ....140.1868W}
}

@ARTICLE{Westmeier2021,
       author = {{Westmeier}, T. and {Kitaeff}, S. and {Pallot}, D. and {Serra}, P. and {van der Hulst}, J.~M. and {Jurek}, R.~J. and {Elagali}, A. and {For}, B.-Q. and {Kleiner}, D. and {Koribalski}, B.~S. and {Lee-Waddell}, K. and {Mould}, J.~R. and {Reynolds}, T.~N. and {Rhee}, J. and {Staveley-Smith}, L.},
        title = "{SOFIA 2 - an automated, parallel H I source finding pipeline for the WALLABY survey}",
      journal = {\mnras},
         year = 2021,
        month = sep,
       volume = {506},
       number = {3},
        pages = {3962-3976},
          doi = {10.1093/mnras/stab1881},
archivePrefix = {arXiv},
       eprint = {2106.15789},
 primaryClass = {astro-ph.IM},
       adsurl = {https://ui.adsabs.harvard.edu/abs/2021MNRAS.506.3962W}
}

@ARTICLE{Serra2015,
       author = {{Serra}, Paolo and {Westmeier}, Tobias and {Giese}, Nadine and {Jurek}, Russell and {Fl{\"o}er}, Lars and {Popping}, Attila and {Winkel}, Benjamin and {van der Hulst}, Thijs and {Meyer}, Martin and {Koribalski}, B{\"a}rbel S. and {Staveley-Smith}, Lister and {Courtois}, H{\'e}l{\`e}ne},
        title = "{SOFIA: a flexible source finder for 3D spectral line data}",
      journal = {\mnras},
         year = 2015,
        month = apr,
       volume = {448},
       number = {2},
        pages = {1922-1929},
          doi = {10.1093/mnras/stv079},
archivePrefix = {arXiv},
       eprint = {1501.03906},
 primaryClass = {astro-ph.IM},
       adsurl = {https://ui.adsabs.harvard.edu/abs/2015MNRAS.448.1922S}
}

@misc{Hess2022,
       author = {{Hess}, Kelley M. and {Serra}, Paolo and {Boschman}, Leon and {Shen}, Austin and {Healy}, Julia},
        title = "{kmhess/SoFiA-image-pipeline: SoFiA Image Pipeline v1.2.0}",
         year = 2022,
        month = jul,
          eid = {10.5281/zenodo.6821586},
          doi = {10.5281/zenodo.6821586},
      version = {v1.2.0},
    publisher = {Zenodo},
       adsurl = {https://ui.adsabs.harvard.edu/abs/2022zndo...6821586H}
}

@ARTICLE{Dey2019,
       author = {{Dey}, Arjun and {Schlegel}, David J. and {Lang}, Dustin and {Blum}, Robert and {Burleigh}, Kaylan and {Fan}, Xiaohui and {Findlay}, Joseph R. and {Finkbeiner}, Doug and {Herrera}, David and {Juneau}, St{\'e}phanie and {Landriau}, Martin and {Levi}, Michael and {McGreer}, Ian and {Meisner}, Aaron and {Myers}, Adam D. and {Moustakas}, John and {Nugent}, Peter and {Patej}, Anna and {Schlafly}, Edward F. and {Walker}, Alistair R. and {Valdes}, Francisco and {Weaver}, Benjamin A. and {Y{\`e}che}, Christophe and {Zou}, Hu and {Zhou}, Xu and {Abareshi}, Behzad and {Abbott}, T.~M.~C. and {Abolfathi}, Bela and {Aguilera}, C. and {Alam}, Shadab and {Allen}, Lori and {Alvarez}, A. and {Annis}, James and {Ansarinejad}, Behzad and {Aubert}, Marie and {Beechert}, Jacqueline and {Bell}, Eric F. and {BenZvi}, Segev Y. and {Beutler}, Florian and {Bielby}, Richard M. and {Bolton}, Adam S. and {Brice{\~n}o}, C{\'e}sar and {Buckley-Geer}, Elizabeth J. and {Butler}, Karen and {Calamida}, Annalisa and {Carlberg}, Raymond G. and {Carter}, Paul and {Casas}, Ricard and {Castander}, Francisco J. and {Choi}, Yumi and {Comparat}, Johan and {Cukanovaite}, Elena and {Delubac}, Timoth{\'e}e and {DeVries}, Kaitlin and {Dey}, Sharmila and {Dhungana}, Govinda and {Dickinson}, Mark and {Ding}, Zhejie and {Donaldson}, John B. and {Duan}, Yutong and {Duckworth}, Christopher J. and {Eftekharzadeh}, Sarah and {Eisenstein}, Daniel J. and {Etourneau}, Thomas and {Fagrelius}, Parker A. and {Farihi}, Jay and {Fitzpatrick}, Mike and {Font-Ribera}, Andreu and {Fulmer}, Leah and {G{\"a}nsicke}, Boris T. and {Gaztanaga}, Enrique and {George}, Koshy and {Gerdes}, David W. and {Gontcho}, Satya Gontcho A. and {Gorgoni}, Claudio and {Green}, Gregory and {Guy}, Julien and {Harmer}, Diane and {Hernandez}, M. and {Honscheid}, Klaus and {Huang}, Lijuan Wendy and {James}, David J. and {Jannuzi}, Buell T. and {Jiang}, Linhua and {Joyce}, Richard and {Karcher}, Armin and {Karkar}, Sonia and {Kehoe}, Robert and {Kneib}, Jean-Paul and {Kueter-Young}, Andrea and {Lan}, Ting-Wen and {Lauer}, Tod R. and {Le Guillou}, Laurent and {Le Van Suu}, Auguste and {Lee}, Jae Hyeon and {Lesser}, Michael and {Perreault Levasseur}, Laurence and {Li}, Ting S. and {Mann}, Justin L. and {Marshall}, Robert and {Mart{\'\i}nez-V{\'a}zquez}, C.~E. and {Martini}, Paul and {du Mas des Bourboux}, H{\'e}lion and {McManus}, Sean and {Meier}, Tobias Gabriel and {M{\'e}nard}, Brice and {Metcalfe}, Nigel and {Mu{\~n}oz-Guti{\'e}rrez}, Andrea and {Najita}, Joan and {Napier}, Kevin and {Narayan}, Gautham and {Newman}, Jeffrey A. and {Nie}, Jundan and {Nord}, Brian and {Norman}, Dara J. and {Olsen}, Knut A.~G. and {Paat}, Anthony and {Palanque-Delabrouille}, Nathalie and {Peng}, Xiyan and {Poppett}, Claire L. and {Poremba}, Megan R. and {Prakash}, Abhishek and {Rabinowitz}, David and {Raichoor}, Anand and {Rezaie}, Mehdi and {Robertson}, A.~N. and {Roe}, Natalie A. and {Ross}, Ashley J. and {Ross}, Nicholas P. and {Rudnick}, Gregory and {Safonova}, Sasha and {Saha}, Abhijit and {S{\'a}nchez}, F. Javier and {Savary}, Elodie and {Schweiker}, Heidi and {Scott}, Adam and {Seo}, Hee-Jong and {Shan}, Huanyuan and {Silva}, David R. and {Slepian}, Zachary and {Soto}, Christian and {Sprayberry}, David and {Staten}, Ryan and {Stillman}, Coley M. and {Stupak}, Robert J. and {Summers}, David L. and {Sien Tie}, Suk and {Tirado}, H. and {Vargas-Maga{\~n}a}, Mariana and {Vivas}, A. Katherina and {Wechsler}, Risa H. and {Williams}, Doug and {Yang}, Jinyi and {Yang}, Qian and {Yapici}, Tolga and {Zaritsky}, Dennis and {Zenteno}, A. and {Zhang}, Kai and {Zhang}, Tianmeng and {Zhou}, Rongpu and {Zhou}, Zhimin},
        title = "{Overview of the DESI Legacy Imaging Surveys}",
      journal = {\aj},
         year = 2019,
        month = may,
       volume = {157},
       number = {5},
          eid = {168},
        pages = {168},
          doi = {10.3847/1538-3881/ab089d},
archivePrefix = {arXiv},
       eprint = {1804.08657},
 primaryClass = {astro-ph.IM},
       adsurl = {https://ui.adsabs.harvard.edu/abs/2019AJ....157..168D}
}

@ARTICLE{Mao2012,
       author = {{Mao}, Minnie Y. and {Sharp}, Rob and {Norris}, Ray P. and {Hopkins}, Andrew M. and {Seymour}, Nick and {Lovell}, James E.~J. and {Middelberg}, Enno and {Randall}, Kate E. and {Sadler}, Elaine M. and {Saikia}, D.~J. and {Shabala}, Stanislav S. and {Zinn}, Peter-Christian},
        title = "{The Australia Telescope Large Area Survey: spectroscopic catalogue and radio luminosity functions}",
      journal = {\mnras},
         year = 2012,
        month = nov,
       volume = {426},
       number = {4},
        pages = {3334-3348},
          doi = {10.1111/j.1365-2966.2012.21913.x},
archivePrefix = {arXiv},
       eprint = {1208.2722},
 primaryClass = {astro-ph.CO},
       adsurl = {https://ui.adsabs.harvard.edu/abs/2012MNRAS.426.3334M}
}

@ARTICLE{Cluver2014,
       author = {{Cluver}, M.~E. and {Jarrett}, T.~H. and {Hopkins}, A.~M. and {Driver}, S.~P. and {Liske}, J. and {Gunawardhana}, M.~L.~P. and {Taylor}, E.~N. and {Robotham}, A.~S.~G. and {Alpaslan}, M. and {Baldry}, I. and {Brown}, M.~J.~I. and {Peacock}, J.~A. and {Popescu}, C.~C. and {Tuffs}, R.~J. and {Bauer}, A.~E. and {Bland-Hawthorn}, J. and {Colless}, M. and {Holwerda}, B.~W. and {Lara-L{\'o}pez}, M.~A. and {Leschinski}, K. and {L{\'o}pez-S{\'a}nchez}, A.~R. and {Norberg}, P. and {Owers}, M.~S. and {Wang}, L. and {Wilkins}, S.~M.},
        title = "{Galaxy and Mass Assembly (GAMA): Mid-infrared Properties and Empirical Relations from WISE}",
      journal = {\apj},
         year = 2014,
        month = feb,
       volume = {782},
       number = {2},
          eid = {90},
        pages = {90},
          doi = {10.1088/0004-637X/782/2/90},
archivePrefix = {arXiv},
       eprint = {1401.0837},
 primaryClass = {astro-ph.GA},
       adsurl = {https://ui.adsabs.harvard.edu/abs/2014ApJ...782...90C}
}

@ARTICLE{Lee2013,
       author = {{Lee}, Jong Chul and {Hwang}, Ho Seong and {Ko}, Jongwan},
        title = "{The Calibration of Star Formation Rate Indicators for WISE 22 {\ensuremath{\mu}}m-Selected Galaxies in the Sloan Digital Sky Survey}",
      journal = {\apj},
         year = 2013,
        month = sep,
       volume = {774},
       number = {1},
          eid = {62},
        pages = {62},
          doi = {10.1088/0004-637X/774/1/62},
archivePrefix = {arXiv},
       eprint = {1307.4078},
 primaryClass = {astro-ph.CO},
       adsurl = {https://ui.adsabs.harvard.edu/abs/2013ApJ...774...62L}
}

@ARTICLE{Chandola2017,
       author = {{Chandola}, Yogesh and {Saikia}, D.~J.},
        title = "{H I absorption towards low-luminosity radio-loud active galactic nuclei of different accretion modes and WISE colours}",
      journal = {\mnras},
         year = 2017,
        month = feb,
       volume = {465},
       number = {1},
        pages = {997-1007},
          doi = {10.1093/mnras/stw2705},
archivePrefix = {arXiv},
       eprint = {1607.00841},
 primaryClass = {astro-ph.GA},
       adsurl = {https://ui.adsabs.harvard.edu/abs/2017MNRAS.465..997C}
}

@ARTICLE{Hale2021,
       author = {{Hale}, Catherine L. and {McConnell}, D. and {Thomson}, A.~J.~M. and {Lenc}, E. and {Heald}, G.~H. and {Hotan}, A.~W. and {Leung}, J.~K. and {Moss}, V.~A. and {Murphy}, T. and {Pritchard}, J. and {Sadler}, E.~M. and {Stewart}, A.~J. and {Whiting}, M.~T.},
        title = "{The Rapid ASKAP Continuum Survey Paper II: First Stokes I Source Catalogue Data Release}",
      journal = {\pasa},
         year = 2021,
        month = nov,
       volume = {38},
          eid = {e058},
        pages = {e058},
          doi = {10.1017/pasa.2021.47},
archivePrefix = {arXiv},
       eprint = {2109.00956},
 primaryClass = {astro-ph.GA},
       adsurl = {https://ui.adsabs.harvard.edu/abs/2021PASA...38...58H}
}

@ARTICLE{Shirley2021,
       author = {{Shirley}, R. and {Duncan}, K. and {Campos Varillas}, M.~C. and {Hurley}, P.~D. and {Ma{\l}ek}, K. and {Roehlly}, Y. and {Smith}, M.~W.~L. and {Aussel}, H. and {Bakx}, T. and {Buat}, V. and {Burgarella}, D. and {Christopher}, N. and {Duivenvoorden}, S. and {Eales}, S. and {Efstathiou}, A. and {Gonz{\'a}lez Solares}, E.~A. and {Griffin}, M. and {Jarvis}, M. and {Faro}, B. Lo and {Marchetti}, L. and {McCheyne}, I. and {Papadopoulos}, A. and {Penner}, K. and {Pons}, E. and {Prescott}, M. and {Rigby}, E. and {Rottgering}, H. and {Saxena}, A. and {Scudder}, J. and {Vaccari}, M. and {Wang}, L. and {Oliver}, S.~J.},
        title = "{HELP: the Herschel Extragalactic Legacy Project}",
      journal = {\mnras},
         year = 2021,
        month = oct,
       volume = {507},
       number = {1},
        pages = {129-155},
          doi = {10.1093/mnras/stab1526},
archivePrefix = {arXiv},
       eprint = {2105.05659},
 primaryClass = {astro-ph.GA},
       adsurl = {https://ui.adsabs.harvard.edu/abs/2021MNRAS.507..129S}
}

@ARTICLE{Curran2021,
       author = {{Curran}, S.~J.},
        title = "{Intervening or associated? Machine learning classification of redshifted H I 21-cm absorption}",
      journal = {\mnras},
         year = 2021,
        month = sep,
       volume = {506},
       number = {1},
        pages = {1548-1556},
          doi = {10.1093/mnras/stab1865},
archivePrefix = {arXiv},
       eprint = {2106.14551},
 primaryClass = {astro-ph.IM},
       adsurl = {https://ui.adsabs.harvard.edu/abs/2021MNRAS.506.1548C}
}

@ARTICLE{Chandola2024,
       author = {{Chandola}, Yogesh and {Saikia}, D.~J. and {Ma}, Yin-Zhe and {Zheng}, Zheng and {Tsai}, Chao-Wei and {Li}, Di and {Tramonte}, Denis and {Pan}, Hengxing},
        title = "{FAST Survey of H I and OH Absorption toward Extragalactic Radio Sources}",
      journal = {\apj},
         year = 2024,
        month = sep,
       volume = {973},
       number = {1},
          eid = {48},
        pages = {48},
          doi = {10.3847/1538-4357/ad5d5c},
archivePrefix = {arXiv},
       eprint = {2406.20026},
 primaryClass = {astro-ph.GA},
       adsurl = {https://ui.adsabs.harvard.edu/abs/2024ApJ...973...48C}
}

@ARTICLE{Condon1989,
       author = {{Condon}, J.~J.},
        title = "{The 1.4 GHz Luminosity Function and Its Evolution}",
      journal = {\apj},
         year = 1989,
        month = mar,
       volume = {338},
        pages = {13},
          doi = {10.1086/167176},
       adsurl = {https://ui.adsabs.harvard.edu/abs/1989ApJ...338...13C}
}

@ARTICLE{Coil2011,
       author = {{Coil}, Alison L. and {Blanton}, Michael R. and {Burles}, Scott M. and {Cool}, Richard J. and {Eisenstein}, Daniel J. and {Moustakas}, John and {Wong}, Kenneth C. and {Zhu}, Guangtun and {Aird}, James and {Bernstein}, Rebecca A. and {Bolton}, Adam S. and {Hogg}, David W.},
        title = "{The PRIsm MUlti-object Survey (PRIMUS). I. Survey Overview and Characteristics}",
      journal = {\apj},
         year = 2011,
        month = nov,
       volume = {741},
       number = {1},
          eid = {8},
        pages = {8},
          doi = {10.1088/0004-637X/741/1/8},
archivePrefix = {arXiv},
       eprint = {1011.4307},
 primaryClass = {astro-ph.CO},
       adsurl = {https://ui.adsabs.harvard.edu/abs/2011ApJ...741....8C}
}

@ARTICLE{Cool2013,
       author = {{Cool}, Richard J. and {Moustakas}, John and {Blanton}, Michael R. and {Burles}, Scott M. and {Coil}, Alison L. and {Eisenstein}, Daniel J. and {Wong}, Kenneth C. and {Zhu}, Guangtun and {Aird}, James and {Bernstein}, Rebecca A. and {Bolton}, Adam S. and {Hogg}, David W. and {Mendez}, Alexander J.},
        title = "{The PRIsm MUlti-object Survey (PRIMUS). II. Data Reduction and Redshift Fitting}",
      journal = {\apj},
         year = 2013,
        month = apr,
       volume = {767},
       number = {2},
          eid = {118},
        pages = {118},
          doi = {10.1088/0004-637X/767/2/118},
archivePrefix = {arXiv},
       eprint = {1303.2672},
 primaryClass = {astro-ph.CO},
       adsurl = {https://ui.adsabs.harvard.edu/abs/2013ApJ...767..118C}
}

@misc{Jozsa2020,
       author = {{J{\'o}zsa}, Gyula I.~G. and {White}, Sarah V. and {Thorat}, Kshitij and {Smirnov}, Oleg M. and {Serra}, Paolo and {Ramatsoku}, Mpati and {Ramaila}, Athanaseus J.~T. and {Perkins}, Simon J. and {Moln{\'a}r}, D{\'a}niel Cs. and {Makhathini}, Sphesihle and {Maccagni}, Filippo M. and {Kleiner}, Dane and {Kamphuis}, Peter and {Hugo}, Benjamin V. and {de Blok}, W.~J.~G. and {Andati}, Lexy A.~L.},
        title = "{CARACal: Containerized Automated Radio Astronomy Calibration pipeline}",
 howpublished = {Astrophysics Source Code Library, record ascl:2006.014},
         year = 2020,
        month = jun,
          eid = {ascl:2006.014},
archivePrefix = {ascl},
       eprint = {2006.014},
       adsurl = {https://ui.adsabs.harvard.edu/abs/2020ascl.soft06014J}
}

@ARTICLE{Darling2011,
       author = {{Darling}, Jeremy and {Macdonald}, Erin P. and {Haynes}, Martha P. and {Giovanelli}, Riccardo},
        title = "{The ALFALFA H I Absorption Pilot Survey: A Wide-area Blind Damped Ly{\ensuremath{\alpha}} System Survey of the Local Universe}",
      journal = {\apj},
         year = 2011,
        month = nov,
       volume = {742},
       number = {1},
          eid = {60},
        pages = {60},
          doi = {10.1088/0004-637X/742/1/60},
archivePrefix = {arXiv},
       eprint = {1108.4011},
 primaryClass = {astro-ph.CO},
       adsurl = {https://ui.adsabs.harvard.edu/abs/2011ApJ...742...60D}
}

@ARTICLE{Grasha2019,
       author = {{Grasha}, Kathryn and {Darling}, Jeremy and {Bolatto}, Alberto and {Leroy}, Adam K. and {Stocke}, John T.},
        title = "{A Search for Intrinsic H I 21 cm and OH 18 cm Absorption toward Compact Radio Sources}",
      journal = {\apjs},
         year = 2019,
        month = nov,
       volume = {245},
       number = {1},
          eid = {3},
        pages = {3},
          doi = {10.3847/1538-4365/ab4906},
archivePrefix = {arXiv},
       eprint = {1909.12422},
 primaryClass = {astro-ph.GA},
       adsurl = {https://ui.adsabs.harvard.edu/abs/2019ApJS..245....3G}
}

@ARTICLE{Borthakur2011,
       author = {{Borthakur}, Sanchayeeta and {Tripp}, Todd M. and {Yun}, Min S. and {Bowen}, David V. and {Meiring}, Joseph D. and {York}, Donald G. and {Momjian}, Emmanuel},
        title = "{A Green Bank Telescope Survey for H I 21 cm Absorption in the Disks and Halos of Low-redshift Galaxies}",
      journal = {\apj},
         year = 2011,
        month = jan,
       volume = {727},
       number = {1},
          eid = {52},
        pages = {52},
          doi = {10.1088/0004-637X/727/1/52},
archivePrefix = {arXiv},
       eprint = {1007.3936},
 primaryClass = {astro-ph.CO},
       adsurl = {https://ui.adsabs.harvard.edu/abs/2011ApJ...727...52B}
}

@ARTICLE{Borthakur2016,
       author = {{Borthakur}, Sanchayeeta},
        title = "{Distribution of Cold ({\ensuremath{\lesssim}}300 K) Atomic Gas in Galaxies: Results from the GBT H I Absorption Survey Probing the Inner Halos ({\ensuremath{\rho}} < 20 kpc) of Low-z Galaxies}",
      journal = {\apj},
         year = 2016,
        month = oct,
       volume = {829},
       number = {2},
          eid = {128},
        pages = {128},
          doi = {10.3847/0004-637X/829/2/128},
archivePrefix = {arXiv},
       eprint = {1607.03965},
 primaryClass = {astro-ph.GA},
       adsurl = {https://ui.adsabs.harvard.edu/abs/2016ApJ...829..128B}
}

@ARTICLE{deBlok2026,
       author = {{de Blok}, W.~J.~G. and {Maccagni}, F.~M. and {Chemin}, L. and {Haubner}, K. and {Morganti}, R. and {Oosterloo}, T.~A. and {Kleiner}, D. and {Veronese}, S. and {Kurapati}, S. and {Healy}, J.},
        title = "{HI absorption in MHONGOOSE -- Spin temperatures and cold neutral medium in nearby disk galaxies}",
      journal = {arXiv e-prints},
         year = 2026,
        month = may,
          eid = {arXiv:2605.10517},
        pages = {arXiv:2605.10517},
          doi = {10.48550/arXiv.2605.10517},
archivePrefix = {arXiv},
       eprint = {2605.10517},
 primaryClass = {astro-ph.GA},
       adsurl = {https://ui.adsabs.harvard.edu/abs/2026arXiv260510517D}
}

@ARTICLE{deBlok2024,
       author = {{de Blok}, W.~J.~G. and {Healy}, J. and {Maccagni}, F.~M. and {Pisano}, D.~J. and {Bosma}, A. and {English}, J. and {Jarrett}, T. and {Marasco}, A. and {Meurer}, G.~R. and {Veronese}, S. and {Bigiel}, F. and {Chemin}, L. and {Fraternali}, F. and {Holwerda}, B.~W. and {Kamphuis}, P. and {Kl{\"o}ckner}, H.~R. and {Kleiner}, D. and {Leroy}, A.~K. and {Mogotsi}, M. and {Oman}, K.~A. and {Schinnerer}, E. and {Verdes-Montenegro}, L. and {Westmeier}, T. and {Wong}, O.~I. and {Zabel}, N. and {Amram}, P. and {Carignan}, C. and {Combes}, F. and {Brinks}, E. and {Dettmar}, R.~J. and {Gibson}, B.~K. and {Jozsa}, G.~I.~G. and {Koribalski}, B.~S. and {McGaugh}, S.~S. and {Oosterloo}, T.~A. and {Spekkens}, K. and {Schr{\"o}der}, A.~C. and {Adams}, E.~A.~K. and {Athanassoula}, E. and {Bershady}, M.~A. and {Beswick}, R.~J. and {Blyth}, S. and {Elson}, E.~C. and {Frank}, B.~S. and {Heald}, G. and {Henning}, P.~A. and {Kurapati}, S. and {Loubser}, S.~I. and {Lucero}, D. and {Meyer}, M. and {Namumba}, B. and {Oh}, S.-H. and {Sardone}, A. and {Sheth}, K. and {Smith}, M.~W.~L. and {Sorgho}, A. and {Walter}, F. and {Williams}, T. and {Woudt}, P.~A. and {Zijlstra}, A.},
        title = "{MHONGOOSE: A MeerKAT nearby galaxy H I survey}",
      journal = {\aap},
         year = 2024,
        month = aug,
       volume = {688},
          eid = {A109},
        pages = {A109},
          doi = {10.1051/0004-6361/202348297},
archivePrefix = {arXiv},
       eprint = {2404.01774},
 primaryClass = {astro-ph.GA},
       adsurl = {https://ui.adsabs.harvard.edu/abs/2024A&A...688A.109D}
}

@ARTICLE{Vaccari2026,
       author = {{Vaccari}, Mattia},
        title = "{The Spitzer Spectroscopic Data Fusion{\textemdash}Merged Spectroscopic Redshift Catalogs in Spitzer Fields}",
      journal = {Research Notes of the American Astronomical Society},
         year = 2026,
        month = may,
       volume = {10},
       number = {5},
          eid = {118},
        pages = {118},
          doi = {10.3847/2515-5172/ae6a9a},
archivePrefix = {arXiv},
       eprint = {2605.07998},
 primaryClass = {astro-ph.GA},
       adsurl = {https://ui.adsabs.harvard.edu/abs/2026RNAAS..10..118V}
}

@ARTICLE{Franzen2015,
       author = {{Franzen}, T.~M.~O. and {Banfield}, J.~K. and {Hales}, C.~A. and {Hopkins}, A. and {Norris}, R.~P. and {Seymour}, N. and {Chow}, K.~E. and {Herzog}, A. and {Huynh}, M.~T. and {Lenc}, E. and {Mao}, M.~Y. and {Middelberg}, E.},
        title = "{ATLAS - I. Third release of 1.4 GHz mosaics and component catalogues}",
      journal = {\mnras},
         year = 2015,
        month = nov,
       volume = {453},
       number = {4},
        pages = {4020-4036},
          doi = {10.1093/mnras/stv1866},
archivePrefix = {arXiv},
       eprint = {1508.03150},
 primaryClass = {astro-ph.GA},
       adsurl = {https://ui.adsabs.harvard.edu/abs/2015MNRAS.453.4020F}
}

@ARTICLE{Abbott2021,
       author = {{Abbott}, T.~M.~C. and {Adam{\'o}w}, M. and {Aguena}, M. and {Allam}, S. and {Amon}, A. and {Annis}, J. and {Avila}, S. and {Bacon}, D. and {Banerji}, M. and {Bechtol}, K. and {Becker}, M.~R. and {Bernstein}, G.~M. and {Bertin}, E. and {Bhargava}, S. and {Bridle}, S.~L. and {Brooks}, D. and {Burke}, D.~L. and {Carnero Rosell}, A. and {Carrasco Kind}, M. and {Carretero}, J. and {Castander}, F.~J. and {Cawthon}, R. and {Chang}, C. and {Choi}, A. and {Conselice}, C. and {Costanzi}, M. and {Crocce}, M. and {da Costa}, L.~N. and {Davis}, T.~M. and {De Vicente}, J. and {DeRose}, J. and {Desai}, S. and {Diehl}, H.~T. and {Dietrich}, J.~P. and {Drlica-Wagner}, A. and {Eckert}, K. and {Elvin-Poole}, J. and {Everett}, S. and {Evrard}, A.~E. and {Ferrero}, I. and {Fert{\'e}}, A. and {Flaugher}, B. and {Fosalba}, P. and {Friedel}, D. and {Frieman}, J. and {Garc{\'\i}a-Bellido}, J. and {Gaztanaga}, E. and {Gelman}, L. and {Gerdes}, D.~W. and {Giannantonio}, T. and {Gill}, M.~S.~S. and {Gruen}, D. and {Gruendl}, R.~A. and {Gschwend}, J. and {Gutierrez}, G. and {Hartley}, W.~G. and {Hinton}, S.~R. and {Hollowood}, D.~L. and {Honscheid}, K. and {Huterer}, D. and {James}, D.~J. and {Jeltema}, T. and {Johnson}, M.~D. and {Kent}, S. and {Kron}, R. and {Kuehn}, K. and {Kuropatkin}, N. and {Lahav}, O. and {Li}, T.~S. and {Lidman}, C. and {Lin}, H. and {MacCrann}, N. and {Maia}, M.~A.~G. and {Manning}, T.~A. and {Maloney}, J.~D. and {March}, M. and {Marshall}, J.~L. and {Martini}, P. and {Melchior}, P. and {Menanteau}, F. and {Miquel}, R. and {Morgan}, R. and {Myles}, J. and {Neilsen}, E. and {Ogando}, R.~L.~C. and {Palmese}, A. and {Paz-Chinch{\'o}n}, F. and {Petravick}, D. and {Pieres}, A. and {Plazas}, A.~A. and {Pond}, C. and {Rodriguez-Monroy}, M. and {Romer}, A.~K. and {Roodman}, A. and {Rykoff}, E.~S. and {Sako}, M. and {Sanchez}, E. and {Santiago}, B. and {Scarpine}, V. and {Serrano}, S. and {Sevilla-Noarbe}, I. and {Smith}, J. Allyn and {Smith}, M. and {Soares-Santos}, M. and {Suchyta}, E. and {Swanson}, M.~E.~C. and {Tarle}, G. and {Thomas}, D. and {To}, C. and {Tremblay}, P.~E. and {Troxel}, M.~A. and {Tucker}, D.~L. and {Turner}, D.~J. and {Varga}, T.~N. and {Walker}, A.~R. and {Wechsler}, R.~H. and {Weller}, J. and {Wester}, W. and {Wilkinson}, R.~D. and {Yanny}, B. and {Zhang}, Y. and {Nikutta}, R. and {Fitzpatrick}, M. and {Jacques}, A. and {Scott}, A. and {Olsen}, K. and {Huang}, L. and {Herrera}, D. and {Juneau}, S. and {Nidever}, D. and {Weaver}, B.~A. and {Adean}, C. and {Correia}, V. and {de Freitas}, M. and {Freitas}, F.~N. and {Singulani}, C. and {Vila-Verde}, G. and {Linea Science Server}},
        title = "{The Dark Energy Survey Data Release 2}",
      journal = {\apjs},
         year = 2021,
        month = aug,
       volume = {255},
       number = {2},
          eid = {20},
        pages = {20},
          doi = {10.3847/1538-4365/ac00b3},
archivePrefix = {arXiv},
       eprint = {2101.05765},
 primaryClass = {astro-ph.IM},
       adsurl = {https://ui.adsabs.harvard.edu/abs/2021ApJS..255...20A}
}

@ARTICLE{Zhou2023,
       author = {{Zhou}, Rongpu and {Ferraro}, Simone and {White}, Martin and {DeRose}, Joseph and {Sailer}, Noah and {Aguilar}, Jessica and {Ahlen}, Steven and {Bailey}, Stephen and {Brooks}, David and {Claybaugh}, Todd and {Dawson}, Kyle and {de la Macorra}, Axel and {Dey}, Biprateep and {Doel}, Peter and {Font-Ribera}, Andreu and {Forero-Romero}, Jaime E. and {Gontcho A Gontcho}, Satya and {Guy}, Julien and {Kremin}, Anthony and {Lambert}, Andrew and {Le Guillou}, Laurent and {Levi}, Michael and {Magneville}, Christophe and {Manera}, Marc and {Meisner}, Aaron and {Miquel}, Ramon and {Moustakas}, John and {Myers}, Adam D. and {Newman}, Jeffrey A. and {Nie}, Jundan and {Percival}, Will and {Rezaie}, Mehdi and {Rossi}, Graziano and {Sanchez}, Eusebio and {Schlegel}, David and {Schubnell}, Michael and {Seo}, Hee-Jong and {Tarl{\'e}}, Gregory and {Zhou}, Zhimin},
        title = "{DESI luminous red galaxy samples for cross-correlations}",
      journal = {\jcap},
         year = 2023,
        month = nov,
       volume = {2023},
       number = {11},
          eid = {097},
        pages = {097},
          doi = {10.1088/1475-7516/2023/11/097},
archivePrefix = {arXiv},
       eprint = {2309.06443},
 primaryClass = {astro-ph.CO},
       adsurl = {https://ui.adsabs.harvard.edu/abs/2023JCAP...11..097Z}
}

@ARTICLE{Gupta2021b,
       author = {{Gupta}, N. and {Srianand}, R. and {Shukla}, G. and {Krogager}, J.-. K. and {Noterdaeme}, P. and {Combes}, F. and {Dutta}, R. and {Fynbo}, J.~P.~U. and {Hilton}, M. and {Momjian}, E. and {Moodley}, K. and {Petitjean}, P.},
        title = "{Evolution of Cold Gas at 2 < z < 5: A Blind Search for H I and OH Absorption Lines toward Mid-infrared Color-selected Radio-loud AGN}",
      journal = {\apjs},
         year = 2021,
        month = aug,
       volume = {255},
       number = {2},
          eid = {28},
        pages = {28},
          doi = {10.3847/1538-4365/ac03b5},
archivePrefix = {arXiv},
       eprint = {2103.09437},
 primaryClass = {astro-ph.GA},
       adsurl = {https://ui.adsabs.harvard.edu/abs/2021ApJS..255...28G}
}

@ARTICLE{Gupta2021,
       author = {{Gupta}, N. and {Jagannathan}, P. and {Srianand}, R. and {Bhatnagar}, S. and {Noterdaeme}, P. and {Combes}, F. and {Petitjean}, P. and {Jose}, J. and {Pandey}, S. and {Kaski}, C. and {Baker}, A.~J. and {Balashev}, S.~A. and {Boettcher}, E. and {Chen}, H.-W. and {Cress}, C. and {Dutta}, R. and {Goedhart}, S. and {Heald}, G. and {J{\'o}zsa}, G.~I.~G. and {Kamau}, E. and {Kamphuis}, P. and {Kerp}, J. and {Kl{\"o}ckner}, H.-R. and {Knowles}, K. and {Krishnan}, V. and {Krogager}, J.-. K. and {Kulkarni}, V.~P. and {Momjian}, E. and {Moodley}, K. and {Passmoor}, S. and {Schr{\"o}eder}, A. and {Sekhar}, S. and {Sikhosana}, S. and {Wagenveld}, J. and {Wong}, O.~I.},
        title = "{Blind H I and OH Absorption Line Search: First Results with MALS and uGMRT Processed Using ARTIP}",
      journal = {\apj},
         year = 2021,
        month = jan,
       volume = {907},
       number = {1},
          eid = {11},
        pages = {11},
          doi = {10.3847/1538-4357/abcb85},
archivePrefix = {arXiv},
       eprint = {2007.04347},
 primaryClass = {astro-ph.GA},
       adsurl = {https://ui.adsabs.harvard.edu/abs/2021ApJ...907...11G}
}

@ARTICLE{Dutta2018,
       author = {{Dutta}, R. and {Srianand}, R. and {Gupta}, N.},
        title = "{Prevalence of neutral gas in centres of merging galaxies}",
      journal = {\mnras},
         year = 2018,
        month = oct,
       volume = {480},
       number = {1},
        pages = {947-964},
          doi = {10.1093/mnras/sty1872},
archivePrefix = {arXiv},
       eprint = {1807.04298},
 primaryClass = {astro-ph.GA},
       adsurl = {https://ui.adsabs.harvard.edu/abs/2018MNRAS.480..947D}
}

@ARTICLE{Dutta2019,
       author = {{Dutta}, R. and {Srianand}, R. and {Gupta}, N.},
        title = "{Prevalence of neutral gas in centres of merging galaxies-II: nuclear H I and multiwavelength properties}",
      journal = {\mnras},
         year = 2019,
        month = oct,
       volume = {489},
       number = {1},
        pages = {1099-1109},
          doi = {10.1093/mnras/stz2178},
archivePrefix = {arXiv},
       eprint = {1908.02291},
 primaryClass = {astro-ph.GA},
       adsurl = {https://ui.adsabs.harvard.edu/abs/2019MNRAS.489.1099D}
}

@ARTICLE{Aditya2019,
       author = {{Aditya}, J.~N.~H.~S.},
        title = "{uGMRT detections of H I 21-cm absorption associated with intermediate redshift galaxies}",
      journal = {\mnras},
         year = 2019,
        month = feb,
       volume = {482},
       number = {4},
        pages = {5597-5605},
          doi = {10.1093/mnras/sty3062},
archivePrefix = {arXiv},
       eprint = {1811.03048},
 primaryClass = {astro-ph.GA},
       adsurl = {https://ui.adsabs.harvard.edu/abs/2019MNRAS.482.5597A}
}

@ARTICLE{Chowdhury2020,
       author = {{Chowdhury}, Aditya and {Kanekar}, Nissim and {Chengalur}, Jayaram N.},
        title = "{Giant Metrewave Radio Telescope Detections of Two High-opacity HI 21 cm Absorbers at z ≍ 1.2}",
      journal = {\apjl},
         year = 2020,
        month = sep,
       volume = {900},
       number = {2},
          eid = {L30},
        pages = {L30},
          doi = {10.3847/2041-8213/abb13d},
archivePrefix = {arXiv},
       eprint = {2008.11403},
 primaryClass = {astro-ph.GA},
       adsurl = {https://ui.adsabs.harvard.edu/abs/2020ApJ...900L..30C}
}

@ARTICLE{Kanekar2014,
       author = {{Kanekar}, N.},
        title = "{Giant Metrewave Radio Telescope Detection of Two New H I 21 cm Absorbers at z {\ensuremath{\approx}} 2}",
      journal = {\apjl},
         year = 2014,
        month = dec,
       volume = {797},
       number = {2},
          eid = {L20},
        pages = {L20},
          doi = {10.1088/2041-8205/797/2/L20},
archivePrefix = {arXiv},
       eprint = {1411.5690},
 primaryClass = {astro-ph.GA},
       adsurl = {https://ui.adsabs.harvard.edu/abs/2014ApJ...797L..20K}
}

@ARTICLE{Reeves2016,
       author = {{Reeves}, S.~N. and {Sadler}, E.~M. and {Allison}, J.~R. and {Koribalski}, B.~S. and {Curran}, S.~J. and {Pracy}, M.~B. and {Phillips}, C.~J. and {Bignall}, H.~E. and {Reynolds}, C.},
        title = "{H I emission and absorption in nearby, gas-rich galaxies - II. Sample completion and detection of intervening absorption in NGC 5156}",
      journal = {\mnras},
         year = 2016,
        month = apr,
       volume = {457},
       number = {3},
        pages = {2613-2641},
          doi = {10.1093/mnras/stv3011},
archivePrefix = {arXiv},
       eprint = {1601.03753},
 primaryClass = {astro-ph.GA},
       adsurl = {https://ui.adsabs.harvard.edu/abs/2016MNRAS.457.2613R}
}

@ARTICLE{Yu2023,
       author = {{Yu}, Qingzheng and {Fang}, Taotao and {Wang}, Junfeng and {Wu}, Jianfeng},
        title = "{H I Absorption in Low-power Radio AGNs Detected by FAST}",
      journal = {\apj},
         year = 2023,
        month = aug,
       volume = {952},
       number = {2},
          eid = {144},
        pages = {144},
          doi = {10.3847/1538-4357/acdb76},
archivePrefix = {arXiv},
       eprint = {2306.01050},
 primaryClass = {astro-ph.GA},
       adsurl = {https://ui.adsabs.harvard.edu/abs/2023ApJ...952..144Y}
}

@ARTICLE{Best2012,
       author = {{Best}, P.~N. and {Heckman}, T.~M.},
        title = "{On the fundamental dichotomy in the local radio-AGN population: accretion, evolution and host galaxy properties}",
      journal = {\mnras},
         year = 2012,
        month = apr,
       volume = {421},
       number = {2},
        pages = {1569-1582},
          doi = {10.1111/j.1365-2966.2012.20414.x},
archivePrefix = {arXiv},
       eprint = {1201.2397},
 primaryClass = {astro-ph.CO},
       adsurl = {https://ui.adsabs.harvard.edu/abs/2012MNRAS.421.1569B}
}

@ARTICLE{Sadler2007,
       author = {{Sadler}, Elaine M. and {Cannon}, Russell D. and {Mauch}, Tom and {Hancock}, Paul J. and {Wake}, David A. and {Ross}, Nic and {Croom}, Scott M. and {Drinkwater}, Michael J. and {Edge}, Alastair C. and {Eisenstein}, Daniel and {Hopkins}, Andrew M. and {Johnston}, Helen M. and {Nichol}, Robert and {Pimbblet}, Kevin A. and {De Propris}, Roberto and {Roseboom}, Isaac G. and {Schneider}, Donald P. and {Shanks}, Tom},
        title = "{Radio galaxies in the 2SLAQ Luminous Red Galaxy Survey - I. The evolution of low-power radio galaxies to z \raisebox{-0.5ex}\textasciitilde 0.7}",
      journal = {\mnras},
         year = 2007,
        month = sep,
       volume = {381},
       number = {1},
        pages = {211-227},
          doi = {10.1111/j.1365-2966.2007.12231.x},
archivePrefix = {arXiv},
       eprint = {astro-ph/0612019},
 primaryClass = {astro-ph},
       adsurl = {https://ui.adsabs.harvard.edu/abs/2007MNRAS.381..211S}
}

@ARTICLE{Maccagni2017,
       author = {{Maccagni}, F.~M. and {Morganti}, R. and {Oosterloo}, T.~A. and {Ger{\'e}b}, K. and {Maddox}, N.},
        title = "{Kinematics and physical conditions of H I in nearby radio sources. The last survey of the old Westerbork Synthesis Radio Telescope}",
      journal = {\aap},
         year = 2017,
        month = aug,
       volume = {604},
          eid = {A43},
        pages = {A43},
          doi = {10.1051/0004-6361/201730563},
archivePrefix = {arXiv},
       eprint = {1705.00492},
 primaryClass = {astro-ph.GA},
       adsurl = {https://ui.adsabs.harvard.edu/abs/2017A&A...604A..43M}
}

@ARTICLE{Aditya2021,
       author = {{Aditya}, J.~N.~H.~S. and {Jorgenson}, Regina and {Joshi}, Vishal and {Singh}, Veeresh and {An}, Tao and {Chandola}, Yogesh},
        title = "{uGMRT detection of associated H I 21-cm absorption at z ≍ 3.5}",
      journal = {\mnras},
         year = 2021,
        month = jan,
       volume = {500},
       number = {1},
        pages = {998-1002},
          doi = {10.1093/mnras/staa3306},
archivePrefix = {arXiv},
       eprint = {2010.10565},
 primaryClass = {astro-ph.GA},
       adsurl = {https://ui.adsabs.harvard.edu/abs/2021MNRAS.500..998A}
}

@INPROCEEDINGS{Briggs1995,
       author = {{Briggs}, D.~S.},
        title = "{High Fidelity Interferometric Imaging: Robust Weighting and NNLS Deconvolution}",
    booktitle = {American Astronomical Society Meeting Abstracts},
         year = 1995,
       series = {American Astronomical Society Meeting Abstracts},
       volume = {187},
        month = dec,
          eid = {112.02},
        pages = {112.02},
       adsurl = {https://ui.adsabs.harvard.edu/abs/1995AAS...18711202B}
}

%\begin{thebibliography}{99}
%\end{thebibliography}

%%%%%%%%%%%%%%%%%%%%%%%%%%%%%%%%%%%%%%%%%%%%%%%%%%

%%%%%%%%%%%%%%%%% APPENDICES %%%%%%%%%%%%%%%%%%%%%

%\appendix


%%%%%%%%%%%%%%%%%%%%%%%%%%%%%%%%%%%%%%%%%%%%%%%%%%

% Don't change these lines
\bsp	% typesetting comment
\label{lastpage}
\end{document}